\documentclass[11pt,letterpaper,oneside]{article}
\newif\ifreviewlines
\reviewlinesfalse
\usepackage[T1]{fontenc}
\usepackage{lmodern}
\usepackage[letterpaper,margin=1in,footskip=25pt]{geometry}
\usepackage{amsmath,amssymb,amsthm}
\usepackage{microtype,booktabs,enumitem}
\usepackage{needspace}
\usepackage{xcolor,tikz}
\usetikzlibrary{arrows.meta}
\definecolor{inkblue}{RGB}{27,63,112}
\definecolor{inkgreen}{RGB}{12,92,71}
\colorlet{graphline}{black!80}
\colorlet{graphlight}{black!10}
\colorlet{graphshade}{black!23}
\colorlet{ink}{black}
\colorlet{papergray}{black!60}
\ifreviewlines
  \usepackage[mathlines]{lineno}
  
\fi
\usepackage[unicode,bookmarksnumbered=true,bookmarksopen=true,bookmarksopenlevel=1,
  colorlinks=true,linkcolor=inkblue,citecolor=inkgreen,urlcolor=inkblue,
  pdfauthor={Hanchun Yuan, Zimo Sheng, Mingyu Xiao},
  pdftitle={A Polynomial Kernel for Claw-Free Edge Deletion},
  pdfsubject={Kernelization and graph modification}]{hyperref}
\usepackage{bookmark}
\ifdefined\pdfinfoomitdate\pdfinfoomitdate=1\fi
\ifdefined\pdftrailerid\pdftrailerid{}\fi
\AddToHook{env/figure/begin}{\hypersetup{allcolors=black}}
\AddToHook{env/table/begin}{\hypersetup{allcolors=black}}

\makeatletter
\renewcommand{\section}{\@startsection{section}{1}{\z@}%
  {-2.9ex plus -.65ex minus -.2ex}{1.3ex plus .2ex}%
  {\normalfont\Large\bfseries}}
\renewcommand{\subsection}{\@startsection{subsection}{2}{\z@}%
  {-2.4ex plus -.55ex minus -.2ex}{1.05ex plus .2ex}%
  {\normalfont\large\bfseries}}
\renewcommand{\subsubsection}{\@startsection{subsubsection}{3}{\z@}%
  {-2.05ex plus -.5ex minus -.2ex}{.8ex plus .15ex}%
  {\normalfont\normalsize\bfseries}}
\long\def\@makecaption#1#2{%
  \vskip\abovecaptionskip
  \begingroup\small
  \sbox\@tempboxa{\textbf{#1.}\enspace #2}%
  \ifdim\wd\@tempboxa>\hsize
    \noindent\textbf{#1.}\enspace #2\par
  \else
    \global\@minipagefalse
    \hb@xt@\hsize{\hfil\box\@tempboxa\hfil}%
  \fi
  \endgroup\vskip\belowcaptionskip}
\makeatother
\setlist{leftmargin=*,itemsep=1.5pt,topsep=3pt,parsep=0pt,partopsep=0pt}
\setlist[enumerate,1]{label=\textnormal{(\roman*)}}
\newtheoremstyle{result}{6pt plus 1pt}{4pt plus 1pt}{\itshape}{}{\bfseries}{.}{.5em}{}
\theoremstyle{result}
\newtheorem{theorem}{Theorem}[section]

\newtheorem{lemma}[theorem]{Lemma}
\AddToHook{env/lemma/before}{\needspace{3.4\baselineskip}}
\AddToHook{env/proposition/before}{\needspace{4\baselineskip}}
\AddToHook{env/theorem/before}{\needspace{4\baselineskip}}
\allowdisplaybreaks[1]
\AtBeginDocument{%
  \setlength{\abovedisplayskip}{6pt plus 2pt minus 2pt}%
  \setlength{\belowdisplayskip}{6pt plus 2pt minus 2pt}%
  \setlength{\abovedisplayshortskip}{3pt plus 1pt}%
  \setlength{\belowdisplayshortskip}{4pt plus 1pt}%
  \setlength{\topsep}{4pt plus 1pt minus 1pt}%
  \setlength{\partopsep}{0pt}}

\newcommand{\problem}{\textnormal{\textsc{Claw-Free Edge Deletion}}}
\newcommand{\poly}{poly}
\newcommand{\rev}[1]{#1}
\newcommand{\marklabel}[1]{#1}
\newcommand{\HH}{\mathcal H}
\newcommand{\FF}{\mathcal F}

\newcommand{\SSS}{\mathcal S}

\newcommand{\del}{\setminus}
\newcommand{\sref}[1]{Section~\ref{#1}}
\newcommand{\lref}[1]{Lemma~\ref{#1}}

\newcommand{\fref}[1]{Figure~\ref{#1}}
\newcommand{\tref}[1]{Theorem~\ref{#1}}
\newcommand{\cas}[1]{\par\addvspace{2pt}\noindent\textit{#1.}\enspace}
\newcommand{\step}[1]{\par\needspace{3\baselineskip}\smallskip\noindent\textit{#1.}\enspace}
\newcommand{\paper}[2]{\href{https://doi.org/#1}{#2}}
\newcommand{\preprint}[1]{\href{https://arxiv.org/abs/#1}{arXiv:#1}}
\newcommand{\problemstatement}[3]{%
  \par\smallskip\begingroup
  \setlength{\fboxsep}{7pt}%
  \noindent\fbox{\begin{minipage}{\dimexpr\linewidth-2\fboxsep-2\fboxrule\relax}
    \setlength{\parindent}{0pt}%
    \problem\par\smallskip
    \textbf{Input.} #1\par
    \textbf{Parameter.} #2\par
    \textbf{Question.} #3%
  \end{minipage}}\par
  \endgroup\smallskip}

\title{A Polynomial Kernel for Claw-Free Edge Deletion}
\author{%
  Hanchun Yuan\textsuperscript{1}, Zimo Sheng\textsuperscript{2}, and Mingyu Xiao\textsuperscript{3}\\[5pt]
  \normalsize
  \textsuperscript{1}Zhejiang Normal University\\
  \textsuperscript{2}Anhui University\\
  \textsuperscript{3}University of Electronic Science and Technology of China\\[3pt]
  \small\ttfamily
  \hypersetup{urlcolor=black}%
  \href{mailto:hanchunyuan@zjnu.edu.cn}{hanchunyuan@zjnu.edu.cn}\quad
  \href{mailto:shengzimo2016@gmail.com}{shengzimo2016@gmail.com}\quad
  \href{mailto:myxiao@gmail.com}{myxiao@gmail.com}%
}
\date{}
\makeatletter
\newcommand{\printtitle}{\begin{center}
  {\LARGE\bfseries\@title\par}\vspace{7pt}
  {\large\@author\par}
\end{center}}
\makeatother
\begin{document}
\printtitle
\vspace{5pt}
\ifreviewlines\linenumbers\fi

\begin{abstract}
In \textsc{Claw-Free Edge Deletion}, we ask whether at most $k$
edges can be deleted from a graph so that the resulting graph
contains no induced $K_{1,3}$. This problem, parameterized by
$k$, is fixed-parameter tractable. However, whether it admits a
polynomial kernel has been a longstanding open problem in
kernelization. In this paper, we establish the first polynomial
kernel for \textsc{Claw-Free Edge Deletion}
on general graphs, thereby completing
the classification of $H$-Free Edge Deletion problems with
respect to polynomial kernelization for all four-vertex graphs $H$.

The main difficulty of the problem is that deleting an edge can
create new claws and trigger a cascade of further deletions.
In a minimum solution, allowing such a cascade
to continue costs no more than stopping it through local deletions.
By bounding the cost of stopping the cascade in
terms of clique overlaps, we reduce the search space to
polynomially many cliques and strips. Although each of these can
be arbitrarily large, we show how to select $poly(k)$ vertices
in total so that, for every yes-instance, there is a minimum
solution that deletes only edges between selected vertices.
\end{abstract}

\section{Introduction}\label{sec:intro}

A \emph{claw} is an induced copy of $K_{1,3}$. A graph is claw-free
if and only if no vertex has three pairwise nonadjacent neighbors.
In this paper, we study the problem of making a given graph claw-free
by deleting as few edges as possible. Formally, we consider the
following parameterized problem.

\problemstatement
{A simple undirected graph $G=(V,E)$ and a nonnegative integer $k$.}
{The number $k$ of allowed edge deletions.}
{Is there a set $F\subseteq E$ of size at most $k$ such that $G-F$
is claw-free?}

\problem{} is NP-complete \cite{yannakakis}, even on $K_4$-free
graphs \cite{aravind}. Nevertheless, the problem admits a simple
fixed-parameter algorithm. Since every solution must delete at least
one of the three edges of each claw, we can find a claw and branch
on its three edges. Repeating this procedure gives an algorithm
running in $3^k|V|^{O(1)}$ time \cite{cai}.

A natural question is whether we can reduce a given instance in
polynomial time to an equivalent instance of size polynomial in $k$.
Such a reduction is called a \emph{polynomial kernel}
\cite{kernelization}. The existence of a polynomial kernel for
\problem{} was posed as an open problem by Micha{\l} Pilipczuk at
WorKer~2013 \cite{worker,cygan}. The question was subsequently
highlighted by Cai and Cai \cite[Problem~7.2]{caicai} and in the
survey of Crespelle, Drange, Fomin, and Golovach~\cite{survey}.

This question is also part of a broader effort to understand the
kernelization complexity of \textsc{$H$-Free Edge Deletion}.
While the problem is fixed-parameter tractable for every fixed
graph $H$ \cite{cai}, a central question in the study of graph
modification problems is to characterize the graphs $H$ for which
it admits a polynomial kernel. Among all four-vertex graphs, the
claw $K_{1,3}$ was the last open case.

Aravind, Sandeep, and Sivadasan \cite{aravind} made significant
progress on this question by giving a polynomial kernel for
\problem{} on graphs of bounded clique number. We remove this
restriction and resolve the problem for general graphs.

\begin{theorem}\label{thm:main}
There is a deterministic polynomial-time algorithm that, given
an instance $(G,k)$ of \problem{}, returns an equivalent instance
$(G',k)$ with $poly(k)$ vertices.
\end{theorem}

\subsection{Related Work}\label{sec:related}

\step{Kernelization of $H$-Free Edge Deletion}
The classical complexity of \textsc{$H$-Free Edge Deletion} is
fully understood. Aravind, Sandeep, and Sivadasan \cite{hardness}
proved that the problem is polynomial-time solvable if $H$ has
at most one edge and NP-complete otherwise. A corresponding
characterization for polynomial kernelization remains elusive.

Kratsch and Wahlstr\"om \cite{kratsch} exhibited a seven-vertex
graph $H$ for which \textsc{$H$-Free Edge Deletion} admits no
polynomial kernel unless $\mathrm{NP}\subseteq\mathrm{coNP}/\mathrm{poly}$.
Cai and Cai \cite{caicai} established kernelization dichotomies
for paths, cycles, and 3-connected graphs. For graphs $H$ on at
least five vertices, Marx and Sandeep \cite{marx} conjectured
that \textsc{$H$-Free Edge Deletion} admits a polynomial kernel
only if $H$ is complete or has at most one edge. They reduced
this conjecture to nineteen cases. Bel Houari-Durand, Eiben,
and Wahlstr\"om \cite{prison} recently refuted the conjecture
by giving a polynomial kernel for
\textsc{Prison-Free Edge Deletion}.

For graphs on four vertices, the last two open cases were the
claw $K_{1,3}$ and its complement $K_3\cup K_1$ \cite{tsur}.
Yuan \cite{yuan} recently ruled out a polynomial kernel for
\textsc{Claw-Free Edge Completion} unless
$\mathrm{NP}\subseteq\mathrm{coNP}/\mathrm{poly}$.
Since complementing the input transforms
\textsc{$H$-Free Edge Deletion} into
\textsc{$\overline{H}$-Free Edge Completion} without changing
the parameter, Yuan's result settles the latter case.
\tref{thm:main} settles the former, completing the classification
for four-vertex graphs. Table~\ref{tab:four} summarizes the known
results for all connected four-vertex graphs. The disconnected
cases follow by complementation.

\begin{table}[!b]
\centering
\small
\caption{Kernel sizes in vertices for connected four-vertex graphs.}
\label{tab:four}
\smallskip
\begingroup
\renewcommand{\arraystretch}{1.13}
\setlength{\tabcolsep}{4pt}
\begin{tabular*}{.96\linewidth}{@{\extracolsep{\fill}}lll@{}}
\toprule
Forbidden graph $H$ & Edge deletion & Edge completion \\
\midrule
Path $P_4$
    & $O(k^3)$~\cite{cograph}
    & $O(k^3)$~\cite{cograph} \\
Cycle $C_4$
    & No~\cite{caicai}
    & No~\cite{caicai} \\
Clique $K_4$
    & $O(k^3)$~\cite{tsur}
    & $\mathrm{P}$~\cite{hardness} \\
Paw
    & $O(k^4)$~\cite{pawedit,paw}
    & $O(k)$~\cite{paw} \\
Diamond
    & $O(k^2)$~\cite{diamond}
    & $\mathrm{P}$~\cite{hardness} \\
Claw $K_{1,3}$
    & $poly(k)$~\textbf{[This paper]}
    & No~\cite{yuan} \\
\bottomrule
\multicolumn{3}{@{}l@{}}{\footnotesize $\mathrm{P}$ means polynomial time. No excludes a polynomial kernel unless $\mathrm{NP}\subseteq\mathrm{coNP}/\mathrm{poly}$.}\\
\end{tabular*}
\endgroup
\end{table}

\step{Edge deletion to subclasses of claw-free graphs}
A related line of research considers arbitrary input graphs
while imposing further restrictions on the target class.
The claw is one of the nine forbidden induced subgraphs in
Beineke's characterization of line graphs \cite{beineke}.
Eiben and Lochet \cite{line} gave an $O(k^5)$-vertex kernel
for \textsc{Line Graph Edge Deletion}, resolving another open
problem posed at WorKer~2013 \cite{worker,cygan}.

Another closely related problem is
\textsc{\{Claw, Diamond\}-Free Edge Deletion}, where a
\emph{diamond} is obtained from $K_4$ by removing one edge.
Cygan et al.\ \cite{cygan} obtained an $O(k^{12})$-vertex
kernel for this problem. The bound was subsequently improved
to $O(k^3)$ by Li, Peng, and Yang \cite{li} and to $O(k^2)$
by Yuan and Zhang \cite{yuanzhang}.

For \problem{}, Cygan and coauthors~\cite{cygan} proposed studying
the strip structure of the claw-free graph left after removing
at most $4k$ vertices. They noted that the case in which this graph
can be partitioned into two cliques is particularly challenging.
In a larger graph, deleting different edges of a matching between
two cliques can create claws with distinct centers outside both
cliques (\sref{sec:overview}).

\subsection{Technical Overview}\label{sec:overview}

The main difficulty in \problem{} is that edge deletions can
propagate. Deleting an edge may destroy several claws, but it
can also turn its endpoints into two leaves of a new claw.
Eliminating this claw may in turn require further deletions.

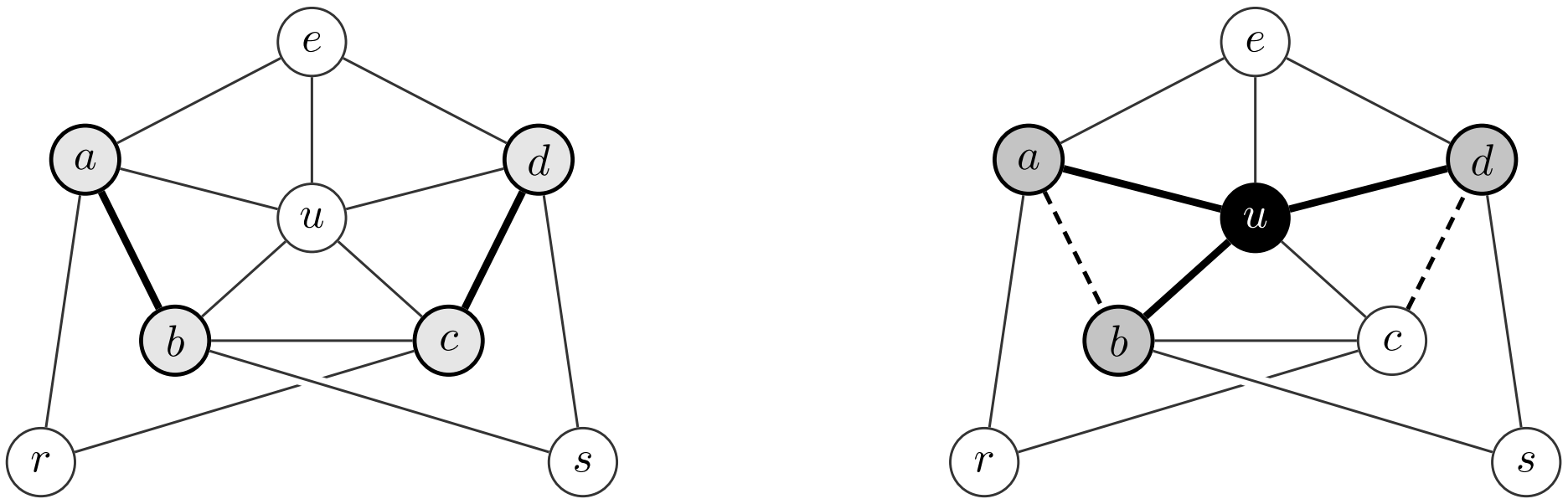
\begin{figure}[!t]
\centering
\begin{tikzpicture}[
 x=1cm,y=1cm,font=\small,
 dot/.style={circle,draw=graphline,fill=white,inner sep=0pt,
   minimum size=15.3pt,line width=.55pt},
 original/.style={dot,draw=black,fill=graphlight,line width=.9pt},
 leaf/.style={dot,draw=black,fill=graphshade,line width=.9pt},
 link/.style={draw=graphline,line width=.57pt},
 chosen/.style={draw=black,line width=1.65pt},
 lost/.style={draw=black,line width=1pt,
   dash pattern=on 3pt off 2pt},
 newclaw/.style={draw=black,line width=1.65pt}]
\foreach \panel/\off in {0/0,1/7.45}{
 \begin{scope}[xshift=\off cm]
  \ifnum\panel=0
    \tikzset{highlight/.style=original,plain/.style=original,
      removed/.style=chosen,surviving/.style=link,
      hub/.style=dot}
  \else
    \tikzset{highlight/.style=leaf,plain/.style=dot,
      removed/.style=lost,surviving/.style=newclaw,
      hub/.style={dot,draw=black,fill=black,text=white}}
  \fi
  \node[dot] (e) at (0,1.39) {$e$};
  \node[highlight] (a) at (-1.79,.46) {$a$};
  \node[highlight] (b) at (-1.08,-.97) {$b$};
  \node[plain] (c) at (1.08,-.97) {$c$};
  \node[highlight] (d) at (1.79,.46) {$d$};
  \node[hub] (u) at (0,0) {$u$};
  \node[dot] (r) at (-2.14,-1.93) {$r$};
  \node[dot] (s) at (2.14,-1.93) {$s$};
  \draw[link] (a)--(e)--(d) (b)--(c) (e)--(u)--(c)
              (a)--(r)--(c) (d)--(s);
  \draw[link,preaction={draw=white,line width=3.2pt}]
       (b)--(s);
  \draw[removed] (a)--(b) (c)--(d);
  \draw[surviving] (a)--(u)--(d) (u)--(b);
  \ifnum\panel=0
    \node at (0,-2.56) {(a) The four claw centers in $G$};
  \else
    \node at (0,-2.56) {(b) A new claw in $G-\{ab,cd\}$};
  \fi
 \end{scope}
}
\end{tikzpicture}
\caption{Deleting $ab$ and $cd$ creates two claws at $u$.
The bold edges in (b) show one of them.}
\label{fig:wheel}
\end{figure}

Consider the graph in \fref{fig:wheel}(a). It has four claws,
one centered at each of $a,b,c,d$. The only way to hit all four
claws with two edges is to delete $ab$ and $cd$.

Deleting these edges creates two new claws centered at $u$,
with leaf sets $\{a,b,d\}$ and $\{a,c,d\}$. Deleting $ua$ as well
makes the graph claw-free, so the optimum is three.

In fact, every minimum solution deletes an edge incident with $u$,
although $u$ belongs to no claw in the input graph. To see this,
observe that any solution leaving the cycle $abcde$ intact must
delete all four edges incident with $r$ or $s$. Thus every
minimum solution deletes an edge of the cycle. Deleting any
edge of a five-cycle leaves three pairwise nonadjacent vertices,
which remain pairwise nonadjacent under further deletions.
Since all three are neighbors of $u$ in the input graph, at
least one of their edges to $u$ must be deleted.

Our goal is to find, in polynomial time, a set $U$ of $poly(k)$
vertices such that, on every yes-instance, some minimum solution
deletes only edges with both endpoints in $U$. We say that $U$
\emph{supports} this solution. Once we have such a set, the fact
that a claw has only four vertices allows us to construct a
polynomial kernel (\sref{sec:sample}).

We first locate the parts of the graph needed by some minimum
solution. We then group potential deletions by their effects
on other vertices before selecting individual vertices.
A recurring idea is to compare a minimum solution with one
obtained by stopping the propagation of deletions and repairing
the boundary locally.

\step{Bounding the propagation of deletions}
We greedily construct a maximal packing of edge-disjoint claws.
If the packing contains more than $k$ claws, we can reject the
instance. Otherwise, let $Z$ be the set of at most $4k$ vertices
in the packing. We call these vertices \emph{anchors}.
By maximality, every claw in the input shares an edge with a
packed claw. In particular, all original claw centers lie in $Z$,
and $G-Z$ is claw-free.

Let $R=V(G)\del Z$. For the analysis, we decompose $G[R]$ into cliques that may
overlap and pieces called \emph{strips}, each attached to at
most two cliques. A deletion in one clique can force a deletion
in another through their intersection. For graphs of bounded
clique number, Aravind et al.\ \cite{aravind} used a degree
bound from Ramsey's theorem to translate a bound on the
propagation distance into a bound on the number of vertices
to keep. In general graphs, even a short sequence of deletions
can have many possible destinations.

We run a weighted search directly in $G[R]$. We group vertices
with identical closed neighborhoods into classes and start from
polynomially many classes near the anchors. For a move from
the class of $x$ to that of a neighbor $y$ in a different
class, we rank the latter class by decreasing size among the
classes in the intersection of the closed neighborhoods of
$x$ and $y$. A move to a class of rank $i$ costs $4i$, and
the cost of a walk is the product of the costs of its moves.
This accounts for both the length of the walk and the choices
along it. From any starting class, the number of walks within
a given cost bound is polynomial in that bound.

The key is to relate the cost of reaching the overlaps we need
to the size of a minimum solution. Fix a minimum solution and
imagine stopping the propagation at some point. We keep the
deletions on the side already explored and restore the edges
deleted farther away. This may create claws along the boundary.
We use the structure of the clique intersections to eliminate
these claws by local deletions.

By optimality, the number of edges we restore cannot exceed
the number we delete to repair the boundary. We make this
comparison at a succession of boundaries. A deletion reached
late in the process contributes to the savings at many earlier
stopping points. The sizes of the clique intersections allow
us to bound the cumulative cost of the repairs and relate it
to the ranks of the moves in the search.

Combining these comparisons, we show that on every yes-instance
we can choose a minimum solution so that the walks needed to
locate its deletions cost $poly(k)$. In particular,
$O(\log k)$ moves suffice, since each move costs at least four.
The distance bound alone would still allow the search to visit
$k^{O(\log k)}$ classes even with only $k$ choices per move.
The bound on the product of the move costs limits this number
to $poly(k)$.

After local expansions, we obtain a set $P\subseteq R$ containing
the endpoints and all their neighbors in $R$ for every edge
deleted by this solution in $G[R]$. The independence number of
$G[P]$ is $poly(k)$, so $P$ can be covered by polynomially
many cliques and strips (\sref{sec:decomposition}).

\step{Grouping deletions by their effects}
Even a single clique or strip can contain arbitrarily many
edges. To group potential deletions, we examine the claws they
can create. In \fref{fig:wheel}(a), deleting $ab$ alone allows
$d$ to join $a,b$ as the third leaf of a claw centered at $u$.
The vertex $c$ cannot play the same role because $bc$ is still
present.

More generally, let $w$ be a common neighbor of the endpoints
of an edge $ab$. Upon deletion of $ab$, each neighbor of $w$
adjacent to neither $a$ nor $b$ forms a claw with $a,b$ and $w$.
Thus a solution that deletes $ab$ and keeps both $wa$ and $wb$
must delete every edge from $w$ to such a neighbor.

Each common neighbor that becomes the center of such a claw
requires a further deletion. These deletions are distinct
(See Observation~\ref{lem:danger}, so we need only consider edges with at
most $k$ such centers. We call such edges \emph{candidates}.

This motivates grouping edges by the union of their endpoints'
closed neighborhoods. We define the \emph{region} of $ab$ as
\[
  H(ab)=(N[a]\cup N[b])\cap R,
\]
where neighborhoods are taken in the input graph before any
edge deletion. For a given center $w$, the possible third leaves
in $R$ after deleting $ab$ alone are precisely the vertices in
\[
  (N(w)\cap R)\del H(ab).
\]
We show that the candidates within any one clique give rise to
only $O(k^2)$ distinct regions, regardless of the size of the
clique.

Between two cliques, even a matching can give arbitrarily many
regions. Consider a $3\times n$ array with rows $A,B,C$ and
columns $(a_i,b_i,c_i)$, in which two vertices are adjacent
exactly when they share a row or a column. Take the disjoint
union of this graph and a single claw, and let $k=1$. The
array then forms $G[R]$. Each $a_ib_i$ is a candidate, since
$c_i$ is the only common neighbor of $a_i$ and $b_i$. These
edges form a matching, yet their regions
$H(a_ib_i)=A\cup B\cup\{c_i\}$ are all distinct.

To restrict the list of regions, we use the order of the
deletions. The leaves of a claw remain pairwise nonadjacent
under further deletions, so every solution must delete at
least one of its three edges, or \emph{spokes}. We can thus
order a minimum solution by repeatedly choosing one of its
edges that is a spoke of a current claw. If the center lies
in $R$, some edge between the leaves must have been deleted
earlier, since no claw in the input has its center in $R$.

Suppose that deleting $ab$ creates a claw with center $w$ and
leaves $a,b,c$. If we respond by deleting $wa$ or $wb$, the
two deleted edges lie in a common triangle of the original
graph. We call this a \emph{triangle step}. If we delete $wc$
instead, the two deleted edges are disjoint. We call this a
\emph{disjoint step}.

When several edges between the leaves have been deleted, we
can choose which earlier deletion to use as the predecessor
of the current one. We identify polynomially many starting
regions and show how to choose predecessors so that every
disjoint step we need starts in one of these regions. We then
list the regions reachable from the starting regions by one
step of either kind. We show that this list still has polynomial
size in $k$.

It remains to account for sequences of triangle steps.
Different first steps from the same starting region may lead
to different cliques. Suppose the first step takes us to
a region $H$ outside the starting family and we need to continue
from $H$. We show that $H$ determines a clique containing the
edges of the subsequent triangle steps. This clique stays the
same until we return to a starting region. We can therefore
account for the entire sequence at once using the bound for a
single clique.

The resulting list $\HH$ has size $poly(k)$ and can be
computed in polynomial time. On every yes-instance, there is
a minimum solution $F$ such that $H(e)\in\HH$ for every
$e\in F$.

\step{Selecting vertices to support a minimum solution}
The list is small, but each region may still be arbitrarily
large. We use the list to select representatives of potential
leaves and to identify dependencies among vertices.

Consider again the set of possible third leaves for a given
region and center. If this set has more than $k$ vertices,
we can choose any $k+1$ of them. At least one of the chosen
vertices must remain adjacent to the center after at most $k$
deletions. We show that only polynomially many distinct nonempty
sets of this form arise as we range over candidates with listed
regions and their possible centers. We also select representatives
for triples of leaves that become pairwise nonadjacent only
after several deletions.

Combining these choices with further local tests, we obtain a
set $X$ of $poly(k)$ vertices, which we call \emph{labels}.

Outside $X$, selecting one vertex may require us to select
others. Following these dependencies can take us arbitrarily
far. Here we return to the idea of restoring distant deletions
and repairing the boundary. Earlier we used the optimality of
a solution to bound the cost of reaching the relevant overlaps.
Now we use optimality to show where the selection can stop.

We encode dependencies by directed arcs of weight $1$ or $k+1$.
A single directed minimum cut selects a set $W$ outside $X$
containing a prescribed starting set. It balances the number of
vertices selected against the total weight of the arcs leaving
$W$.

To obtain $U$, we add to $W$ the vertices of $X$ and the
vertices needed for possible boundary deletions and local repairs.

Fix a minimum solution whose deletions have listed regions.
Let $T$ consist of the vertices outside $X\cup W$ that lose a
neighbor in $X$ or meet a propagating deletion (\sref{sec:trace}).
Comparing the chosen cut with the one for $W\cup T$ gives an
upper bound on the total weight of the arcs from $W$ to $T$.
By restoring deletions incident with $T$ and repairing the
boundary in the whole graph, we obtain a lower bound from the
optimality of the solution. The two bounds force $T=\varnothing$.
We then show that $U$ supports this minimum solution, completing
the kernelization.

\section{Kernelization Framework}\label{sec:framework}

We first introduce some notation and establish several basic
properties of solutions in \sref{sec:modulator}.
We then state three main lemmas in \sref{sec:three} and use
them to prove \tref{thm:main} in \sref{sec:sample}.
The proofs of these lemmas are given in the subsequent sections.

\subsection{Anchors and Candidate Edges}\label{sec:modulator}

\newcounter{observation}
\newcommand{\obs}[1]{\par\needspace{3\baselineskip}\smallskip
  \refstepcounter{observation}\noindent\textbf{Observation~\theobservation\ (#1).}\enspace}
\newcommand{\oref}[1]{Observation~\ref{#1}}

We denote the open and closed neighborhoods of a vertex $v$
by $N(v)$ and $N[v]$, respectively.
Unless stated otherwise, neighborhoods are taken in the input
graph $G$. We write $\alpha(H)$ for the independence number of a graph
$H$, i.e., $\alpha(G)$ 
is the maximum size of a set of pairwise nonadjacent vertices
in $G$.
A \emph{solution} is a set $F\subseteq E(G)$ of at most $k$
edges such that the \emph{final graph} $G-F$ is claw-free.
A solution is \emph{minimum} if it has minimum cardinality and
\emph{inclusion-minimal} if no proper subset is a solution.
We say that $F$ is \emph{supported on} a vertex set $U$ if
$F\subseteq E(G[U])$.

We first handle three trivial cases in which $k=0$,
$k\ge |E(G)|$, or $G$ is claw-free.
Henceforth, we assume that $1\le k<|E(G)|$ and that $G$
contains a claw.

\label{sec:anchors}
We greedily construct a maximal collection of edge-disjoint
claws in $G$.
If the collection contains more than $k$ claws, we reject
the instance since each claw requires a distinct edge deletion.
Otherwise, we call the vertices of these claws \emph{anchors},
denote their set by $Z$, and let $R=V(G)\del Z$.
By maximality, every claw in $G$ shares a spoke with a claw
in the collection.
In particular, its center and at least one of its leaves
are anchors.
Thus,
\begin{equation}\label{eq:anchor}
 |Z|\le4k,\qquad
 \text{every original claw center lies in }Z,\qquad
 \alpha(G[N(v)\cap R])\le2\quad(v\in V(G)).
\end{equation}

Deleting an edge may create several new claws.
Consider an edge $ab$ and a common neighbor $w$ of $a$ and $b$.
If $w$ has a neighbor $c$ adjacent to neither $a$ nor $b$,
then deleting $ab$ creates a claw with center $w$ and leaves
$a,b,c$.
Any solution deleting $ab$ must therefore delete at least
one of the three spokes of this claw.

For any two distinct vertices $a,b$, we denote the set of
all such common neighbors $w$ by
\begin{equation}\label{eq:danger}
 K(ab)=\{w\in N(a)\cap N(b):N(w)\del(N[a]\cup N[b])\ne\varnothing\}.
\end{equation}
If $ab$ is an edge, deleting it requires an additional edge
deletion for each vertex in $K(ab)$.
We therefore call an edge $ab$ a \emph{candidate} if
$|K(ab)|\le k$ and \emph{fixed} otherwise.

\obs{Counting common neighbors}\label{lem:danger}
\rev{Let $F$ be any solution.}
\begin{enumerate}
\item[(i)] If $a,b,c$ are independent in $G-F$, they have
at most $k$ common neighbors in $G$.
If, in addition, all but at most $r$ vertices of $L\subseteq V(G)$
are adjacent to both $a$ and $b$ in $G$, then $|N(c)\cap L|\le k+r$.
\item[(ii)] Every edge in $F$ is a candidate.
\item[(iii)] If $ab$ is a nonedge of $G$, then
$K(ab)\subseteq Z$.
\end{enumerate}

\begin{proof}
For (i), each common neighbor of $a,b,c$ in $G$ must lose
at least one edge to these three vertices to avoid a claw
in $G-F$.
Different common neighbors require different edge deletions,
so there are at most $k$ of them.
The second bound follows since at most $r$ vertices of
$N(c)\cap L$ are not common neighbors of $a,b,c$.

For (ii), suppose that $ab\in F$.
For each $w\in K(ab)$, choose a neighbor $c_w$ of $w$
outside $N[a]\cup N[b]$.
Since $a,b,c_w$ are independent in $G-F$, at least one of
$wa$, $wb$, and $wc_w$ belongs to $F$.
These edges are distinct for different vertices $w$,
since none of $a,b,c_w$ belongs to $K(ab)$.
None is $ab$, so $1+|K(ab)|\le |F|\le k$. We use the weaker bound
$|K(ab)|\le k$ to define candidates.

For (iii), every vertex in $K(ab)$ is the center of a claw
in $G$ and thus belongs to $Z$ by \eqref{eq:anchor}.
\end{proof}

The following observation allows us to trace a claw centered
in $R$ back to an earlier edge deletion that created it.

\obs{Ordering the deletions}\label{lem:order}
The edges of any inclusion-minimal solution $F$ can be
deleted one at a time so that each deletion removes a spoke
of a current claw.
If the center of this claw lies in $R$, an edge between
two of its leaves was deleted earlier.

\begin{proof}
Choose any claw in the current graph.
Its leaves remain independent in $G-F$, so at least one
of its spokes belongs to $F$.
Delete such a spoke and repeat until the graph is claw-free.
By the inclusion-minimality of $F$, this process deletes
all edges of $F$.

If the chosen claw is centered in $R$, it was absent
in $G$ by \eqref{eq:anchor}.
Since all three spokes were already present in $G$, at
least one edge between its leaves must have been deleted
earlier.
\end{proof}

\subsection{Localizing a Minimum Solution}\label{sec:three}

\begin{figure}[!ht]
\centering
\begin{tikzpicture}[x=1cm,y=1cm,>=stealth,every node/.style={inner sep=2.0pt}]
\node (g) at (0,0) {$G$};
\node (p) at (3.42,0) {$P$};
\node (h) at (7.12,0) {$\HH$};
\node (u) at (11.12,0) {$U$};
\node (r) at (15.14,0) {$G'$};
\foreach \s/\t/\captext/\source/\bound in {
g/p/{Lemma~\ref{prop:location}}/{\marklabel{\S\ref{sec:locating}}}/{\alpha(G[P])},
p/h/{Lemma~\ref{prop:table}}/{\marklabel{\S\ref{sec:regions}}}/{|\HH|},
h/u/{Lemma~\ref{prop:support}}/{\marklabel{\S\S\ref{sec:graphs}--\ref{sec:exclude}}}/{|U|},
u/r/{Kernel construction}/{\S\ref{sec:sample}}/{|V(G')|}}
{\draw[->,line width=.55pt] (\s)--node[above,font=\small]{\captext}
  node[below,font=\footnotesize]{\source}
  node[below=13pt,font=\footnotesize]{{$\bound=poly(k)$}} (\t);}
\end{tikzpicture}
\setlength{\abovecaptionskip}{4pt}
\caption[The kernelization framework.]{{The quantity bounded at each step and the sections establishing the bound.}}\label{fig:proof-route}
\end{figure}
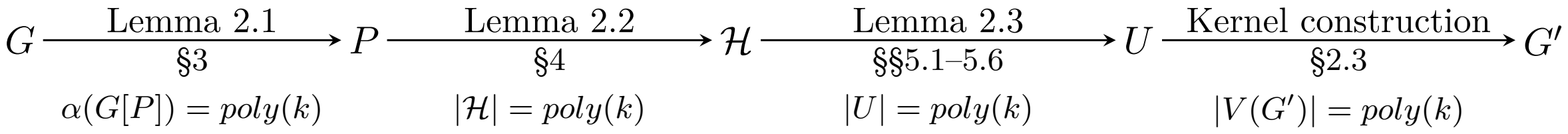

Our goal of this subsection is to compute a vertex set $U$ of size $\poly(k)$
that supports a minimum solution on every yes-instance. In the next subsection, we will construct the kernel based on $U$.
To compute $U$, we will first compute $P$ and then to $\HH$ and finially to $U$ according to three lemmas.
Figure~\ref{fig:proof-route} shows these steps. 

\noindent We first seek a set containing the endpoints of the deleted
edges within $R$ and all their neighbors in $R$.
For every edge $ab$, including edges incident with anchors,
we define its \emph{region} in the input graph as
\[
    H(ab)=(N[a]\cup N[b])\cap R.
\]
Given a \emph{search set} $P\subseteq R$, we say that a
candidate edge $ab$ in $G[R]$ is \emph{located} if
$H(ab)\subseteq P$.

All three lemmas below give the deterministic polynomial-time algorithm.

\begin{lemma}[Locating Deleted Edges,
  \protect\marklabel{full proof in \sref{sec:locating}}]
\label{prop:location}
We can compute a set $P\subseteq R$ with
$\alpha(G[P])=poly(k)$.
On every yes-instance, there exists a minimum solution $F$
such that every edge in $F\cap E(G[R])$ is located.
\end{lemma}

Greedily compute a maximal independent set $I$ in $G[P]$. By
\lref{prop:location}, $|I|\le\alpha(G[P])=poly(k)$, and the closed
neighborhoods of the vertices in $I$ cover $P$.
However, the number of distinct regions contained in $P$
may still be arbitrarily large.
To see this, take $P=R$ in the $3\times n$ array example of
\sref{sec:overview}, where $k=1$ and $n\ge 3$. Then $\alpha(G[P])=3$,
yet the $n$ located candidates $a_i b_i$ have distinct regions $A\cup
B\cup\{c_i\}$.

\begin{lemma}[Bounding the Number of Relevant Regions,
  \protect\marklabel{full proof in \sref{sec:regions}}]
\label{prop:table}
Given a set $P\subseteq R$ with $\alpha(G[P])=poly(k)$,
we can compute a family $\HH$ of $poly(k)$ subsets of $R$.
Let $F$ be any inclusion-minimal solution such that every
edge in $F\cap E(G[R])$ is located.
Then $H(e)\in\HH$ for every $e\in F$, including edges
incident with anchors.
\end{lemma}

Although $\HH$ contains only $poly(k)$ regions, their union
may contain arbitrarily many vertices, since even a single
region can be arbitrarily large.

\begin{lemma}[Selecting Vertices,
  \protect\marklabel{full proof in Section~\ref{sec:strip-selection}}]
\label{prop:support}
Given $\HH\subseteq 2^R$, we can compute a vertex set $U$
of size $(k+|\HH|)^{O(1)}$ with the following property.
Let $F$ be any solution such that $H(e)\in\HH$ for every
$e\in F\cap E(G[R])$.
Then there exists a solution $F'$ satisfying
\[
    F'\subseteq E(G[U])
    \qquad\text{and}\qquad
    |F'|\le |F|.
\]
\end{lemma}

\subsection{Constructing the Kernel}\label{sec:sample}

\begin{proof}[Proof of \tref{thm:main}]

\step{Computing the Vertex Set $U$}
We compute $P$, $\HH$, and $U$ by applying
Lemmas~\ref{prop:location}--\ref{prop:support} in sequence.
Since $|\HH|=poly(k)$, we have
$|U|=(k+|\HH|)^{O(1)}=poly(k)$.
On a yes-instance, let $F$ be a minimum solution guaranteed by
\lref{prop:location}. Since $F$ is inclusion-minimal, \lref{prop:table}
gives $H(e)\in\HH$ for every $e\in F$. \lref{prop:support} needs this
condition only for edges in $F\cap E(G[R])$. It gives a solution $F'$
supported on $U$ with $|F'|\le |F|$. Thus $F'$ is also minimum.

However, a solution to $G[U]$ may leave or create a claw in $G$
containing a vertex outside $U$.
For example, in \fref{fig:wheel}(a), the set
$U_0=V(G)\setminus\{r\}$ supports the minimum solution $\{ab,cd,ua\}$.
Yet deleting $bs$ and $ds$ makes $G[U_0]$ claw-free while leaving two
claws in $G$, centered at $a$ and $c$, both with $r$ as a leaf.
We therefore need to select additional vertices outside $U$
to determine whether deleting edges within $U$ eliminates
all claws in $G$.

\step{Selecting Representative Vertices}
Since a claw consists of four vertices, we consider all ordered
quadruples of distinct vertices in $G$.
When only edges within $U$ are deleted, whether a quadruple
induces a claw depends on its original adjacencies and the
identities of its vertices in $U$.

For each ordered quadruple, we record the adjacencies of its
six vertex pairs.
We also record the vertex at each position if it belongs to
$U$ and write $*$ otherwise.
For each distinct record, we select one corresponding quadruple.
Let $J$ be the subgraph of $G$ induced by $U$ together with
all vertices of the selected quadruples.

Consider any set $D\subseteq E(G[U])$.
Two quadruples with the same record have identical adjacencies
in the given order before and after deleting $D$.
Thus, if a quadruple induces a claw in $G-D$, the selected
quadruple with the same record induces a claw in $J-D$.
Conversely, every claw in $J-D$ is also a claw in $G-D$,
since $J-D$ is an induced subgraph of $G-D$.
Hence,
\begin{equation}\label{eq:record}
    G-D\text{ is claw-free}
    \quad\Longleftrightarrow\quad
    J-D\text{ is claw-free}.
\end{equation}

\step{Replicating Vertices Outside $U$}
The equivalence in \eqref{eq:record} applies only to deletions
within $U$.
A solution to $J$, however, may also delete edges incident
with vertices outside $U$.
We would like to keep $k+1$ copies of $J$ sharing $U$, so that at
least one copy loses only edges within $U$. Simply gluing these copies
along $U$ could create a claw. For example, if $J$ is a single edge
$xy$, $U=\{x\}$, and $k=2$, the three copies of $y$ would form the
leaves of a claw centered at $x$.

We replace each vertex $v\in V(J)\del U$ by a clique of
$k+1$ true twins $v_1,\ldots,v_{k+1}$.
Each copy has the same neighbors in $U$ as $v$.
For any two distinct vertices $v,w\in V(J)\del U$, we make
every copy of $v$ adjacent to every copy of $w$ if
$vw\in E(J)$ and add no edges between their copies otherwise.
We leave $G[U]$ unchanged and denote the resulting graph by $G'$.

For each $i\in\{1,\ldots,k+1\}$, we define the $i$th
\emph{layer} $J_i$ as the subgraph of $G'$ induced by
\[
    U\cup\{v_i:v\in V(J)\del U\}.
\]
Each layer is isomorphic to $J$, and any two distinct layers
intersect exactly in $U$.
The edges between layers ensure that the copies of each vertex
have identical closed neighborhoods.

\step{Correctness}
Suppose first that $(G,k)$ is a yes-instance.
Let $F$ be a minimum solution supported on $U$.
By \eqref{eq:record}, $J-F$ is claw-free.
Suppose that $G'-F$ contains a claw.
The copies of each vertex remain true twins after deleting $F$,
since $F\subseteq E(G[U])$. No two vertices of a claw have the same
closed neighborhood within the claw, so the claw contains at most one
copy of each vertex outside $U$.
Replacing each such copy by its original vertex gives a claw
in $J-F$, a contradiction.
Thus, $F$ is also a solution to $(G',k)$.

Conversely, let $F'$ be a solution to $(G',k)$ and put
$D=F'\cap E(G[U])$.
Since any two distinct layers intersect exactly in $U$,
each edge in $F'\del D$ belongs to at most one layer.
\rev{In particular, an edge joining copies with different indices belongs to no layer.}
There are $k+1$ layers and at most $k$ edges in $F'\del D$.
Hence, some layer $J_i$ contains no edge of $F'\del D$.
The vertices of this layer induce a copy of $J-D$ in $G'-F'$.
Since $G'-F'$ is claw-free, so is $J-D$.
By \eqref{eq:record}, $G-D$ is claw-free.
As $|D|\le |F'|\le k$, we conclude that $(G,k)$ is a yes-instance.

\step{Kernel Size and Running Time}
We first bound the number of vertices selected outside $U$.
Each such vertex corresponds to at least one occurrence of
$*$ among the distinct records.
For each of the four possible positions of $*$, there are
at most $2^6$ choices for the adjacencies and $(|U|+1)^3$
choices for the other three entries.
Consequently,
\[
    |V(J)\del U|\le 4\cdot 2^6(|U|+1)^3.
\]
Since each vertex outside $U$ is replaced by $k+1$ copies,
we obtain
\begin{equation}\label{eq:kernel}
\begin{aligned}
    |V(G')|
    &= |U|+(k+1)|V(J)\del U|\\
    &\le |U|+4\cdot 2^6(k+1)(|U|+1)^3\\
    &= poly(k).
\end{aligned}
\end{equation}

Enumerating all ordered quadruples and constructing $G'$
take polynomial time since $k<|E(G)|$.
The adjacency matrix of $G'$ and the unchanged budget $k$
can be encoded using $poly(k)$ bits.
\phantomsection\label{done:main}
\end{proof}

\section{Locating Deleted Edges}\label{sec:locating}

We prove \lref{prop:location}. In \sref{sec:locations} we search
from the neighbors of the anchors and show that the resulting
set $P$ satisfies $\alpha(G[P])=poly(k)$. In \sref{sec:cost} we
prove that on every yes-instance $P$ contains the regions of all
deletions within $R$ of some minimum solution. We use a decomposition
of $G[R]$ into cliques and strips only in the proof.

\subsection{Constructing the Search Set \texorpdfstring{$P$}{P}}\label{sec:locations}
\label{sec:expansion}\label{sec:layers}\label{sec:rank}

Write $N_R[x]=N[x]\cap R$, $N_R[A]=\bigcup_{x\in A}N_R[x]$, and
$\alpha(A)=\alpha(G[A])$. We use two elementary facts. First,
among $\binom{p+1}{2}$ vertices with no independent triple we
can find a $p$-clique. The nonneighbors of any vertex form a
clique. If there are fewer than $p$ of them, apply induction to
its neighbors. Second, in a directed graph of maximum outdegree
$d$, we can keep a fraction $1/(2d+1)$ of the vertices without
arcs between them. Repeatedly choose a vertex of minimum degree
in the underlying graph and remove it and its neighbors. The
average degree never exceeds $2d$.

\step{Local expansion}
We first cover the regions of candidate edges meeting $Z$ and
follow the first few deletions they may force.
For adjacent $x,y\in R$, let
\[
 D=N_R[x]\del N_R[y],\qquad
 M(x,y)=(N(x)\cap Z)\cup\{v\in N_R[x]:D\subseteq N_R[v]\}.
\]
The set $D$ is a clique, since two nonadjacent vertices in $D$
would form a claw with $y$ at $x$. Hence $\{x\}\cup D\subseteq M(x,y)$.
For $A\subseteq R$, let $\mathcal E(A)$ consist of $A$ and all
$y\in R$ with a neighbor $x\in A$ for which $M(x,y)$ contains a
nonadjacent pair or a candidate edge. Each application adds all
such vertices simultaneously. Let
\[
        A_0=N_R[Z],\qquad A_j=\mathcal E(A_{j-1})\quad(1\le j\le4).
\]

\begin{lemma}\label{lem:expand}
We have $\alpha(A_4)=poly(k)$. For a candidate $ab$ meeting $Z$,
$H(ab)\subseteq A_1$. If $H(ab)\subseteq A$ for a candidate
$ab$ and $w\in R$ is adjacent to both ends, then
$N_R[w]\subseteq\mathcal E(A)$ and $H(wc)\subseteq\mathcal E^2(A)$
for every candidate $wc$ in $R$.
\end{lemma}
\begin{proof}
For independent $y_i\in\mathcal E(A)\del A$, choose $x_i\in A$
and $a_i,b_i\in M(x_i,y_i)$ as in the rule. Group indices by
$\{a_i,b_i\}\cap Z$. Each $x_i$ occurs at most twice by
\eqref{eq:anchor}, so keep at least half per group with distinct $x_i$.

Among any $m$ retained indices in one group, count ordered pairs
$(i,j)$ with $x_ix_j\in E(G)$. At most $2m$ have $x_jy_i\in E(G)$
by independence. For the rest, $x_j\in N_R[x_i]\del N_R[y_i]$,
so the rule and the grouping give $x_j\in N[a_i]\cap N[b_i]$.
For fixed $i$, omit at most two indices with $x_j\in\{a_i,b_i\}$
and four with $y_j\in N_R[a_i]\cup N_R[b_i]$. Each remaining
$x_j$ lies in $K(a_ib_i)\cap R$ via $y_j$. This gives at most
$k$ choices for a candidate and none for a nonedge by
\oref{lem:danger}(iii).

Thus the average degree is at most $k+8$ in every induced
subgraph, so $m\le(k+9)\alpha(A)$. With $O(k^2)$ groups and
$\alpha(A_0)\le2|Z|$, four expansions give $\alpha(A_4)=poly(k)$.

If $a,b\in Z$, then $H(ab)\subseteq A_0$. If only $a\in Z$,
then $b\in A_0$ and $a,b\in M(b,y)$ for each neighbor $y\in R$
of $b$, so $H(ab)\subseteq A_1$.

If $H(ab)\subseteq A$, then $w\in A$. Each $y\in N_R[w]\del A$
is nonadjacent to $a,b$, so $a,b\in M(w,y)$. Hence
$N_R[w]\subseteq\mathcal E(A)$. For $y\in N_R[c]\del N_R[w]$,
we have $c,w\in M(c,y)$, giving $H(wc)\subseteq\mathcal E^2(A)$.
\end{proof}

\step{Distance layers}
Write $B_i^U(A)$ for the vertices within distance $i$ of $A\cap U$
in $G[U]$. We omit $U$ when $U=R$ and write $v$ for $\{v\}$.
We use short expansions on $L\subseteq R$ and longer ones
inside $T\subseteq L$.

Let $h=100(k+1)$. Include $v\in R$ in $L$ if a maximal independent
set in $B_2(v)$, found greedily in input order, has size at most
$2h+100$. Its closed neighborhoods cover the ball. By
\eqref{eq:anchor}, $\alpha(B_2(v))\le b=4h+200$ for $v\in L$.

Consider two induced configurations in $G[R]$. The first is a
triangle $a_1a_2a_3$ with three disjoint paths $a_ib_ic_i$
(a \emph{long net}). The second is a clique on $a_1,\ldots,a_5$
with a private leaf $b_i$ at each $a_i$. In either case call
$\{a_i\}$ the \emph{central clique}. Let $T$ consist of the
vertices of $L$ in no such central clique.

\obs{Private leaves}\label{lem:five}
Given paths $xu_iv_i$ to $45$ independent vertices $v_i$ at
distance two from $x$ in $G[R]$, five $u_i$ form a clique with
private leaves $v_i$. To see this, draw $i\to j$ for $i\ne j$
if $u_i$ is adjacent to $v_j$. Since $u_iv_i\in E(G)$, the
outdegree is at most one by \eqref{eq:anchor}. Keep $15$
indices without arcs between them. The corresponding $u_i$ are
distinct and lie in $N_R[x]$, which has no independent triple.
Since $15=\binom{6}{2}$, the clique bound above gives five
pairwise adjacent $u_i$.

\begin{lemma}[Growth of distance layers]\label{lem:layers}
For $A\subseteq L$, we have that $\alpha(B_2(A))=O(k^2)\alpha(A)$ and
$\alpha(B_r^T(A))=O(r+1)\alpha(A)$.
\end{lemma}
\begin{proof}
\cas{Two layers around $A$}
Radius-two balls about a maximal independent set in $A$ cover
$N_R[A]$, so $\alpha(N_R[A])\le b\alpha(A)$. For independent
$w_i\in B_2(A)\del N_R[A]$, take paths $p_ia_iw_i$ from $A$.
Keep at least half the indices with distinct $a_i$.

If $a_ia_j$ is an edge, $a_j$ is adjacent to $p_i$ or $w_i$
to avoid a claw at $a_i$. The first case gives $w_j\in B_2(p_i)$,
hence at most $b$ choices of $j$ per $i$. The second gives
at most two choices of $i$ per $j$. As in \lref{lem:expand},
at most $(b+3)\alpha(N_R[A])$ indices remain.

\cas{Many layers inside $T$}
In $G[T]$ every radius-two ball has independence number below
$50$. Otherwise $45$ independent vertices at distance two give
a forbidden central clique by \oref{lem:five}. Radius-two balls
about a maximal independent set in this ball cover the
radius-three ball, so its independence number is also bounded.

In a layer beyond the third from $x\in T$, take a maximal set
of vertices at pairwise distance at least four. Shortest paths
from $x$ to them must use distinct, pairwise nonadjacent
vertices in layer three.

Otherwise let $j\ge3$ be the last layer where two paths meet
or are adjacent. At an internal path vertex the neighbors in
each adjacent layer form a clique, or two give a claw with a
neighbor in the opposite layer. Thus the paths use distinct
adjacent vertices $u,v$ in layer $j$. By the distance between
endpoints, both have at least two steps left.

Their successors are nonadjacent, so neither is adjacent to
the other path's vertex in layer $j$. The predecessor $p$ of
$u$ is adjacent to $v$ to avoid a claw at $u$. Now $puv$, two
steps back from $p$ and two forward from each of $u,v$ form
a long net. By the layers and the choice of $j$, an extra edge
can only join the forward paths in consecutive layers. This
violates the clique property at the later vertex or, if it is
an endpoint, puts the endpoints within three steps.

Thus there are only constantly many paths. By maximality,
radius-three balls about their endpoints cover the layer.
Summing over the layers of balls of radius $r+1$ about a maximal
independent set in $A\cap T$ gives the bound $O(r+1)\alpha(A)$.
\end{proof}

\step{Weighted walks}
We combine the two distance expansions in an operator $\mathcal D$.
The cost bound in \sref{sec:cost} explains the choice of constants.
Let $r_*=(8k+2)(4k+15)$ and
\begin{equation}\label{eq:move}
 \mathcal D(A)=B_1^L(A)\cup B_{r_*}^T(A),\qquad
 S_*=\mathcal D^{100}(A_4\cap L).
\end{equation}
Group the vertices of $R$ by equality of $N_R[x]$. Each class
is a clique, and two classes are completely joined or have no
edges between them. Order the classes by decreasing size, using
input order to break ties. Start at each class meeting $S_*$
whose closed neighborhood meets at most $k+6$ classes.

For adjacent classes $U,V$ with $x\in U$ and $y\in V$, rank $V$
only among the classes in the common closed neighborhood of
$x,y$. The move from $U$ to $V$ costs $4r_U(V)$, where
\begin{equation}\label{eq:rank}
 r_U(V)=1+|\{Q:Q\text{ is a class before }V,\ Q\subseteq N_R[x]\cap N_R[y]\}|.
\end{equation}
This rank limits the number of cheap moves from $U$, even if
$U$ has many neighbors, as we show in \lref{lem:cover}.
The cost of a walk is the product of its step costs, with the
empty walk costing one. Let $V_*$ be the union of classes reached
from the starts at cost at most $D_*=2^{24}(k+10)(2k)^{801}$.
One last expansion gives the search set
\begin{equation}\label{eq:P}
 Y_*=\mathcal D^{100}((S_*\cup V_*)\cap L),\qquad P=A_4\cup B_2(Y_*).
\end{equation}
\begin{lemma}\label{lem:cover}
We can compute $P$ in polynomial time and $\alpha(P)=poly(k)$.
\end{lemma}
\begin{proof}
\cas{Counting walks}
Among the neighbors $V$ of $U$ with $r_U(V)\le p$, repeatedly
choose the last class and remove it and its remaining neighbors.
Each step removes at most $p$ classes by the rank definition.
Three choices give a claw at a vertex of $U$, so at most $2p$
neighbors have rank at most $p$.

Thus the $j$th cheapest move costs at least $2j$. Give each
walk of cost $c$ weight $c^{-2}$. Its one-step extensions have
total weight at most $c^{-2}\sum_{j\ge1}(2j)^{-2}<c^{-2}/2$.
From each start the total weight is at most $1+1/2+\cdots=2$,
so at most $2D_*^2$ walks cost at most $D_*$.

\cas{Counting starts and computing $P$}
By Lemmas~\ref{lem:expand} and~\ref{lem:layers},
$\alpha(S_*)=poly(k)$. Pick one vertex of $S_*$ per start.
A maximal independent set among them covers all starts by closed
neighborhoods, each meeting at most $k+6$ classes. Hence we have
at most $(k+6)\alpha(S_*)$ starts and $V_*$ is a union of
$poly(k)$ cliques. Apply \lref{lem:layers} to \eqref{eq:P}
to bound $\alpha(P)$.

Find $T$ by inspecting sets of at most ten vertices. Initialize
costs to one at starts and infinity elsewhere. Compute minimum
costs for walks of at most $i$ steps from those for $i-1$.
Discard products above $D_*$, so finite costs use $O(\log k)$
bits. A cheapest walk repeats no class, so $|R|$ rounds suffice.
\end{proof}

\subsection{Cliques and Strips}\label{sec:decomposition}\label{sec:split}

We decompose $G[R]$ into cliques and strips (\fref{fig:representation}).
Each overlap of two chosen cliques is one class, so moving between
two overlaps in a chosen clique is a search step in \sref{sec:locations}.
Our decomposition is self-contained and motivated by the structure of claw-free
graphs \cite{cs,hermelin}.
We seek a family of maximal cliques $K_g$ in $G[R]$ with the
following properties.
An \emph{overlap} $gi=K_g\cap K_i\ne\varnothing$ has ends $g,i$.
Each vertex in $gi$ belongs to no other chosen clique and has
closed neighborhood $K_g\cup K_i$ in $G[R]$.

Partition the vertices outside all overlaps into \emph{strips}
$\sigma$. A strip meets at most two chosen cliques $K_g$, its
\emph{ends}. At each end the \emph{terminals} $T_g=\sigma\cap K_g$
form an end clique. The other vertices of $\sigma$ constitute
its \emph{interior} $J$. Edges in no $K_g$ are \emph{strip edges}.
They lie within strips and connect each strip. At each terminal
the neighbors along strip edges, its \emph{strip-side neighbors},
form a clique. In particular, adjacent terminals at different
ends have the same neighbors in $J$. It follows that if
$J\ne\varnothing$, then $J$ is connected and every terminal has a neighbor in $J$.

\begin{figure}[!htb]
\centering
\begin{tikzpicture}[
  font=\small,
  v/.style={draw=graphline,fill=white,circle,minimum size=15pt,
    inner sep=0pt,line width=.55pt},
  term/.style={v,draw=black,line width=.9pt,fill=graphshade},
  cliqueedge/.style={draw=black!70,line width=.8pt},
  strip/.style={draw=black,line width=1.55pt}]
 \begin{scope}
   \fill[graphlight] (-2.72,0)--(-.73,1.03)--(-.73,-1.03)--cycle;
   \fill[graphshade] (-.73,1.03)--(1.32,0)--(-.73,-1.03)--cycle;
   \node[term] (a) at (-2.72,0) {$a$};
   \node[v] (x) at (-.73,1.03) {$x$};
   \node[v] (y) at (-.73,-1.03) {$y$};
   \node[v] (t) at (1.32,0) {$t$};
   \node[term] (b) at (2.64,-1.12) {$b$};
   \node[v] (p) at (-1.74,-2.00) {$p$};
   \node[v] (q) at (1.12,-2.00) {$q$};
   \draw[cliqueedge] (a)--(x)--(t)--(y)--(a) (x)--(y)
        (t)--node[above right,inner sep=2pt,text=black] {$K_i$} (b);
   \draw[strip] (a)--(p)--node[above,text=black] {$\sigma$} (q)--(b);
   \node at (-1.48,0) {$K_g$};
   \node at (.05,0) {$K_h$};
   \node at (0,-2.70) {(a) The graph $G[R]$};
 \end{scope}
 \begin{scope}[xshift=7.65cm]
   \foreach \u/\xx in {a/-1.86,x/-1.16,y/-.46,t/.24,b/.94,p/1.64,q/2.34}
     \node at (\xx,1.03) {$\u$};
   \draw[graphline!60,thin] (-2.96,.68)--(2.71,.68);
   \foreach \r/\yy in {g/.30,h/-.32,i/-.94}
     \node at (-2.58,\yy) {$K_{\r}$};
   \node at (-2.58,-1.56) {$\sigma$};
   \foreach \xx/\yy in {-1.86/.30,-1.16/.30,-.46/.30,
       -1.16/-.32,-.46/-.32,.24/-.32,.24/-.94,.94/-.94}
      \fill[black] (\xx,\yy) circle (2.1pt);
   \foreach \xx in {-1.86,.94,1.64,2.34}
      \fill[black] (\xx,-1.56) ++(-1.9pt,-1.9pt) rectangle ++(3.8pt,3.8pt);
   \draw[graphline!60,thin] (-2.96,-1.94)--(2.71,-1.94);
   \node at (0,-2.70) {(b) Clique and strip membership};
 \end{scope}
\end{tikzpicture}
\caption{The overlap $gh$ consists of $x,y$. The strip $\sigma$ has
terminals $a,b$, interior $\{p,q\}$, and strip edges $ap,pq,qb$
shown in bold.}
\label{fig:representation}
\end{figure}

In the \emph{augmented strip}, add at each end a temporary
vertex adjacent only to the terminals of that end and to a new
private leaf.
\begin{lemma}\label{lem:split}
Such a decomposition exists in which every central clique of
\sref{sec:layers} in an augmented strip, with all $a_i\in\sigma$,
lies in one end clique.
\end{lemma}
\begin{proof}
\cas{Finding a clique along which to split}
In a claw-free graph with either configuration of
\sref{sec:layers}, let $Q=\bigcap_i N[a_i]$. Each $v\in Q$
is adjacent to at most one $b_i$, or two and a third $a_j$
give a claw. Thus $Q$ is a clique. For two nonadjacent members,
some $b_i$ nonadjacent to both would give a claw at $a_i$.

If $x\notin Q$ is adjacent to $a_i$, then $x\in N[b_i]$.
Otherwise $x,b_i$ and an $a_j$ nonadjacent to $x$ give a claw
at $a_i$. Since the $b_i$ are independent, $x$ is adjacent
to at most two of the $a_i$.

We claim that $N(v)\del Q$ is a clique for $v\in Q$. For two
nonadjacent members $x,y$, each $a_i$ must be adjacent to $x$
or $y$ to avoid a claw at $v$. This leaves the long net with,
say, $x$ adjacent to $a_1,a_2$. Then $x$ is adjacent to $b_1,b_2$
and nonadjacent to $c_1,c_2$ to avoid claws at $x$ with
$b_2,a_1$ or $b_1,a_2$. Also $v$ is adjacent to one of $b_1,b_2$,
say $b_1$. Now $y$ is adjacent to $a_3,b_3$ but nonadjacent
to $a_2$, or $v,b_2,b_3$ give a claw at $y$. Testing $y,a_2,b_1$
at $v$, $x,y,c_1$ at $b_1$ and $v,b_3,c_1$ at $y$ forces
$yb_1,yc_1,vc_1$ in turn. But $c_1,x,a_3$ give a claw at $v$.

\cas{Splitting a strip}
Start with the components of $G[R]$ as strips, temporarily
allowing any number of ends. The terminal property makes the
augmented strips claw-free. For a central clique violating
the lemma, take $K_g=Q$ in the augmented strip. No temporary
vertex lies in $Q$. For $x\in Q\cap T_h$, its temporary neighbor
forces all strip neighbors outside $Q$ into $T_h$ by the claim.
Thus $N_R[x]=K_h\cup Q$.

Each old end contains at most one $a_i$. Otherwise, with
$a_i,a_j$ inside and $a_\ell$ outside, the terminal property
forces $b_ia_\ell$. A vertex outside the strip can be adjacent
to the $a_i$ only through at most two old ends. Hence $Q$ is
maximal in $G[R]$. Remove the new overlaps, take the rest of
$Q$ as a new end clique and restrict the ends to each component
of strip edges. The claim preserves the terminal property.
Each split covers a new edge.

\obs{Three terminals}\label{obs:arms}
If a strip has at least three ends, it contains an induced
triangle with disjoint paths, possibly trivial, to three distinct
ends. Take a smallest tree of strip edges meeting three ends.
Each leaf's end occurs only once.

With three leaves no internal vertex is a terminal. Exactly
one pair of neighbors of the branch vertex is adjacent, since
zero gives a claw and two allow removal of the branch vertex.
Any other chord lets us omit a degree-two vertex.

If the tree is a path, internal terminals belong to the third
end. The neighbors of each are joined by a strip edge, so only
one such terminal occurs. Any other chord lets us omit a
vertex, adding this terminal back if necessary.

Extend the paths by the temporary vertices and private leaves.
Their first two edges give a long net whose central clique
lies in no single end clique. Thus every strip has at most
two ends when splitting stops.
\end{proof}

Each vertex belongs to at most two pieces, which together cover
its closed neighborhood in $G[R]$. Take a maximal independent
set in $G[P]$. Its closed neighborhoods cover $P$, so the pieces
containing its vertices cover $P$ with at most $2\alpha(P)$
cliques and strips.

The lemma also applies to a central clique in a strip with paths
extending into $G[R]$. Replace the first vertex outside by the
temporary vertex at the end used and the next, if needed, by
its private leaf. Two paths cannot leave through one end and
no new adjacency arises.

Each overlap is exactly one class of \sref{sec:rank}. Its members
have identical closed neighborhoods, and maximality forces any
vertex with that neighborhood into both cliques. For distinct
overlaps $gu,gj$ with $x\in gu,y\in gj$,
\begin{equation}\label{eq:common-classes}
 N_R[x]\cap N_R[y]=K_g\cup(K_u\cap K_j).
\end{equation}

\subsection{The Starting Classes}\label{sec:marks}

We next identify the overlaps and strip interiors reached by
the initial expansions, before the weighted walks begin.
Call an end $g$ \emph{high} if $\alpha(N_R[K_g])>h$ and
\emph{ordinary} otherwise. An overlap is ordinary if both ends
are ordinary and \emph{peripheral} otherwise. A clique is
\emph{fixed} if all its edges are fixed, and \emph{variable}
otherwise.

\begin{lemma}[High and ordinary ends]\label{lem:degree} 
(i) High cliques are fixed. For $x\in ug$ with $u$ high, the
neighbors of $x$ in $K_g\del K_u$ that remain in the final
graph form a clique there.
(ii) Ordinary overlaps and terminals at ordinary ends lie in $L$,
and each interior lies in $T$.
\end{lemma}
\begin{proof}
A candidate $ab$ in $K_u$ gives
$N_R[K_u]\subseteq H(ab)\cup N_R[K(ab)\cap R]$, of independence
number at most $4+2k<h$. Thus high cliques are fixed.

For high $u$ and distinct $a,b\in R\del K_u$, some $z\in K_u$
is nonadjacent to both. Otherwise $N_R[K_u]\subseteq
K_u\cup N_R[a]\cup N_R[b]$, since the neighbors in $R\del K_u$
of each vertex of $K_u$ form a clique, contradicting the choice
of $u$. Now take $a,b\in K_g\del K_u$ with $xa,xb\in E(G-F)$.
Since $xz$ is fixed, $ab\in E(G-F)$ to avoid a claw at $x$.

For $v$ in an ordinary overlap $gi$, $B_2(v)\subseteq N_R[K_g]\cup N_R[K_i]$.
For $v\in J$ or a terminal at ordinary $g$, set aside $N_R[v]$
and, for a terminal, $N_R[K_g]$. If $45$ independent vertices
remain in $B_2(v)$, the five intermediate vertices of
\oref{lem:five} lie in the strip and hence in one end clique by
\lref{lem:split}. Each has two nonadjacent neighbors outside
that end, $v$ and its private leaf, a contradiction. Thus
$\alpha(B_2(v))\le h+46$. No central clique meets $J$ by
\lref{lem:split}.
\end{proof}

\step{Distances in a strip}
To control distances we temporarily shorten the interiors.
For each $J$, let $E$ be the set of vertices in $J$ adjacent
to a terminal or an anchor. Omit the vertices at distance greater than $2k+2$
from $E$ in $G[J]$, omitting all of $J$ if $E$ is empty. Call the
resulting induced graph $\widetilde G$ and take the components
of strip edges as strips again. The search of \sref{sec:locations},
including the sets $L,T$ and the ranks in \eqref{eq:rank}, is
always computed in the original graph.

\begin{lemma}[Short interiors]\label{lem:short}
Every minimum solution of $\widetilde G$ is minimum in $G$.
In $\widetilde G$ each nonempty interior has diameter below $r_*$
in its own graph.
\end{lemma}
\begin{proof}
In either graph, an endpoint in $J$ of the $j$th deletion in
\oref{lem:order} is within distance $2j$ of $E$. If the claw
contains a terminal or anchor, the distance is at most one.
Otherwise it lies in $J$, and an earlier leaf edge is within
two steps through the center. The bound follows by induction.

Every solution in $G$ restricts to $\widetilde G$. Conversely,
after a minimum solution in $\widetilde G$, put back the omitted
vertices. None is adjacent to an anchor, so none lies in an
original claw. A new claw using one requires a deleted leaf
edge within distance two in $J$, contradicting the bound.

A maximal set of terminal neighbors in $J$ at pairwise distance
at least six has size at most two. Otherwise keep $J$ and three
corresponding terminals, omitting edges among them. Their
neighborhoods in $J$ are disjoint cliques, so \oref{obs:arms}
applies with separate ends. If two paths had length at most
two, replacing the terminals by the chosen vertices would give
a path of length at most five in $J$. Thus at most one path
is short. Take two steps along each, extending the short path
by its temporary vertex and leaf if needed. This long net in the
original augmented strip has at most one terminal, contradicting
\lref{lem:split}.

Add a maximal independent set of neighbors in $J$ of each
anchor to these centers. By \eqref{eq:anchor}, at most
$2+2|Z|$ balls of radius five cover $E$. The paths to $E$
remain, so the same centers cover the remaining part of $J$
at radius $2k+7$. In each component, a chain of distinct balls
meeting or joined by an edge gives diameter at most
$(2+2|Z|)(4k+15)-1<r_*$.
\end{proof}

\step{Marked ends}\phantomsection\label{sec:record}
Any path from an anchor or a vertex of a chosen clique to an
omitted vertex must enter the corresponding interior through $E$.
Thus no vertex within distance two is omitted. For every edge
at an anchor or a chosen clique, all common neighbors and their
neighbors remain, so its status as fixed or candidate is unchanged.
Classes meeting a chosen clique keep their sizes and relative order
since, by maximality, no outside vertex can acquire the closed
neighborhood of one inside it.

Call $x\in K_g$ \emph{safe} at $g$ if $K_g\cup(N(x)\cap Z)$
is a fixed clique. In $\widetilde G$ call a strip \emph{special}
if some interior vertex or unsafe terminal is adjacent to an
anchor. Mark the ordinary ends of
\begin{enumerate}
\item ordinary overlaps or end cliques containing a vertex
adjacent to an anchor,
\item peripheral overlaps containing a vertex adjacent to an
anchor and unsafe at the high end, and
\item special strips.
\end{enumerate}
An ordinary overlap with a marked end is a \emph{seed}. A strip
is \emph{parallel} to an overlap if they have the same two ends.
To \emph{lock} a strip means to keep its strip edges as in the
final graph when we later restore deletions. Initially lock all
special strips, strips with a marked variable end, strips with at
least one end and all ends marked, and strips parallel to seeds.
An ordinary end is \emph{near} if it belongs to an initially
locked strip or is at distance at most $60$ from a marked end
via ordinary overlaps.

\begin{lemma}[Reaching the marked ends]\label{lem:near}
$S_*$ contains all $K_g\cap L$ for near $g$ and all special strip interiors.
\end{lemma}
\begin{proof}
In (i) we start in $A_0\cap L$ by \lref{lem:degree}(ii).
For unsafe $x\in K_u$ adjacent to an anchor and
$y\in N_R[x]\del K_u$, the neighbors of $x$ in $R\del K_u$
form a clique. Thus $N_R[x]\del N_R[y]\subseteq K_u$ and
$K_u\cup(N(x)\cap Z)\subseteq M(x,y)$, giving $y\in A_1$.
In (ii) this covers $K_g\del K_u$ for $x\in gu$. Members of
$gu$ have the same radius-two ball, hence the same membership in $L$.

In (iii) we reach an interior vertex in $A_1\cap T$ or, for
empty interior, a terminal in $A_1$ at each ordinary end.
One application of $\mathcal D$ covers a nonempty interior by
\lref{lem:short}, then two cover the ordinary terminals and
$K_g\cap L$. From a marked end, crossing an initially locked
strip to another ordinary end takes at most four applications.
Each ordinary overlap takes one more. Thus the $100$ applications
in \eqref{eq:move} suffice.
\end{proof}

\subsection{Stopping the Propagation of Deletions}\label{part:stop}

Fix a minimum solution $F$ of $\widetilde G$. Starting at the
seeds, we expose its effect on successive overlaps. To stop,
we keep the deletions already exposed, restore those farther
away, and repair the boundary. Optimality bounds the number of
restored edges by the cost of the repair.

Until the proof of \lref{prop:location}, write $G$ for
$\widetilde G$ and restrict $R$ accordingly. The search sets
and ranks still refer to the original graph.

\step{Treating an overlap as one vertex}
If no member of an overlap $t$ is adjacent to an anchor, its
members have identical closed neighborhoods in the input.
Restore all edges within $t$. Choose $u\in t$ minimizing
$|\{v\notin t:uv\in F\}|$ and give every member the external
neighbors of $u$ in $G-F$. This uses only input edges and
cannot increase $|F|$. A claw could use at most one copy,
so it would already have existed. Repeating this operation
preserves earlier equalities and gives another optimum $F$.

Represent each such $t$ by one vertex of weight $m_t=|t|$.
Deleting $tu$ deletes all $m_tm_u$ corresponding edges. If any
member of an overlap has a neighbor in $Z$, keep its members
separate, each of weight one.

\step{Advancing through ordinary overlaps}
Define $d(t)$ as the distance from $t$ to the seeds, where two
ordinary overlaps are adjacent for this distance if they share an
end. Unless stated otherwise, adjacency in the process refers to
$G-F$. Initially the seeds are \emph{old}. The other ordinary
overlaps are \emph{new} until added. For now we consider only
ordinary neighbors. An old overlap is \emph{settled} when it has
no new neighbor.

A \emph{triangle} consists of three pairwise adjacent ordinary
overlaps $gi,gj,ij$ on three distinct ends. It is
\emph{unfinished} if it has both old and new members. Its old
members are then \emph{active}. An ordinary overlap with a
neighbor in $Z$ in the input has both ends marked, so all its
ordinary neighbors are seeds. Thus each member of an unfinished
triangle is represented by one vertex.

\cas{Neighbors at opposite ends}
For an ordinary overlap $t=gi$ represented by one vertex, let
$A_g(t)$ and $A_i(t)$ be the sets of its ordinary neighbors at
$g$ and $i$, respectively. At the level of overlaps, the only
possible neighbor of $gh$ on the opposite side is $ih$.
We call an edge between the two sides a \emph{match}.

If $t$ lies in an unfinished triangle $gi,gj,ij$, these edges
form a matching under the representation above. Indeed,
suppose $gh,ih$ occur on the two sides and some $x\in gh$ has
a neighbor $a\in Z$ in $G$. Then $g,h$ are marked, so $gi,gj$
are seeds. Hence $ij$ is new, $i,j$ are unmarked and $h\ne j$.
Take $y\in ih$ and $u\in gj$. Their ends are disjoint, so
$yu\notin E(G)$. Neither is adjacent to $a$ in $G$, since that
would mark $i$ or $j$. But $xy,xu\in E(G)$ by the cliques at
$h,g$. Thus $a,y,u$ form a claw at $x\in R$ in $G$, contrary
to \eqref{eq:anchor}. The other side is symmetric.
Hence both overlaps of every match are represented by single
vertices. The same holds at any nonseed, since both its ends
are unmarked.

In either case, every neighbor opposite a nonadjacent pair
must match one member of the pair to avoid a claw at $t$.
If there are at least two opposite neighbors, there are exactly
two and their matches determine the pair uniquely.

A seed may add its new neighbors if there are one or two and
each is in a triangle with it and another seed. In a
\emph{single step}, an old nonseed adds the new members of an
unfinished triangle containing all its new neighbors. In either
case the overlap taking the step settles.

\begin{figure}[!htb]
\centering
\begin{tikzpicture}[x=1cm,y=1cm,font=\small,
 vertex/.style={circle,draw=graphline,fill=white,minimum size=5.1mm,inner sep=.65pt},
 edge/.style={draw=graphline,line width=.85pt}]
 \foreach \n/\xx in {1/0,2/4.83,3/9.66} {
   \begin{scope}[xshift=\xx cm]
   \coordinate (P) at (-1.35,1.05);
   \coordinate (Q) at (-1.35,-1.05);
   \coordinate (W) at (1.35,1.05);
   \coordinate (Z) at (1.35,-1.05);
   \coordinate (T) at (0,0);
   \ifnum\n=1
     \fill[graphlight] (P)--(T)--(W)--cycle;
     \fill[graphshade] (Q)--(T)--(Z)--cycle;
     \draw[edge] (P)--(W) (Q)--(Z);
     \node at (0,.67) {$K_g$};
     \node at (0,-.67) {$K_i$};
     \node[left=1pt] at (-1.35,0) {$K_h$};
     \node[right=1pt] at (1.35,0) {$K_j$};
     \node at (0,-1.78) {(a) Before deletion};
   \fi
   \ifnum\n=2
     \draw[graphline,thick,dashed] (P)--(W)
       node[midway,fill=white,inner sep=1pt] {$\times$};
     \draw[graphline,thick,densely dotted] (Q)--(Z);
     \node at (0,-1.78) {(b) After deletion};
   \fi
   \draw[edge] (T)--(P)--(Q)--(T)--(W)--(Z)--(T);
   \ifnum\n=3
     \foreach \x/\a in {P/t,Q/w,W/r,Z/v,T/z}
       \node[vertex] at (\x) {$\a$};
     \node at (0,-1.78) {(c) A simultaneous step};
   \else
     \foreach \x/\a in {P/p,Q/q,W/w,Z/z,T/t}
       \node[vertex] at (\x) {$\a$};
   \fi
   \end{scope}
 }
\end{tikzpicture}
\caption{Two triangles meeting at $t$ before and after deletions.
Under the hypotheses of \lref{lem:link}, including $d(t)\ge10$,
$pw$ is absent in (b), while $qz$ may remain. Panel (c) shows
only the edges of the two triangles of a simultaneous step with
middle member $z$. If $t,r$ are partners, $tr$ is also present.}
\label{fig:triangles}
\end{figure}
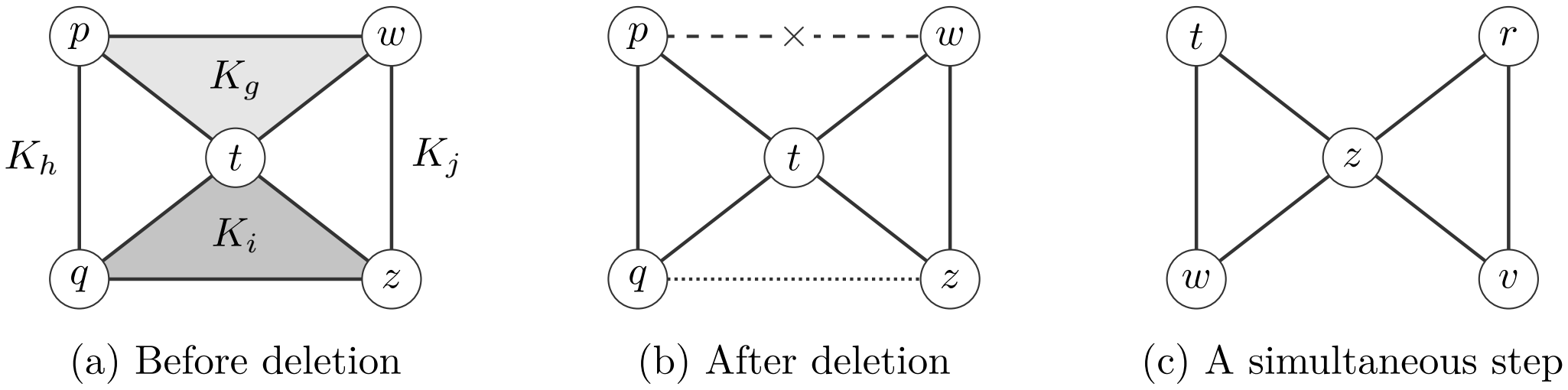

If $p=gh$ adds $t=gi$ in $pqt$ with $q=hi$, call
$pqt$ the \emph{first triangle} of $t$. Its \emph{parent} is $p$
and its \emph{partner} is $q$. The \emph{inherited end} $g$ is
shared with $p$ and the \emph{partner end} $i$ with $q$
(\fref{fig:triangles}).

\step{Simultaneous steps}
Use the old and new overlaps at the start of each step to
determine all its additions, then make them together.
Suppose $t=gi,r=hi$ were added together with partner end $i$
(\fref{fig:triangles}(c)). Let $z=ij$ be new and let $w=gj,v=hj$.
Suppose $twz,rvz$ are triangles containing all new neighbors
of $t,r$, respectively. At $i$ each of $t,r$ is adjacent only
to its partner and $z$. Suppose also that the parents of $t,r$
are nonadjacent to $w,v$, respectively. Then any step adding
$z$ must add all new members of $\{w,z,v\}$. This is a
\emph{simultaneous step}. If the \emph{outer} member $w$ is new,
its parent is $t$. Likewise, if $v$ is new, its parent is $r$.
For the \emph{middle} member $z$ use either triangle and the
corresponding parent.
Both $t$ and $r$ settle.

\cas{Why the rule is unambiguous}
A middle member already has two old neighbors at its partner
end. A seed adds its new neighbors at its unmarked end, which
they inherit. Thus $t,r$ are either partners from a single step
or outer members of an earlier simultaneous step with a common
partner. In the latter case they are nonadjacent, since each
has only its partner and $z$ as neighbors at $i$.

In the first case $A_i(z)=\{t,r\}$. A third neighbor there
would be nonadjacent to both $t,r$, giving two nonadjacent
pairs on one side while $w,v$ lie on the other. In the second
case the nonedge $tr$ gives $A_j(z)=\{w,v\}$ by matching.
Thus the only triangles through $z$ are $twz,rvz$. Neither
contains two seeds. A single step adding $z$ must use one of
these triangles.

If $w$ is new, $t$ is the only old member of $twz$. Any pair
requiring the simultaneous addition of $z$ must therefore use
$t$ and the same $r$, determined by the step that added $t$.
If $w$ were itself required as a middle member, the same
two-triangle argument at $w$ would make $twz$ one of its two
triangles. Then $w$ would be a new neighbor of $t$ at its
partner end, where its only new neighbor is $z$. The argument
for $v$ is identical. If $w,v$ are both old, all choices add
just $z$ and we may use any eligible pair. Thus the rule
requires no further additions.

Finally, two new outer members $gj,hj$ cannot belong to a
triangle together. Its third member would be $gh$. When $t,r$
are partners, $gh$ settled on adding them. Otherwise the earlier
pair of outer members gives the same $gh$, and tracing back
reaches a pair of partners. Thus $gh$ was already settled.
For two partners added in a single step, the third member is
the overlap that added them. For a middle and a new outer
member, it is the parent of the outer member. Hence any triangle
containing two members added in a single or simultaneous step
is complete after that step.

\subsubsection{Active Overlaps}\label{sec:link}
In the notation of \fref{fig:triangles}(a), let $t=gi$ have
first triangle $pqt$ and unfinished triangle $twz$, where
$p=gh,q=hi,w=gj,z=ij$. Let $E_t=A_g(t)\del\{p,w\}$.
\begin{lemma}[Neighbors of an active overlap]\label{lem:link}
If $d(t)\ge10$, then
\begin{equation}\label{eq:link}
 A_i(t)=\{q,z\},\quad A_g(t)=\{p,w\}\cup E_t,\quad
 \text{$pw$ is the only nonedge in $A_g(t)$.}
\end{equation}
All of $E_t$ is old. Thus $t$ settles on completion of $twz$.
A middle cannot be active. Two old members of $twz$ have no
common old ordinary neighbor.
\end{lemma}
\begin{proof}
If $p,w$ are nonadjacent, matching gives \eqref{eq:link}.
Then each member of $E_t$ is adjacent to the settled $p$ and
is old. This applies when $t$ is first in $twz$, since $w,z$
were new when $p$ settled.

For the moment, take the earliest member of each first triangle
as parent. We return to the recorded parent at the end of the
proof. At distance at least three, this earliest member is unique.
Indeed, a seed step cannot reach the two earlier members there,
and two members added together in any other step complete their
triangle. When the earliest member was added, the other two were
new. By the preceding paragraph these were its only new neighbors,
one at each end. It thus has at most one child at each end and
settles when the triangle is completed.

\cas{Why $p$ and $w$ are nonadjacent}
Consider two triangles sharing a new member $x$. Let $a,b$
be old members at the same end of $x$, one in each triangle,
both satisfying \eqref{eq:link}. Suppose $a,b$ are adjacent.
If $a$ inherited this end from $p'$, then $p'$ is adjacent
to $b$ but nonadjacent to $x$. The nonedge $p'x$ forces the
same parent at $b$, yet $p'$ cannot add both at that end.

Thus $a,b$ are partners. Neither is a middle, since
\eqref{eq:link} allows only two triangles and both would
already be complete. Two outer members share no triangle, so
a single step added $a,b$ together. At their partner end
\eqref{eq:link} leaves each only the other and $x$. At each inherited end the parent
is nonadjacent to the other member of the unfinished triangle,
and all extra neighbors are old. Thus the simultaneous step
adding $x$ must complete both triangles.

Now let $d(t)\ge4$. If $p,w$ were adjacent, $w$ would be old
when $p$ settled on adding $t$. It could not have been added
with $t$, since $z$ is still new. Just before adding $t$, both
$p$ and $w$ satisfied \eqref{eq:link} by the first paragraph,
being first in $pqt$ and $wtz$. With $x=t$, the preceding
argument would add $z$ as well.
This proves \eqref{eq:link} for the temporary parent.

\cas{Excluding a common old neighbor}
Let $a,x$ be old in $axc$, in that order, with $c$ new. A
common old neighbor $d$ must be at their common end. It was
old before $x$ was added, since only $x,c$ could then be new
neighbors of $a$ by \eqref{eq:link}.

Write $xbr$ for the first triangle of $x$, with $b$ at this
end. Then $b$ was old too. Otherwise $r$ settled on adding $x$
and is nonadjacent to $c$. Matching at $x$ leaves only $a,b$
on this side, forcing the old $d$ to equal the new $b$.

Just before adding $x$, the preceding argument forces $a,b$
to be nonadjacent since $c$ is still new. Then $b,d$ are
adjacent since both are nonadjacent to $c$ at $x$. If $a$
inherited this end from $p'$, then $d$ is adjacent to $p'$ by
\eqref{eq:link}. At $d$ no opposite neighbor can match both
disjoint nonedges $p'x,ab$, yet its first triangle supplies
one. Likewise $b$ did not inherit this end. Thus $d$ is the
partner of both. It could not settle before $x$ was added,
so all three were added together, with $d$ in the middle.
Again $c$ had to be added with $x$.

The distance bounds hold since $a,x$ are within one step of
$t$ and $b,d$ within two. Either possible parent was active
and settled on adding $t$. If adjacent to $w$, it would be
a common old neighbor of $t,w$. Thus \eqref{eq:link} holds
for either parent. It allows only two triangles, both already
complete for a middle.
\end{proof}

We next bound the number of neighbors of an active overlap.
We will also use the last part of the lemma in \sref{sec:cost}
to bound the number of consecutive moves through recent ends.

\begin{lemma}[At most one extra neighbor]\label{lem:extra}
Let $d(t)\ge30$. Then $t$ has at most five ordinary neighbors.
If $E_t\ne\varnothing$, then $w,z$ are new and $E_t=\{e\}$.
Here $e=gb$ was added with $p$ by $d=hb$ in a single step,
was never active and has $A_g(e)=\{p,t,w\}$, $A_b(e)=\{d\}$.
In this case only $z$ can be an active child of $t$. If it is,
$q\in E_z$ and $z$ has no active child.
\end{lemma}
\begin{proof}
For $e\in E_t$, $|A_g(t)|\ge3$ forces $qz$ by matching.
Now $e$ is adjacent to $t,w$ and $q$ to $t,z$, so $w,z$ are
new by \lref{lem:link}. Since $p$ settled and $t$ is not a
middle, $e$ was old before $t$. Its first triangle had to
match $p$ or $w$, hence used $p,d$. As $p$ was still adjacent
to the new $t$, it was added with $e$. Neither was a middle,
since $p$ was active and a second triangle at $e$ would use
$w$. Thus $e$ is unique.

Three neighbors at its partner end keep $e$ inactive, so
$w$ has no match at $b$. All neighbors at $g$ except $p$
are nonadjacent to $d$, hence form a clique. Any further
one belongs to $E_t$ since it is adjacent to $t,w$. An active
$w$ would need a neighbor at $g$ adjacent to $e$ but not to
$t$, which is impossible. If $z$ is active, $q\in E_z$ since
$q$ is adjacent to $t,z$. An active child of $z$ would have
$w$ as extra neighbor with only one neighbor at $g$, yet $w$
is adjacent to $t,e$ there. We use \lref{lem:link} only within
three steps of $t$.
\end{proof}

\subsubsection{Closing an End}\label{sec:lock}
To stop the process we must also account for terminals and
peripheral overlaps. A peripheral overlap is old if both ends
are high or its ordinary end is marked or contains an old
ordinary overlap. Otherwise it is new. When an ordinary overlap
is added, lock its parallel strips if it is inactive at the end
of that step. An unlocked strip has no interior vertex adjacent
to an anchor in $G$. Its terminals adjacent to anchors in $G$
are safe, and its marked ends are fixed.

At a marked ordinary end all vertices are old. At any other
ordinary end a terminal $u$ is old exactly when its strip is
locked and $uv\in E(G-F)$ for some strip-side neighbor $v$.
An ordinary overlap parallel to a locked strip there is old.
For an initial lock it is a seed, and a later lock occurs when
the overlap is added. In particular, vertices can only change
from new to old.

\step{Two conditions for stopping}
At an ordinary end, an old vertex is \emph{open} if it is
adjacent to a new vertex there, and \emph{closed} otherwise. This status is
local to the end. We intend to make the new and open vertices
at each end a clique. To cover the resulting neighborhood of an
old ordinary overlap by two cliques, impose the following
conditions, ignoring the vertices of the overlap itself.
\begin{enumerate}[label=\textnormal{(C\arabic*)}]
\item\label{cond:both} If both ends are open, neither has a closed neighbor.
\item\label{cond:one} If one end alone is open, its closed neighbors
and all opposite neighbors form a clique.
\end{enumerate}

\begin{lemma}[When a step is necessary]\label{lem:steps}
If a condition fails at an old ordinary overlap, we can take a
step there. Every parent in that step settles even when all
neighbors are counted.
For $d(t)\ge30$, a condition fails at $t$ exactly when $t$ is
active. In this case neither $t$ nor the possible $e$ in
\lref{lem:extra} is adjacent to a terminal or a peripheral overlap.
\end{lemma}
\begin{proof}
We maintain the following property at every old ordinary overlap
$t=gi$. Any edge between neighbors at opposite ends with at least
one new endpoint joins two ordinary overlaps. Indeed, such an
edge can only join overlaps $gh,ih$ or terminals of a parallel
strip. If $h$ is high, both peripheral overlaps are old because
$g,i$ contain $t$. For a seed the parallel strips are locked,
so two terminals adjacent across such a strip are both old.
This proves the property initially. Whenever the property
holds and an edge across the two ends has a new endpoint,
the corresponding overlaps form an unfinished triangle with
$t$. The matching argument in \sref{part:stop} then applies.

\cas{One open end}
Suppose only $g$ is open. Its closed neighbors form a clique
since they are nonadjacent to every new neighbor there. If
\ref{cond:one} fails, fix a nonadjacent pair witnessing the
failure. If one member is closed at $g$, every new neighbor
at $g$ must match the opposite member to avoid a claw at $t$.
If both members are opposite $g$, every new neighbor at $g$
must match one of them. In either case all new neighbors are
ordinary and there are at most two.

For a seed, the opposite end is marked, so each match gives a
triangle with another seed. For a nonseed, in the second case
the old neighbor at $g$ in the first triangle must also match
one of the pair. This leaves at most one new neighbor. Thus
the seed step or the single step applies, respectively.

\cas{Two open ends}
Here $t$ is a nonseed. Suppose \ref{cond:both} fails and let
$u$ be a closed neighbor at $g$. It is nonadjacent to every new
neighbor there. The opposite neighbor in the first triangle has
its unique match at $g$ in that triangle. To avoid a claw with
$u$ and a new neighbor at $g$, it must be adjacent to $u$.
Thus $u$ is that match. Each new neighbor opposite $g$ is
therefore nonadjacent to $u$ and must match every new neighbor
at $g$. There is just one at each end, forming a triangle with $t$.

\cas{After a step}
In both cases we have included all new neighbors of the overlap
taking the step. We must also check both parents requiring a
simultaneous step. Use the notation $pqt,twz$ for either parent
$t$. The rule itself requires $pw\notin E(G-F)$, even close to
a seed. Every neighbor at $i$ must be adjacent to $p$ or $w$,
so only $q,z$ are possible. Any further neighbor at $g$ is
nonadjacent to $q,z$ and hence adjacent to both $p,w$, to avoid
a claw with $p,z$ or $w,q$. It is old since $p$ has settled.
Thus both parents settle, without any distance assumption.

It remains to check the property at a newly added $t$. If $t$
is inactive, we lock its parallel strips. Otherwise let $pqt$
be its first triangle and $twz$ an unfinished triangle. A new
terminal at $g$ adjacent to $t$ would be nonadjacent to the
settled $p$ and to $z=ij$, giving a claw at $t$ with $p,z$.
Both ends of $t$ are unmarked, so adjacent terminals across
a parallel strip are old together or new together. This excludes
a match through the strip with a new endpoint. At previously
added overlaps the property persists as the set of new vertices
shrinks.

\cas{Far from the seeds}
At a nonseed, failure implies activity by the two cases above.
Conversely, let $t$ be active with $d(t)\ge30$. By
\lref{lem:link}, the settled $p$ gives failure when both ends
are open. The nonadjacent pair $p,z$ gives failure when only
$g$ is open, and $p,w$ when only $i$ is open.

To exclude terminals and peripheral neighbors at an active $t$,
we need only $d(t)\ge10$. By \lref{lem:link}, $p,w$ are
nonadjacent, so the argument for the two parents above applies.
Such a neighbor could only be at $g$ and adjacent to both $p,w$.
This excludes a peripheral neighbor by \lref{lem:degree}(i).
A terminal $u$ there is old. Its strip is locked, and it has a
strip-side neighbor $v$ with $uv\in E(G-F)$. To avoid a claw
at $u$, $v$ is adjacent to $p$ or $w$. Thus the strip is
parallel to one of them. Both ends of either overlap are unmarked,
so no such strip was initially locked. Nor could it be locked
later, since $p$ was active on adding $t$, $w$ is new or active,
and an inactive old overlap stays inactive.

At $e=gb$, the nonedge $pw$ excludes any such neighbor at $b$.
At $g$ it would be nonadjacent to $d=hb$, hence adjacent to
$t,w$, already excluded.
\end{proof}

\step{Repairing the boundary}
While a condition fails within distance $30$ of the seeds, take
a step there. By \lref{lem:steps}, the remaining failures occur
exactly at active overlaps beyond distance $30$. Call these
overlaps \emph{pending}. Choose a repair for each pending $t$
independently. Use the same graph $G-F$ and the same old and
new vertices for all the tests below.
\begin{enumerate}
\item Close $t$ at $i$ and delete $tz$. Also close $q$ there
if it is open at $i$, inactive and has a neighbor other than
$p$ at $h$. If we close a middle member $q$, apply the same
test to its other outer member $f$, using the parent of $f$
and its opposite end.
\item If $E_t=\varnothing$, we may instead close $t$ at $g$
and delete $tw$.
\end{enumerate}
Apply all these closures together. At each ordinary end make the
new and still open vertices a clique (the \emph{completion}).
Delete the specified pairs and all edges from closed to new
vertices there. Restore the strip edges of unlocked strips.
Keep all other edges as in $G-F$. Delete a pair requested by
several repairs only once.

\begin{lemma}[Stopping at the boundary]\label{lem:stop}
The repaired graph is claw-free. Each additional overlap $u$
closed with $t$ was added in the same step as $t$. Its only
neighbors at $i$ are members of that step and $z$. Its closure
requires just the deletion of $uz$, with $z$ still new.
\end{lemma}
\begin{proof}
\cas{Which overlaps are closed together}
Suppose closing $t$ at $i$ also closes $q$. If $q$ had been
added earlier, it would have settled on completion of $pqt$ by
\lref{lem:link}. Since it is open, it was added with $t$.

Take a neighbor $x\ne p$ of $q$ at $h$. It is nonadjacent to
$t$, whose only possible match there is $p$. It is also
nonadjacent to every new neighbor of $q$ at $i$. Otherwise
the match would join ordinary overlaps by \lref{lem:steps}
and $q$ would be active. To avoid a claw at $q$ with $x,t$,
each such new neighbor is adjacent to $t$. By \eqref{eq:link}
at $t$, it can only be $z$. Thus $z$ is new. Both $p,x$ are
nonadjacent to $z$, so $px$ is present. Since $p$ was active
when it added $t$, \lref{lem:steps} at $p$ shows that $x$ is
ordinary.

Let $u\ne t,z$ be any further neighbor of $q$ at $i$. It is
nonadjacent to $t$, so it must match $x$ to avoid a claw at $q$.
In particular $u$ is ordinary. Since $p$ is nonadjacent to
$u,z$, they are adjacent. The triangle $uqx$ was complete when
$q$ was added. Otherwise $q$ was then active in $uqx$ and all
its new ordinary neighbors belonged to $\{u,x\}$ by
\eqref{eq:link}. But $z$ was new then as it is still new now.
Also $u$ could not have been added before $q$, since it would
have settled on completion of $uqx$, despite its new neighbor $z$.

Thus $u$ was added with $q,t$. Only a simultaneous step can
add three members here. Since $t$ is active, it cannot be the
middle member by \lref{lem:link}. As $u,t$ are nonadjacent,
$q$ was the middle member and $u$ the other outer member $f$.
Conversely, if $q$ was the middle member, its other outer member is adjacent
to $q$ and already old, so it is precisely this $f$. Since $t,f$
are nonadjacent, matching leaves just their two parents $p,x$ at
$h$. Write $f=i\ell$ and $x=h\ell$.

If the test also closes $f$, repeat the argument with $f,q,x$
in place of $q,t,p$. The only neighbor of $q$ at $i$ other than
$f,z$ is $t$, which is nonadjacent to $f$. Thus $z$ is again
the only new neighbor, and any further neighbor of $f$ there
would have to be the very same $t$, a contradiction.
Here the parent $x$ has distance at least $d(t)-2$ from the
seeds, so the exclusion of terminals and peripheral neighbors
at active overlaps in the proof of \lref{lem:steps} applies.

These arguments also apply just after $t$ is added. The following
table lists the neighbors left at the indicated end by each
closure. The rows for $q$ and $f$ apply only if they are closed.
\[
\begin{array}{@{}llcc@{}}
\toprule
\text{Overlap closed} & \text{End} & \text{Neighbors left} & \text{Edge deleted}\\
\midrule
t & i & q & tz\\
q\text{ from a single step} & i & t & qz\\
q\text{ from a simultaneous step} & i & t,f & qz\\
f & i & q & fz\\
t\text{ if }E_t=\varnothing\text{ and we close at }g & g & p & tw\\
\bottomrule
\end{array}
\]

\cas{Edges between old vertices}
The changes agree on each overlap. Its members form a clique
unless both ends are marked, in which case neither end changes.
The only edges removed between old overlaps are $tz$ or $tw$
when the corresponding neighbor is old. Both endpoints are
then old members of an unfinished triangle. By \eqref{eq:link}
each has only old ordinary neighbors at their common end, and
by \lref{lem:steps} neither has a terminal or peripheral neighbor.
Thus both are already closed there. By \lref{lem:link} they
have no common old ordinary neighbor. Neither endpoint
has an anchor neighbor. We delete all edges between the two
overlaps. Thus no old vertex loses an edge between two old
neighbors that it retains.

\cas{Ordinary overlaps}
The two completions cover the neighborhood of a new overlap by
two cliques. An old overlap closed at both ends gains no edge
and retains no new neighbor, so the preceding argument applies.
For an old overlap still open at both ends, \ref{cond:both}
suffices, since the two completions then cover its neighborhood.
If just one end is open, \ref{cond:one} gives a second clique
to go with the completion there. We check these conditions
after all closures.

\cas{An overlap closed by a repair}
If $t$ closes at $i$ and stays open at $g$, only $q$ remains
at $i$. The only possible closed neighbor at $g$ is $p$, and
$pq$ remains. Indeed, any extra neighbor $e$ is adjacent to
the new $w$ by \lref{lem:extra}. It was never active, and the
only other member added with it was $p$, which has settled.
Thus no repair closes $e$. If $t$ closes at $g$ and stays open
at $i$, only $p$ remains at $g$ and the only old neighbor at
$i$ before completion is $q$. Again $pq$ remains. Each
additional overlap closed with $t$ was already closed at its
opposite end. Otherwise it was open at both ends with a settled
parent as a neighbor, violating \ref{cond:both} although it was
inactive.

\cas{An overlap that remains open}
Consider any other old overlap $u$. Its original conditions
still suffice unless it retains a newly closed neighbor at an
open end, say $i$. A closure at an inherited end leaves only
the settled parent there. At a partner end the table leaves
only members added in the same step as the closed overlap, or
an earlier partner that has already settled.

Thus all newly closed neighbors of $u$ at $i$ come from the
step that added $u$. The overlaps in that step at $i$ have
distance at least $d(t)-1\ge30$ from the seeds, where $t$ is
the pending overlap that requires the repair. Any active one
is therefore pending and has its own repair. In particular
$u$ is inactive.

In a single step only the partner of $u$ can be such a neighbor.
In a simultaneous step the middle member is adjacent to both
$p$ and $x$ opposite $i$. If still open at $i$ when an outer
member closed there, it would itself pass the test for closure.
Hence $u$ is an outer member and only the middle member can be
its newly closed neighbor.

In either case let $a$ be this unique newly closed neighbor.
Since $u$ stayed open, the test for closing it leaves only
its settled parent $b$ at the opposite end. Thus $u$ is open
only at $i$, so no overlap still open at both ends can violate
\ref{cond:both}. The edge $ab$ remains by the argument for old
vertices. If $u$ already had a closed
neighbor $d$ at $i$, take a new neighbor $y$ of $u$ there
before the repairs. Then $d,y$ were nonadjacent, and $b$
could match only $a$. Thus $b,d,y$ would have formed a claw at
$u$ in $G-F$. This proves \ref{cond:one}, even when several
repairs are made at once.

\step{Other vertices}
No anchor gains an edge or is adjacent to both ends of a
newly deleted edge. At $x\in ug$ with $u$ high, only unmarked
ordinary $g$ matters. By safety, $K_u$ and the anchor neighbors
form a fixed clique. A new $x$ uses the completion, a closed
$x$ gains nothing and an open $x$ has no closed neighbor there
by \lref{lem:degree}(i) and \lref{lem:steps}.

In unlocked strips we restore all edges, including those in end
cliques. Interior vertices have their neighborhoods in $G$.
At a terminal the strip-side neighbors form a clique and the
others lie in a completion or a fixed clique by safety.

In locked strips only terminals at unmarked ordinary ends can
gain neighbors. A new terminal has no strip-side neighbor.
For an open terminal, no new neighbor before completion is
adjacent to a strip-side neighbor. Such an overlap would be
parallel to the strip and such a terminal would belong to it.
Either would be old. Thus the strip-side and closed neighbors
form a clique to avoid a claw. No other overlap closed by
the repair is adjacent to this terminal. The completion covers the rest.
\end{proof}

\subsection{Bounding the Cost of the Search}\label{sec:cost}\label{sec:pieces}

We assign times to steps so that expensive repairs remain
pending only briefly. Summing the costs of stopping bounds the
total time charged to deleted edges. The time available at an
end then bounds the rank of a move through it.

\step{Times and deadlines}
Start at time one. Initially and after each step, perform all
required steps within distance $30$ of the seeds at the current
time. Set $\tau_x=1$ at high or near ends. Else let $\tau_x$ be
the first time $K_x$ contains an old ordinary overlap, or infinity
if there is no such time.

For $e\in F$, let $\tau(e)$ be the largest $\tau_x$ over cliques
$K_x$ containing $e$ or, for a strip edge, over the ends of its
strip. Use one for an empty list. Stopping at time $s$ restores
every $e$ with $\tau(e)>s$. Indeed, $\tau_x>s$ means that all
vertices there are new and all strips there are unlocked, since
after time one we lock a strip only on adding a parallel overlap.

For a pending $t=gi$, let $a_t$ be the time when it was added.
Immediately after that step, fix a cheapest allowed repair at
$t$ and let $C_t$ be its cost, including all closures in
\lref{lem:stop}. This repair costs at most $C_t$ while $t$ is
pending. Indeed, open ends can only close, and a partner that
becomes inactive settles by \lref{lem:link}. Thus no extra
closure becomes necessary.

For $x=g,i$, let $\delta_x(t)$ count the edges of $F$ in $K_x$
incident with $t$, an overlap added in the same step as $t$,
or an ordinary neighbor of $t$ with at most five ordinary
neighbors in $G-F$. Count each original edge only once in
$\delta_x(t)$. Assign $t$ the deadline
\begin{equation}\label{eq:deadline}
 c_t=a_t+\frac{\tau_g\delta_g(t)+\tau_i\delta_i(t)}{40C_t}.
\end{equation}
Both $\tau_g$ and $\tau_i$ are known when $t$ is added, since
both ends now contain $t$. Choose a pending overlap of minimum
deadline, the \emph{payer}, and take its step at time $c_t$.
In a simultaneous step only the payer sets the time. Each step
adds at least one overlap. New deadlines are at least the time
of addition, so time never decreases.

\step{Summing the cost of stopping}
At time $s\ge1$, consider the state after all steps taken by
time $s$. Stopping restores every deletion with $\tau(e)>s$.
The sum of the individual repair costs bounds the number of new
deletions, even if some repairs request the same edge. Thus
minimality and \lref{lem:stop} give
\[
 |\{e\in F:\tau(e)>s\}|\le\sum_{t\text{ pending at }s}C_t .
\]
After the last step the right-hand side is zero, so every
$\tau(e)$ is finite. Multiply by the length of each interval
between successive steps and sum. Each edge contributes
$\tau(e)-1$ on the left. On the right each $t$ is pending for
at most $c_t-a_t$ time units.

Each edge enters at most $2(3+5)$ sums $\delta_x(t)$. Each
endpoint gives at most three choices of $t$ in its own step
and at most five as a neighbor, by the degree test. The common
end is unique since no edge inside an overlap at this distance
is deleted. As $\tau_x\le\tau(e)$ and $16/40<1/2$,
\begin{equation}\label{eq:total-time}
 \sum_{e\in F}(\tau(e)-1)\le\sum_t C_t(c_t-a_t)
 \le\tfrac12\sum_{e\in F}\tau(e),\qquad \sum_{e\in F}\tau(e)\le2k .
\end{equation}

\step{From deadlines to ranks}
Fix $s$ and consider a step taken by time $s$ with payer $t=gi$
and target $j$ as in \fref{fig:triangles}(a). For either allowed
end $x$ put $\rho_x=40(s/\tau_x-1)$. By \eqref{eq:deadline} and
$\tau_x\le a_t\le c_t\le s$, we have $\delta_x(t)\le\rho_x C_t$.
Consider the repair at $x$ when $t$ was added. Let $M_x$ be
the total weight of the overlaps this repair would close.
For $x=g$ the repair is allowed when $E_t=\varnothing$ and
we put $I_g=\{p,t,w\}$. For $x=i$ put $I_i=\{t,q,z\}$, adding
$f$ if the repair closes a middle member $q$.

By Lemmas~\ref{lem:steps} and~\ref{lem:stop}, all overlaps to
be closed belong to $I_x$ and have no neighbor in $G-F$ in
any class of $K_x$ outside $I_x$. Each pair consisting of a
vertex to be closed and a vertex of such a class is an edge of
the original clique $K_x$ deleted by $F$. The two sets are
disjoint, so these pairs are distinct. All are counted in
$\delta_x(t)$ since every additional overlap was added with $t$.
The repair deletes just the edges from the overlaps to be closed
to $xj$. By the choice of $C_t$ at the time of addition,
\[
 M_x\sum_{Q\subseteq K_x,\ Q\notin I_x}|Q|\le\delta_x(t),
 \qquad C_t\le M_xm_{xj}.
\]
Combining these inequalities with the deadline bound gives
\begin{equation}\label{eq:class-weight}
 \sum_{Q\subseteq K_x,\ Q\notin I_x}|Q|
 \le\delta_x(t)/M_x\le\rho_x C_t/M_x\le\rho_x m_{xj},
\end{equation}
where the sum is over classes. From any other ordinary overlap
$U$ at $x$, we have $r_U(xj)\le5+\rho_x$. Indeed, at most
three classes in $I_x$ precede $xj$, at most one class outside
$K_x$ enters the rank by \eqref{eq:common-classes}, and every
other preceding class contributes at least $m_{xj}$ to the sum.
Thus the move costs at most $160s/\tau_x$.
Call an end $x$ \emph{recent} at time $s$ if $\tau_x>s/\lambda$,
where $\lambda=41/40$. At such an end $\rho_x<1$, so the move
costs at most $24$. At a near end $x$ we can start at $t\subseteq
S_*$ by Lemmas~\ref{lem:degree} and~\ref{lem:near}. At most five
other classes remain adjacent to $t$ by Lemmas~\ref{lem:extra}
and~\ref{lem:steps}. At most $k$ more classes contain a
vertex $v$ with $uv\in F$ for some $u\in t$. Thus the original
closed neighborhood of $t$ meets at most $k+6$ classes.
The move then costs at most $4(k+6)$.

In tracing a walk backwards, we use the ratio $s/\tau_x$ to
bound its cost. At a recent end this ratio can be arbitrarily
close to one. We therefore show that at most four consecutive
moves through recent ends are needed.

\step{The same inherited end}
Suppose $t$ and its parent $p$ both inherited $g$, and all ordinary
overlaps at $g$ have distance above $40$. Then $E_t=\varnothing$
by \lref{lem:extra}, since otherwise $g$ was the partner end of
$p$. We show that $g$ cannot be recent.

Suppose it is recent. Starting with $p$, follow parents backwards
as long as the current overlap was added as an outer member.
Each such member inherits the same end as its parent. We thus
stay at $g$ until we reach an overlap $b$ added in a single
step, possibly $b=p$. All these steps have payers by the
distance assumption. Since $b$ and a child of $b$ were active,
the payer that added $b$ had no extra neighbor by \lref{lem:extra}.
We can therefore use \eqref{eq:class-weight} at $g$ for that
step. In this application $xj=b$, and all members of $I_g$ were
old by the end of the step. Since $t$ was added later,
$m_t\le\rho_g m_b<m_b$.

If $b=p$, then $bw$ is absent by \eqref{eq:link}. Since $p$
was active when it added $t$, it has at most five ordinary
neighbors by \lref{lem:extra}. Thus $\delta_g(t)$ counts all
$m_bm_w$ edges between $b$ and $w$.

Suppose $b\ne p$. Then $b$ settled before $t$ was added, so
$b$ is nonadjacent to $t$ and differs from $w$. Applying
\eqref{eq:class-weight} at $t$ gives $m_b\le\rho_g m_w<m_w$.
If $w$ were still new just after the step that added $b$, it
would lie outside $I_g$ for that step. Applying
\eqref{eq:class-weight} to that step at the same time $s$ gives
$m_w\le\rho_g m_b<m_b$, a contradiction. Since the step added
only $b$ at $g$, $w$ was added earlier.

When $w$ was added, $t,z$ were new, so $w$ was active. If $w$
were adjacent to $b$, the nonadjacent pair $b,t$ at its end $g$
would contain the parent or partner of $w$ by \eqref{eq:link}.
Yet $b,t$ were both added after $w$. Thus $bw$ is absent, and
the degree bound at $w$ again puts all $m_bm_w$ edges in
$\delta_g(t)$. In either case
\[
 m_bm_w\le\delta_g(t)\le\rho_g C_t<C_t\le m_tm_w,
\]
contrary to $m_t<m_b$.

\step{Changing ends}
Suppose five payers $t_0,\ldots,t_4$ each have a recent partner
end and an inherited end different from that of their parent. Suppose each
but the last adds the next in a single step. Write
\[
 t_n=v_{n-1}v_n,\qquad w_n=v_{n-1}v_{n+1},\qquad
 z_n=v_nv_{n+1}=t_{n+1}\qquad(0\le n\le3).
\]
For $0\le n\le2$, both $t_{n+1}$ and $t_{n+2}$ were active,
so $E_{t_n}=\varnothing$ by \lref{lem:extra}.
For $n=0,1$, \eqref{eq:link} at $t_{n+1}$ shows that all edges
between $t_n$ and $w_{n+1}$ in $K_{v_n}$ were deleted. They
all contribute to $\delta_{v_n}(t_n)$. As $v_n$ is recent,
\[
 m_{t_n}m_{w_{n+1}}\le\delta_{v_n}(t_n)<C_{t_n}
 \le m_{t_n}m_{w_n},\qquad\text{so}\qquad m_{w_2}<m_{w_1}<m_{w_0}.
\]
Yet $w_0$, the partner of $t_1$, was added before $t_2$ and
is adjacent to $t_1$, so it differs from $w_2$. The set
$I_{v_1}$ for $t_2$ consists of $t_1,t_2,w_2$. Applying
\eqref{eq:class-weight} at this recent end gives $m_{w_0}<m_{w_2}$,
a contradiction.

\begin{lemma}[Reaching an ordinary end]\label{lem:reached}
For $s=\tau_j$ finite at an ordinary end $j$ that is not near,
we can reach an ordinary overlap there from a start at cost at
most $Bs^{801}$, where $B=2^{24}(k+10)$.
\end{lemma}
\begin{proof}
Induct on the distinct finite times. Trace back from the first
step reaching $j$. Its payer is some $t=gi$, since $j$ is
reachable from a marked end through $t$ in at most $d(t)+2$
overlaps. Even in a simultaneous step, $j$ is the target since
both outers were new.

Take $x=g$ if $t$ and its parent both inherited $g$, and $x=i$
otherwise. Stop if $x$ is near or is not recent. Otherwise all
ordinary overlaps at $x$ have distance above $40$, so the
same-end argument gives $x=i$. A middle cannot be active and
an outer inherits the same end as its parent. Thus a single step
added $t$ at $i$. Trace back through this step with $s$ fixed.
The argument on changing ends allows at most four such moves.

In forward order, each step reaches an overlap at the next end.
Starting at a near end costs at most $4(k+6)24^4\le B$ in total.
Otherwise $\tau_x\le s/\lambda<s$ at the first end. By induction,
reaching $x$, moving from it and making at most four recent moves
cost at most
\[
 B\tau_x^{801}\cdot160(s/\tau_x)\cdot24^4
 \le Bs^{801},
\]
since $\lambda^{40}>5/2$ and $(5/2)^{20}>160\cdot24^4$.
\end{proof}

\begin{proof}[Proof of \lref{prop:location}]
We return to the original graph $G$ and take $R=V(G)\del Z$.
By \lref{lem:short}, the solution $F$ chosen in $\widetilde G$
is also minimum in $G$.
Suppose an ordinary clique $K_g$ contains a deletion or is an
end of a strip of $\widetilde G$ with a deleted strip edge.
Then $\tau_g\le2k$ by \eqref{eq:total-time}. We show that
$K_g\cap L\subseteq Y_*$. For near ends this is \lref{lem:near}.
Otherwise \lref{lem:reached} reaches an ordinary overlap at $g$
at cost at most $B(2k)^{801}=D_*$. It lies in $V_*\cap L$ by
\lref{lem:degree}(ii), so applying $\mathcal D$ once covers
$K_g\cap L$.

\cas{Deletions in a chosen clique}
A clique $C$ containing a deletion is ordinary. If $C$ meets $L$,
then $N_R[C]\subseteq B_2(Y_*)$. Otherwise every vertex of $C$
also lies in a high clique by \lref{lem:degree}(ii). For the
first deletion in $C$ in the order of \oref{lem:order}, the claw
center $t$ satisfies $N_R[t]=C\cup K$ for a high clique $K$.
All edges here outside $C$ are fixed. Even an edge from
$C\del K$ to $K\del C$ lies in the other high clique of its
first endpoint. Thus an earlier deletion between leaves meets
$Z$. By \lref{lem:expand}, its region lies in $A_1$ and that of
the first deletion in $C$ lies in $A_3$. Every other vertex of
$C$ is adjacent to both endpoints, so one more expansion gives
$N_R[C]\subseteq A_4$.

\cas{Strip edges with nonempty interior}
Consider a strip of $\widetilde G$ with a deleted strip edge
and nonempty interior $J$. It is special or has an ordinary end.
Otherwise we could restore all its strip edges. Interior vertices
would regain their original neighborhoods. At each terminal,
the strip-side neighbors would form a clique and the rest a
fixed clique by safety, contradicting minimality in $\widetilde G$.
Thus $J\subseteq Y_*$ by \lref{lem:near} or by applying
$\mathcal D$ twice from an ordinary terminal using \lref{lem:short}.
Every terminal has a neighbor in $J$, so all required regions
in $G$ lie in $B_2(Y_*)$.

\cas{Strip edges with empty interior}
All strip edges join the two ends. One ordinary end suffices
since its terminals lie in $Y_*$. If both ends are high, the
first strip deletion follows a deletion meeting $Z$. Indeed,
terminal neighborhoods are unchanged and every edge among a
terminal's neighbors in $R$ lies in a fixed end clique or in
the strip. The union of the two cliques is the common region of
all strip edges and lies in $A_3$ by \lref{lem:expand}.

Thus $H(e)\subseteq P$ for every $e\in F\cap E(G[R])$. Each
such edge is a candidate by \oref{lem:danger}. The independence
bound and running time follow from \lref{lem:cover}.
\phantomsection\label{done:location}
\end{proof}

\section{Bounding the Number of Relevant Regions}\label{sec:regions}

We prove \lref{prop:table}. Given $P\subseteq R$ with
$\alpha(P)=poly(k)$, we construct a short list $\HH$ of regions.
We must cover every deletion of every inclusion-minimal solution
whose deletions within $R$ are located. All neighborhoods and
adjacencies in this section refer to the input graph unless
specified otherwise.

Even the located candidates can have arbitrarily many distinct
regions. In the array of \sref{sec:overview}, join one leaf of
the disjoint claw to every vertex of row $A$. For $k=1$, the
claw gives $Z$ and $A_0=A$. Since $\alpha(R)\le3$, we have
$L=R$, and the expansion from $A$ gives $P=R$. Each
$a_ib_i$ has just one common neighbor $c_i$, yet these $n$
located candidates have distinct regions.

\subsection{Constructing the List of Regions}\label{sec:list-construction}

We first bound the number of regions at a fixed vertex and the
number of possible sets of third leaves for a fixed region.
For a vertex $x$ and a neighbor $a$, write $D_x(a)=N(a)\del N[x]$.
For $H\subseteq R$ let
\[
 S_H(w)=(N(w)\cap R)\del H,\qquad
 I_H=\{a\in H:N_R[a]\subseteq H,\ H\del N_R[a]\text{ is a clique}\}.
\]
For $H=H(ab)$ and a common neighbor $w$ of $a,b$, the set
$S_H(w)$ comprises the possible third leaves in $R$. Each
endpoint $a\in R$ belongs to $I_H$ by \eqref{eq:anchor} at $b$.

\begin{lemma}[Local counting]\label{lem:one-clique}
(i) Candidates $xa$ at fixed $x$ give $O(k)$ sets $D_x(a)$,
hence $O(k)$ regions. (ii) Common neighbors $w$ of the ends of
candidates of fixed region $H$ give $O(k)$ nonempty sets $S_H(w)$.
\end{lemma}
\begin{proof}
Count anchors separately. Keep one vertex of $R$ per distinct
set. In (i) choose $a$ minimizing $|D_x(a)|$. Each remaining
neighbor $b$ of $a$ lies in $K(xa)$ via a vertex of
$D_x(b)\del D_x(a)$. In (ii) choose $w$ maximizing $|S_H(w)|$,
say for $ab$. Each remaining neighbor $v$ of $w$ is nonadjacent
to some $s\in S_H(w)$. It differs from $a,b$ and is adjacent
to both, or $v,s$ and an endpoint give a claw at $w$. Thus
$v\in K(ab)$.

Repeat after removing the chosen vertex and its neighbors,
at most $k+1$ vertices. At most four choices suffice since
they form an independent set in $N_R[x]$ or $H$, respectively.
\end{proof}

\step{Available edges}
To filter candidates we use triples that could become leaves
of a claw. Consider only triples with at most $k$ common
neighbors in $G$. For each component $C$ of $G[R]$, take all
such triples in $C\cup(N(C)\cap Z)$ and link two if they
intersect. Within this family find the triples contained in $C$
at distance at most $k$ links from a triple meeting $Z$.
Do this separately for each component, even if two components
have a common neighbor in $Z$. Let $\FF$ be the union of the
resulting families, together with all triples under consideration
in $R$ that meet several components.

For an inclusion-minimal solution $F$, every triple in $R$
independent in $G-F$ with an original edge belongs to $\FF$.
Indeed, it has at most $k$ common neighbors by \oref{lem:danger}.
If the triple lies in one component, follow a deleted edge to
the leaves of its claw in \oref{lem:order}. These leaves share
a vertex with the triple and meet $Z$ or contain an earlier
deletion in the same component. At most $k$ links suffice.

Keep as \emph{available} the candidates meeting $Z$ and the
candidates $ab$ in $R$ with $\{a,b,c\}\in\FF$ for all
$c\in R\del H(ab)$. Call the latter \emph{internal}. We may
exclude further internal edges by \lref{lem:band}. Exclusion
only removes an edge from consideration for the list. It leaves
$G$ unchanged. All deletions of $F$ remain available.

\step{Building the list}
We extend a starting family $\HH_0$ by one step to $\HH_1$,
then account for all remaining triangle steps at once.

A witness for $ab$ is a pair $t,d$ with $t\in K(ab)\cap R$
and $d\in N(t)\del(N[a]\cup N[b])$. For each candidate $ab$
in $R$ of region $H$ take the endpoints of all candidates in
$N_R[a]\cap N_R[b]$. Write $Q(H)$ for their union over $ab$,
using even excluded candidates.

Start $\HH_0$ with regions of candidates meeting $Z$. For each
located internal edge $ab$, add $H=H(ab)$ if at least one of
the following conditions holds for some ordering of its ends.
\begin{enumerate}[label=\textnormal{(R\arabic*)}]
\item\label{type:one} There is an available edge $bc$ with $c\ne a$
such that $ac$ is a nonedge or an internal edge without a witness.
\item\label{type:two} The edge $ab$ has a witness and either $Q(H)$
is not a clique or some witness $t,d$ has $|S_H(t)|\le k$.
\end{enumerate}
For each $H\in\HH_0$ take every available $uv$ of region $H$
and common neighbor $w$. Add $H(uw)$ for internal $uw$ (a
\emph{triangle step}, allowing either order), and $H(wc)$ for
internal $wc$ with $c\in S_H(w)$ and $|S_H(w)|\le k$ (a
\emph{disjoint step}). Call the resulting list $\HH_1$.

Finally, for $H\in\HH_1$ with $Q(H)$ a clique, add the regions
of all candidates inside $Q(H)$ to obtain $\HH$. One round
suffices. For each such candidate $ab$, every candidate inside
$Q(H)$ lies in $N_R[a]\cap N_R[b]$, so $Q(H)\subseteq Q(H(ab))$.
If $Q(H(ab))$ is also a clique, a candidate of region $H$ in
$Q(H)$ gives the reverse inclusion.

\subsection{Disjoint Triples and Bands}\label{sec:triples-bands}

To bound the size of the list, we will take one edge per region
and extract a matching between two cliques. Two configurations
arise in this extraction. For disjoint triples we bound their
number. For an ordered pattern on three cliques, called a
\emph{band}, we show how to exclude an edge safely.

\begin{lemma}[Disjoint triples]\label{lem:order-triples}
Let $\mathcal D\subseteq\FF$ consist of disjoint triples whose
union has no independent triple and lies in $H(ab)$ for each
edge within one triple. Then $|\mathcal D|=O(k^4)$.
\end{lemma}
\begin{proof}
\cas{Ordering the triples}
Draw an arc from each triple to every other triple containing
a common neighbor of its vertices. By \sref{sec:locations},
keep a fraction $1/(2k+1)$ with no arcs between them.
Each vertex has exactly one nonneighbor in each other triple.
It has at least one since no arc remains. Two would be adjacent
and their region would exclude it.

Label one triple $0,1,2$ modulo three. Label each remaining
vertex by its unique nonneighbor in that triple. Equally labeled
vertices in different remaining triples are adjacent since they
share a nonneighbor. Thus the matching of nonedges between
two remaining triples shifts labels by $1$ or $-1$. Orient
each pair in the direction of the shift by $1$. A directed
triangle gives an independent triple labeled $0,1,2$, so the
tournament is transitive. Order the remaining $m$ triples as
columns with each $a$ nonadjacent to $a+1$ in every later
column. We may assume $m>4(k+30)$. All columns then lie in
one component.

\cas{A cut for each vertex}
Let $v$ outside the columns have a column neighbor $u$.
At most one column has no neighbor of $v$. Otherwise $u$ has
two neighbors in each of two such columns, including a nonadjacent
pair, giving a claw with $v$. For each $a$, at most two columns
have exactly $a,a+1$ nonadjacent to $v$. In three such columns,
the middle $a-1$ would form a claw with $v$, the first $a$ and
the last $a+1$. Thus two columns each contain at least two
neighbors of $v$, giving a nonadjacent pair. Each column vertex
also has such a pair. To avoid a claw, every neighbor of a
nonanchor with such a pair has a column neighbor. This covers
the component and all adjacent anchors.

For each such $v$ choose a label $r_v$ and a cut $h_v\in[0,m]$.
Except in at most ten columns, only $r_v-1$ can be nonadjacent
to $v$ up to the cut and only $r_v+1$ after it. For a column
vertex take its label and index. Otherwise omit the at most
seven exceptions above. If the unique nonneighbors in columns
$i<j$ have labels $a,a+1$, every $a+1$ before $i$ is nonadjacent
to $v$ to avoid a claw with these two vertices and $v$. Omit
the first occurrence of each unique nonneighbor label. The
remaining labels are constant or change once from $a$ to $a-1$.

\cas{Using the links to anchors}
For a triple along a path of links, call a column good if the
three prescribed labels form a permutation of $0,1,2$. The
three vertices together have at most $30$ exceptional columns.
In every other column a repeated label gives a common neighbor.
Thus at most $k+30$ columns fail the test.

The sum of the three labels is the same modulo three at any
two good columns. Each cut changes the sum by two. Thus the
number $j$ of cuts between two good columns satisfies
$2j\equiv0\pmod 3$, so $j=0$ or $j=3$. Identify $0$ and $m$
on a circle. All three cuts lie in a single gap between
consecutive good columns, of length at most $k+31$.

Linked triples share a cut. Each column belongs to $\FF$ and
its three vertices have that column index as their cut. Along
a path of at most $k$ links to a triple meeting $Z$, we cross
at most $k+1$ such gaps. Thus each index is within circular
distance $(k+1)(k+31)$ of an anchor cut. Hence $m=O(|Z|k^2)$.
The initial factor $2k+1$ gives $|\mathcal D|=O(k^4)$.
\end{proof}

\step{Three ordered columns}
A \emph{band} has three disjoint clique columns $A,B,D$ in $R$
with rows $1,\ldots,m$. There are no $A$--$D$ edges. The pairs
$A_iB_j,B_iD_j$ are edges for $i>j$, nonedges for $i<j$.

\begin{lemma}[Excluding an edge in a band]\label{lem:band}
If $m\ge10^6 k^2$ and all $A_iB_i$ are edges, we can find in
polynomial time one that belongs to no inclusion-minimal solution.
\end{lemma}
\begin{proof}
We select $i$ using only adjacencies to $Z$. If $A_iB_i$ is
deleted, we restore it and other edges without creating a claw.

\cas{Choosing the row}
Omit the row of a vertex $w$, if any. Adjacency to $w$ changes
at most six times per column. Otherwise select seven rows, numbered
in order, on which $w$ is adjacent precisely to the odd entries.
For $A$, avoiding claws at $A_7$ with $w,A_2$ forces $wB_3,wB_5$.
Then $w,A_6,D_4$ at $B_5$ force $wD_4$, giving independent
neighbors $A_1,B_3,D_4$ of $w$ in $R$. Reverse for $D$.
For $B$, the pairs $w,B_6$ at $B_1$ and $w,B_2$ at $B_7$
force $wA_2,wD_6$, impossible with $B_3$ by \eqref{eq:anchor}.

Omitting rows meeting a set $X$ and splitting at each change of
adjacency to $X$ leaves at most $19|X|+1$ intervals. For $X=Z$,
a longest interval has length at least $10^4k$. Return a middle
row $i$. Suppose $A_iB_i\in F$ for an inclusion-minimal solution
$F$ with endpoint set $Y$. Put $G_1=G-F$. Repeat with $X=Y$ on
each side of $i$ in this interval. At least $4000k-2k$ rows in at most
$39k$ parts give an interval of length at least $100$ per side.

\cas{Comparing neighborhoods}
Take $a,b,d$ from $A,B,D$ in the earlier interval and $a',b',d'$
in the later one. Their rows may vary independently without changing
adjacency to $Y$. Write $N_Y(x)=N_G(x)\cap Y$. If two of the six
vertices $x,y$ can be chosen adjacent, $N_Y(x)\del N_Y(y)$ is a
clique in $G_1$ by claw-freeness at $x$, since no edge incident
with $x$ or $y$ was deleted. In particular we have the cliques
\[
  C=N_Y(a)\del N_Y(a'),\qquad L=N_Y(b)\del N_Y(b'),\qquad
  M=N_Y(a')\del N_Y(a).
\]
We use distinct rows, so we may reverse them and exchange $A,D$.
This gives $C'=N_Y(d')\del N_Y(d)$ and $L'=N_Y(b')\del N_Y(b)$.
All five cliques lie in $R$ since no anchor distinguishes the
intervals. In the comparisons below we consider vertices in $Y$.

Every neighbor of $b$ in $Y$ is adjacent to exactly one of $a,d$.
Increasing rows rule out adjacency to both by \eqref{eq:anchor}.
Decreasing rows force adjacency to at least one to avoid a claw
at $b$. The same holds for $a',b',d'$.

For $\ell\in L$, choose $a,a'$ adjacent to $b$ but not to $b'$.
The pair $\ell,b'$ at $b$ forces $\ell a,\ell a'$. Thus $\ell d,\ell d'$
are absent since $a,b,d$ and $a,b,d'$ can be independent.
Likewise $t\in M$ is adjacent to $b,b'$ since both can be chosen
adjacent to $a'$ but not to $a$. Hence $td$ is present and
$td'$ absent, so $M=N_Y(d)\del N_Y(d')$ by symmetry.
A vertex of $C$ lies in neither $L$ nor $L'$. Adjacency to
both $b,b'$ would force adjacency to $d'$, impossible with $a,b$.
Thus $C,C'$ have no neighbors among $b,b'$.

\needspace{8\baselineskip}
\cas{Neighbors of $L$ and $M$}
Every $w\in Y$ adjacent in $G$ to $\ell\in L$ is adjacent to $a$ or $a'$.
Otherwise, choosing $a,b$ nonadjacent forces $wb$ at $\ell$, then
$wb',wd'$ since $w\notin L$. This gives a claw at $w$ with
$\ell,b',d'$ when $b'd'$ is absent. Similarly every $w\in Y$
adjacent in $G$ to $t\in M$ is adjacent to $b$ or $b'$. Otherwise nonadjacent
pairs $a',b'$ and $b,d$ at $t$ force $wa',wd$, hence $wa,wd'$ as
$w\notin M$. This gives a claw at $w$ with $t,a,d'$.

Any common neighbor of $a,a'$ in $Y$ is adjacent in $G_1$ to all
other vertices of $L$. If nonadjacent to $b'$, use
$N_Y(a')\del N_Y(b')$. Otherwise it is adjacent to $b$ but not
$d$, so use $N_Y(b)\del N_Y(d)$. Similarly a common neighbor of
$b,b'$ in $Y$ is adjacent in $G_1$ to all other vertices of $M$
by $N_Y(b)\del N_Y(a)$ or $N_Y(b')\del N_Y(d')$, since $a,b,d'$
can be independent.

\cas{Restoring edges}
Thus no edge joins $L$ to $L'$ or $M$ to $C\cup C'$.
All deletions at $M$ go to $L$ or $L'$. Restore them all,
including $A_iB_i$ since $A_i\in L$ and $B_i\in M$.
The remaining deletions at $L$ go to $C$. For $v\in L$ and
$c\in C$, keep or restore $vc$ if and only if some $x\in L$ satisfies
\[
 xc\in E(G_1)\qquad\text{and}\qquad N_G(x)\cap C\subseteq N_G(v)\cap C.
\]
Apply the same rule to $L',C'$ simultaneously to obtain $G_2$.
Taking $x=v$ gives $G_1\subseteq G_2$, and the inclusion gives $G_2\subseteq G$.

\cas{No new claw}
Suppose $G_2$ contains a claw. It uses a restored spoke, so
its center $u$ lies in $R$. By \eqref{eq:anchor}, some pair
of leaves is an edge of $G$ still deleted in $G_2$. Both ends
belong to $Y$. Thus at most one leaf lies outside $Y$.

Let $Y^+$ be $Y$ together with the leaves. If there is a leaf
outside $Y$, split each of the two intervals again according to
adjacency to this leaf, omitting its row if necessary. At least
$99$ rows in at most $20$ parts give three distinct rows on each
side. Reselect $a,b,d,a',b',d'$ in these shorter intervals.
All comparisons above apply to $Y^+$. Write $C^+,L^+,M^+$ and
$(C')^+,(L')^+$ for the five sets obtained on $Y^+$. Adjacency
to $Y$ has not changed, so $C^+\cap Y=C$ and likewise for the
other four sets. We continue to use the original sets on $Y$
for every restoration.

If $u\in M$, every leaf is adjacent to $b$ or $b'$, but neither
is adjacent to all three by claw-freeness of $G_1$. Thus one
leaf lies in each of the cliques $L^+,(L')^+$ and the third
is adjacent to both $b,b'$. It belongs to neither $C^+$ nor
$(C')^+$. The only remaining deletions at $L^+$ or $(L')^+$
go to $C$ or $C'$, respectively. Thus no pair of leaves can
still be deleted.

If $u\in L$, the same argument with $a,a'$ gives leaves
$c\in C^+$, $t\in M^+$ and $v$ adjacent to both $a,a'$.
Nonadjacency to $c$ in $G_1$ forces $vb$ by the clique
$N_{Y^+}(a)\del N_{Y^+}(b)$. Nonadjacency to $t$ then excludes
$vb'$, so $v\in L^+$. No deletion remains at $M^+$, since
we restored all deletions at $M$ and no deletion meets
$Y^+\del Y$. Thus $vt\notin E(G)$ and $cv$ remains deleted.
It follows that $c\in C$ and $v\in L$. Now
$N_G(u)\cap C\subseteq N_G(v)\cap C$, since any exception forms
a claw at $u$ with $v,t$ in $G$. By transitivity the same $x$
that gives $uc$ also gives $vc$, a contradiction. The case
$u\in L'$ is symmetric.

Finally let $u\in C\cup C'$, say $u\in C$ by symmetry. For each
restored spoke $uv$ with $v\in L$, replace $v$ by a vertex
$x\in L$ used to restore $uv$.
Since $x,v\in L$, $x$ cannot be another leaf.
Suppose another leaf $g$ is adjacent to $x$ in $G_1$. It is
nonadjacent to $v$ in $G_1$. By the comparisons for $L^+$,
$g$ is adjacent to $a$ or $a'$, but cannot be adjacent to both.
Thus $g\in C^+\cup M^+$. Since $ug\in E(G)$, we have $g\in C^+$.

If $g\in Y$, then $g\in C$ and the same $x$ gives $gv$ in $G_2$.
If $g\notin Y$, no deleted edge meets $g$. Hence $v$ and the last
leaf $h$ form the deleted pair. All remaining deletions at $v\in L$
go to $C$, so $h\in C\subseteq C^+$. Now $g,h$ are adjacent in
the clique $C^+$ of $G_1$ and hence in $G_2$. Both cases are
impossible.

Thus $ux\in E(G_1)$ and $x$ is nonadjacent in $G_1$ to both
other leaves. The same argument applies to a restored spoke
with its leaf in $L'$. At most one leaf from each clique $L,L'$
is replaced, and no edge joins these cliques. The replacements
give a claw in $G_1$. Hence $G_2$ is claw-free, contrary to the
inclusion-minimality of $F$.
\end{proof}

\subsection{From Distinct Regions to a Matching}\label{sec:pair}

We now view each edge $a_i b_i$ as a row with two entries.
Our goal is to keep many rows in which the only edges between
the two columns are the row edges themselves. If the extraction
produces a large band, we can instead discard a candidate and
recompute the list.

\begin{lemma}[A matching between two cliques]\label{lem:matching}
Take $n$ internal edges $a_ib_i$ of distinct regions $H_i$ whose
endpoints are covered by $poly(k)$ sets $N_R[x]$. In polynomial
time we can either exclude an edge by \lref{lem:band} or keep
$r$ rows with $n\le(k+r)^{O(1)}$ in which the columns are disjoint
cliques and $a_ib_j$ is present exactly when $i=j$.
Moreover, the candidates in any one clique give $O(k^2)$ regions.
\end{lemma}
\begin{proof}
Each of a constant number of selections reduces $s$ rows to $t$
with $s\le(k+t)^{O(1)}$. To obtain a clique in a column of
distinct vertices, apply the clique bound of \sref{sec:locations}
to a largest part of the cover.

Keep a maximal matching, at a cost of a factor $O(k)$ by
\lref{lem:one-clique}(i), and select a clique per column.
Draw $i\to j$ if $j\ne i$ and row $j$ meets $K(a_ib_i)$.
Keep a fraction $1/(2k+1)$ without arcs. For $i\ne j$ write
$j\prec i$ if $a_ib_j$ is present. Then $a_i$ is adjacent to
both ends of row $j$ and $b_j$ to both ends of row $i$.
Since no arc remains,
\begin{equation}\label{eq:cross}
 j\prec i\ \Longrightarrow\ N_R[a_i]\subseteq H_j,\
                              N_R[b_j]\subseteq H_i .
\end{equation}
Both directions would give $H_i=H_j$. In one clique, the
matching and arc removal alone thus leave at most one row,
proving the last assertion.

\cas{Removing cross edges}
Order the rows by increasing region size. The forward and
backward parts of $\prec$ are strict partial orders. Indeed,
if $l\prec j\prec i$ and $z\in H_i\del H_j$, then $z$ is
adjacent to $b_i$ and nonadjacent to $a_i,b_l$ by
\eqref{eq:cross}. Avoiding a claw at $b_i$ forces $l\prec i$.
Reverse the columns if $H_l\del H_j\ne\varnothing$.

In each order keep the larger of a longest chain and a largest
group of rows with the same longest chain length ending there.
Such a group is an antichain, and $s\le t^2$. Two successive
antichains give the desired matching.

\cas{Bounding a chain}
Exchange columns if needed so that $a_ib_j$ is present exactly
for $i\ge j$. For each row except the last take
$d_i\in H_{i+1}\del H_i$. By \eqref{eq:cross}, $d_i$ is
nonadjacent to $a_j$ for $j\ge i$ and to $b_j$ for $j\le i$.
It is adjacent to $b_{i+1}$ and every later $b_j$ to avoid a
claw with $a_{i+1}$ at $b_{i+1}$. These distinct vertices $d_i$
are adjacent to the last $b$. Drop that row and select a clique
of $d_i$.

For $j<i$, the edge $a_jd_i$ forces $a_ld_i$ for all $l<j$ by
testing $a_l,b_j,d_i$ at $a_j$. This defines another partial
order. On a chain, independence of $a_j,b_l,d_i$ would require
$j<l\le i\le j$. Each triple $a_i,b_i,d_i$ lies in every $H_j$
and its only edge $a_ib_i$ is internal. Thus it belongs to
$\FF$ and \lref{lem:order-triples} bounds the chain. An
antichain gives a band with columns $a_i,b_i,d_i$. If it is
long enough, apply \lref{lem:band}. Otherwise both bounds are
polynomial in $k$, so one row suffices.
\end{proof}

\step{Rows with no neighbor of a given vertex}
In the matching of \lref{lem:matching}, an outside vertex
adjacent to $a_j$ but not to $b_j$ must be adjacent to the
entire first column to avoid a claw at $a_j$. Thus if a row
contains no neighbor of a vertex, that vertex is adjacent to
both ends or neither in each row.

Suppose each $i$ has a $d_i\in R$ nonadjacent to both ends
of row $i$ and of at most one other row. Then there are $poly(k)$
rows. Draw an arc to this other row and keep a third without
arcs. The $d_i$ are now distinct and each is adjacent to
both ends of every other row. Omit one row, so all remaining
$d_i$ are adjacent to its first vertex.
Select a clique of $d_i$ and apply \lref{lem:order-triples} to
$a_i,b_i,d_i$ as above.

\subsection{Size and Coverage of the List}\label{sec:region-proof}

We apply \lref{lem:matching} separately to each of the two
conditions defining $\HH_0$ and to the triangle steps from
each source region $H$. In each application we take one edge
per distinct region obtained. For the starting conditions, a
maximal independent set in $P$ covers all endpoints by $poly(k)$
closed neighborhoods. For triangle steps, two closed neighborhoods
cover $H$. After each exclusion we recompute the lists, which
can happen at most $|E(G)|$ times. It remains to bound the
number of rows when no further edge is excluded.

\step{Condition \ref{type:one}}
Take $c_i$ as in \ref{type:one}. Keep a fraction $1/(2k+1)$ without
arcs $i\to j$ for $j\ne i$, $b_j\in K(b_ic_i)$. Now
$b_j\in N[c_i]$ since $b_i\notin K(a_ic_i)$, and $a_j\in N[c_i]$
else $b_j\in K(b_ic_i)$ via $a_j$. With three or more rows each
$c_i$ is outside both columns. Except for at most one $H_i$
containing all others take $d_i\in H_j\del H_i$ for some $j$.
It is adjacent to both ends of row $j$. If it has no neighbor
in two more rows $h,l$, it is nonadjacent to $c_i$ by
\eqref{eq:anchor} with $a_h,b_l$ at $c_i$.
Then $b_j\in K(b_ic_i)$ via $d_i$. Thus the preceding bound applies.

\step{Condition \ref{type:two}}
Take witnesses $t_i,d_i$ as in \ref{type:two}. Let $r$ be the
largest number of rows we can choose so that, for every chosen
row $i$, $d_i$ has no neighbor in any chosen row. We use $r$
only in the proof. The algorithm need not compute it.
Each value of $d_i$ occurs at most
$r$ times, and at most $r$ of the $d_i$ have no neighbor in
either column. Apart from anchors, the rest lie in $P$ since
they are adjacent to an endpoint of a located edge. To bound the number
of rows by $(k+r)^{O(1)}$, it
suffices to bound a clique of distinct such $d_i$. Keep one row
per member.

Let $S_i$ consist of the remaining rows with both ends
adjacent to $d_i$. Then
$|S_i\del S_j|\le1$, else $d_j,a_h,b_l$ from two distinct rows
of the difference give a claw at $d_i$. Thus for $j\in S_i$,
$d_j$ is adjacent to both ends of every other row in $S_i$.
The preceding row bound gives $|S_i|=poly(k)$. Arcs from $i$
to $S_i$ leave at most $r$ rows in a set without arcs, as required.

On the $r$ chosen rows, $t_i$ is nonadjacent to both ends of each other row $j$.
Otherwise $b_i,d_i,a_j$ or $a_i,d_i,b_j$ give a claw at $t_i$.
The $t_i$ are distinct and lie in $H_i\subseteq P$, so it
suffices to exclude a clique of $10k$ of them. Suppose we have
such a clique and keep its rows. Since $S_{H_i}(t_i)$ contains
all other $t_j$, condition~\ref{type:two} forces $Q(H_i)$ not
to be a clique.

\step{Three columns}
In the array with columns $A,B,T$ of $a_i,b_i,t_i$ adjacency
means sharing a row or column. For $v\in R$ write $L_v$ for
$N[v]$ in the array. This is a union of whole rows and columns,
since if $L_v$ contains only part of a row, it contains the
corresponding columns by the same argument as for two columns.
Three full rows give an independent triple
in $L_v$ by taking one entry per column, impossible by \eqref{eq:anchor}. Each column is thus
full or has at most two entries in $L_v$. For $v\in N_R[u]$,
$L_u\del L_v$ is a clique.

For a candidate $xy$ in $R$ of region $H_i$, $L_x\cup L_y$ is
$A,B$ and row $i$. Neither column can be full in both sets,
else all its entries except one lie in $K(xy)$ via $t_j$.
Each is full in one, and in different sets by the clique
differences. Say $A\subseteq L_x,B\subseteq L_y$. Neither
difference can contain $t_i$ since each contains at least two
entries of a column. Thus $L_x,L_y$ both contain row $i$.

For a candidate $wr$ in $N_R[x]\cap N_R[y]$, neither $L_w$
nor $L_r$ contains $T$ by the differences with $L_x,L_y$.
If $L_w$ contains $A,B$, then $L_r$ contains one since
$L_w\del L_r$ is a clique. This gives at least $10k-4$ members
of $K(wr)$ via $t_j$ outside both sets, impossible.
Thus $L_w$ has at most one full column. If $A$ is not full,
$L_x\del L_w$ contains two entries of $A$, forcing $b_i,t_i\in L_w$
and hence row $i$. Likewise for $B$. For any two members of
$Q(H_i)$ some column is full in neither set. Its entry in row
$i$ is adjacent to both members and to an entry nonadjacent to
both. If the two members were nonadjacent, this entry in row
$i$ would be a claw center.
Thus $Q(H_i)$ is a clique, a contradiction.

\step{One-step extensions}
For disjoint steps, \lref{lem:one-clique} gives $O(k)$ choices
of $S_H(w)$ of size at most $k$, and each possible $c$ gives
$O(k)$ regions. For triangle steps write $a_ib_i=uw$, with
$u$ an endpoint of the source edge. Then $a_i\in I_H$ and
$H_i\del H=S_H(b_i)$ has $O(k)$ possible values. Fix one value
and omit the at most one row with $H_i\supseteq H$. Choose
$d_i\in H\del H_i$. Each $b_i$ belongs to $H$ as a common
neighbor of the ends of the source edge. For $j\ne i$, both
$d_i$ and $b_j$ lie in the clique $H\del N_R[a_i]$, so they
are adjacent. If $d_i$ were nonadjacent to $a_j$, then $d_i$
and $b_i$ would lie in the clique $H\del N_R[a_j]$. This is
impossible since $d_i\notin H_i$. Thus $d_i$ is adjacent to
both ends of every other row, and the preceding row bound applies.

\begin{proof}[Proof of \lref{prop:table}]
\cas{Size of the list}
Edges meeting $Z$ give $O(k|Z|)$ regions by \lref{lem:one-clique}.
Together with the preceding bounds this gives $|\HH_1|=poly(k)$.
Each clique $Q(H)$ adds $O(k^2)$ regions by \lref{lem:matching}.
All steps take polynomial time.

\cas{Coverage}
Fix an inclusion-minimal solution $F$ whose deletions within
$R$ are all located. Order $F$ as in \oref{lem:order}. At each
claw prefer a spoke in $F$ incident with an earlier deletion
between leaves. Edges meeting $Z$ have regions in $\HH_0$.
For an internal spoke at $w\in R$, some leaf edge was deleted
earlier.

If the chosen spoke $wc$ meets no such edge, the only earlier
leaf edge $uv$ meets $Z$ or has witness $w,c$. By priority
$wu,wv\notin F$, so $ws\in F$ for all $s\in S_{H(uv)}(w)$.
This set contains $c$ and has size at most $k$. Thus
$H(uv)\in\HH_0$ and a disjoint step puts $H(wc)$ in $\HH_1$.

Otherwise take a triangle step from an earlier leaf edge
incident with the chosen leaf $b$. Prefer one meeting $Z$ or
having a witness. If none qualifies, use condition~\ref{type:one}.
A single earlier leaf edge would have a witness. For a path,
put the middle vertex second since the ends are nonadjacent.
For a triangle use $ba$ with $ac$ available and $bc$ internal
without a witness.

By induction the source region $H$ lies in $\HH$. If
$H\in\HH_0$, the triangle step puts the new region in $\HH_1$.
Otherwise the source edge is located and has a witness. Since
$H\notin\HH_0$, condition~\ref{type:two} forces $Q(H)$ to be a
clique. Both ends of the new edge lie in $Q(H)$. If $H\in\HH_1$,
the final operation adds its region. Otherwise $H$ came from a candidate in
a clique $Q(H')$ with $H'\in\HH_1$. As both sets are cliques,
$Q(H)=Q(H')$ by \sref{sec:list-construction}. Thus the operation
on $Q(H')$ already includes the new region.
\phantomsection\label{done:table}
\end{proof}

\section{Selecting Vertices}\label{sec:strip-selection}

We prove \lref{prop:support} for an arbitrary family
$\HH\subseteq 2^R$. Call a solution \emph{compatible} if
$H(e)\in\HH$ for every deletion $e$ within $R$. For the analysis,
fix a smallest compatible solution $F$ if one exists. It is
inclusion-minimal since compatibility passes to subsets.

Using only $G,k,\HH$, we choose a set $X$ of \emph{labels}
and use a minimum cut to select $W$ outside $X$. The cut need
only capture the \emph{active} vertices, those outside $X$
that lose a label neighbor or meet a propagating deletion
(\sref{sec:trace}). If $W$ missed any, we could restore more
edges at these vertices than we would need to delete at the
boundary of $W$, contradicting minimality. We obtain $U$ by
adding a bounded number of neighbors to $X\cup W$.

\subsection{Labels and Arrows}\label{sec:graphs}\label{sec:initial-labels}

\step{Constructing $X_0$}
We first choose $X_0$ so that, under the conditions below,
it suffices to exclude claws with a leaf in $X_0$. We use all
candidates, including those excluded in \sref{sec:regions}.

Start $X_0$ with $Z$. For candidates $ab$ in $R$ with
$H=H(ab)\in\HH$ and common neighbors $w$, collect the nonempty
sets $S_H(w)$ in $\SSS$. Add $k+1$ vertices per set to $X_0$,
or all if fewer.

Group the connected triples in $\FF$ with edge regions in $\HH$
by the multiset of these regions. The union of each group lies
in every one of its regions. Each vertex belongs to some
corresponding $I_H$, so its nonneighbors in the union form a
clique. Thus the union has no independent triple. Add the
vertices of a maximal family of disjoint triples per group to
$X_0$. There are polynomially many groups, so
Lemmas~\ref{lem:one-clique} and~\ref{lem:order-triples} give
$|X_0|=(k+|\HH|)^{O(1)}$.

Put $B_0=V(G)\del X_0$. We claim that
\begin{equation}\label{eq:B0}
 \text{each triple in $B_0$ independent in $G-F$ has at most one original edge.}
\end{equation}
A violating triple belongs to $\FF$ by \sref{sec:list-construction}
and could be added to the chosen family in its group. In particular,
for each $v\in B_0$, the vertices $u\in B_0$ with $uv\in F$
form a clique in $G-F$.

Suppose $|D|\le k$, every deletion in $D$ within $R$ is a
candidate with region in $\HH$, and \eqref{eq:B0} holds for $G-D$.
If a claw in $G-D$ has all three leaves in $B_0$, they span
exactly one original edge $ab$ by \eqref{eq:anchor} and \eqref{eq:B0}.
At center $w$ the third leaf lies in $S_{H(ab)}(w)$. Since it
was not chosen, we selected $k+1$ others. One remains adjacent
to $w$ and can replace it, giving a claw with a leaf in $X_0$.

\step{From $X_0$ to $X$}
Initially let $X=X_0$ and $B=B_0$. For a label $x\in X$ let
\[
  V_x=N(x)\cap B,\qquad U_x=B\del V_x,\qquad
  D_x(a)=N(a)\cap U_x\quad(a\in V_x).
\]
Thus $D_x(a)$ is now restricted to $B$. List the classes
$C_x(D)=\{a\in V_x:D_x(a)=D\}$ containing a vertex $a$ with
$xa$ a candidate. There are $O(k)$ per label by
\lref{lem:one-clique}.

In each listed class select vertices of degree at most $k$
within it, at most $2(k+1)$ by \eqref{eq:anchor}. For each $x$,
if possible, choose a pair in $V_x$ with at most $k$ common
neighbors there. Select the pair and these common neighbors.
Partition the rest of $V_x$ into the nonneighbors of the first
vertex and the others, all nonadjacent to the second. Both
\emph{sides} are cliques. Select each side of size at most $k+2$.

For each side $A$, form the union of the sets $N(t)\cap A$
of size at most $k+1$ for vertices $t$ on the opposite side.
Stop as soon as the union exceeds $k$. Select the union, of
size at most $2k+1$. If its size exceeds $k$, every edge $uv$
in the rest of $A$ is fixed, since each vertex in the union
lies in $K(uv)$ via its corresponding $t$.

Add all choices simultaneously to $X$, so $|X|=O(k^2|X_0|)$.
Reset $B=V(G)\del X$, the \emph{outside} vertices. Restrict
the sides to $B$, recompute the sets and classes at all labels,
and put $B_+=\bigcup_{x\in X}V_x$.

\begin{lemma}[A deleted edge incident with a label]\label{lem:loss}
Suppose $ax\in F$ with $a\in B$ and $x\in X$.
\begin{enumerate}
\item We have $ab\notin F$ for every $b\in U_x$.
\item Each neighbor $b$ of $a$ in $V_x$ with
$D_x(b)\not\subseteq D_x(a)$ lies in $K(ax)$.
\item If $b\in B\del\{a\}$, $bx\in F$ and $ab\notin E(G-F)$, then
$x\in X_0$ and $a,b$ lie on opposite sides at $x$. In $G$,
$a$ had at most $k+1$ neighbors on the opposite side. If any
remains in $B$, all edges on that side in $B$ are fixed.
\end{enumerate}
\end{lemma}
\begin{proof}
In (i) suppose $b\in U_x$ and $ab\in F$. Here and in (iii),
$a,b,x$ are independent in $G-F$. Thus $x\in X_0$ by
\eqref{eq:B0} and the triple has at most $k$ common neighbors.
In (i), $b$ belongs to the original $D_x(a)$, so all neighbors
of $a$ in its original class are common, more than $k$.
In (iii) the sides exist. A shared side gives at least
$k+3-2>k$ common neighbors. All neighbors of $a$ on $b$'s side
except $b$ are common. If any remains, the union exceeded $k$,
so the remaining edges there are fixed. Part (ii) follows from
\eqref{eq:danger}.
\end{proof}

\step{Initial marks}
We mark vertices for inclusion in $U$. For each label $x$,
candidate $xa$ and common neighbor $w$ with $|S_{H(xa)}(w)|\le k$,
put all candidates $wc$ with $c\notin N[x]\cup N[a]$ in $J(x)$
and mark their outside endpoints. If $xa\in F$ and
$wx,wa\in E(G-F)$, every spoke $wc$ with $c\notin N[x]\cup N[a]$
must be deleted to avoid a claw at $w$.
Thus the size test holds and all these spokes lie in $F\cap J(x)$.

For fixed $x$, \lref{lem:one-clique} bounds the choices of
$H(xa)$, then $S_{H(xa)}(w)$, hence $c$ including anchors.
For fixed $c$ there are $O(k)$ values of $N(w)\del N[c]$.
Fix one generating edge $xa$ per value. Each $w'$ with this
value is adjacent to $x,a$ and lies in $K(xa)$ via $c$.
Thus $|J(x)|=poly(k)$.

For ordered adjacent labels $x,y$ form the graph of nonedges on
$V_x\cap U_y$. If $xy\in E(G-F)$, the vertices $v\in V_x\cap U_y$
with $xv\in F$ cover its edges to avoid claws at $x$. Thus
$xv\in F$ for each vertex $v$ of degree above $k$, so there
are at most $k$ such vertices.
Removing them leaves at most $k^2$ edges, since at most $k$
vertices of degree at most $k$ cover them. The \emph{nonedge
test} checks only these two counts. If both bounds hold,
mark the high-degree vertices and the endpoints of the
remaining edges.

\step{Targets and arrows}
An arrow identifies a neighbor among a bounded number of
choices. We specify these choices by a list of sets in $B$.

For $q\in X$ and $H\in\HH$, let $Q_{q,H}$ consist of the
vertices of $H\cap U_q$ adjacent to every other vertex of this set.
If $pa$ has region $H$ and $p\in U_q,a\in V_q$, then
$p\in Q_{q,H}$. Otherwise a vertex of $H\cap U_q$ distinct
from $p$ and nonadjacent to $p$ would form a claw with $p,q$ at $a$.

For each $H\in\HH$, first compute $I_H$ in $R$ from the whole
region $H$ as in \sref{sec:list-construction}. Then list
$H\cap B$ and $I_H\cap B$. Also list $B$, the sides, each
$S\cap B$ with $S\in\SSS$, and the sets $V_q,U_q,Q_{q,H}$.
For each listed class $C_x(D)$, include the class itself, $D$
and $T_{x,D}=\{a\in V_x:D_x(a)\not\subseteq D\}$.

Our initial \emph{targets} are the sides, the sets $T_{x,D}$
and $V_x\cap V_y$ for labels $x,y$. Put $d=4(k+1)$. For each
target $L$ draw the arrows
\[
 a\to r\quad\text{for }a\in B(L)=\{v\in B:|N(v)\cap L|\le d\}
          \quad\text{and }r\in N(a)\cap L.
\]
Call $B(L)$ and $L$ the tail and head \emph{roles}, respectively.
For instance, if $ax\in F$ with $a\in B,x\in X$, then $a$
points to every neighbor in $T_{x,D_x(a)}$, since there are
at most $k$ by \lref{lem:loss}(ii).

\step{Two rounds of marking}
If an initial arrow corresponds to a propagating deletion
and its tail stays unmarked, we need the neighborhood of its
head on the list (\lref{lem:sparse-stop}). We use the same
marking rule in both rounds.

Intersect each role of each target $L$ with up to two test sets.
For each nonempty intersection $A$, mark all of $A$ if
$|A|\le100d$. For the tail role, also mark each vertex of $L$
adjacent to at least $|A|/10$ members of $A$. At most $10d$
vertices qualify since at most $d|A|$ arrows go from $A$ to $L$.
For an endpoint in $A$ with the given role, call the members
of $A$ its \emph{representatives} for these tests.
\begin{enumerate}
\item For the initial targets use $I_H\cap B,V_q,U_q$ as test sets.
Add $N(m)\cap B$ to the list for every $m$ marked so far,
including the initial marks.
\item Draw arrows for all targets formed by intersecting at most
four list entries or their complements in $B$, including the
initial targets. Use all roles as tests, including the earlier
tests as head roles. For each intersection $A$ of two roles
and $V_x$, also test the vertices of degree below $|A|/4$ in $G[A]$.
\end{enumerate}
Write $M$ for all vertices marked at any stage. The list length,
$|M|$ and the outdegrees are polynomial in $k+|\HH|$, since we
enlarge the list once and intersect constantly many sets at a time.
Two unmarked vertices in $B_+$ are \emph{sparse neighbors} if
there is an arrow either way.

\begin{lemma}[Representatives of sparse neighbors]\label{lem:rep}
Let $p,r$ be sparse neighbors.
\begin{enumerate}
\item For any arrow on $pr$, each set of representatives
has size above $100d$. Fewer than a tenth are adjacent to the
opposite endpoint. After removing up to half from each set,
we can still choose distinct nonadjacent representatives, one
per side, each nonadjacent to the opposite endpoint.
\item If $px\in F$ for a label $x$, then $r$ is adjacent to $x$.
If $p\in Q_{q,H}$ and $r\in H$, then $r$ is adjacent to $q$.
Also $p,r$ cannot share a side or both lie in $V_x\cap U_y$
for $xy\in E(G-F)$.
\item For another sparse neighbor $t$ of $p$, $tr$ is an edge
with $H(tr)\notin\HH$.
\item In (iii), if $p,t,r\in V_x$ or $ap,at\in F$ for $a\in B$,
in each target containing $r$, more than $k+2$ representatives
of $r$ are nonadjacent to $p$ and adjacent to $t$.
\end{enumerate}
Part (i) holds in either round for any arrow whose endpoints
are unmarked at the end of that round, even outside $B_+$.
Parts (iii) and (iv) allow a marked $t\ne r$ with $t\to p$.
\end{lemma}
\begin{proof}
For (i), marking gives both size bounds and the fraction
bound for the tail. The tail has at most $d$ neighbors
among the head representatives. After removing half and excluding
neighbors of the opposite endpoint, over $40d$ choices remain
per side. Each tail choice rules out at most $d+1$ head choices.

For (ii), if $px\in F$ and $r$ is nonadjacent to $x$, every
member of the listed class of $p$ at $x$ is adjacent to $r$,
contrary to (i) with that class as an extra test. Similarly
$p$ is adjacent to every other member of $H\cap U_q$ or of its
side. If both endpoints lie in $V_x\cap U_y$ with $xy\in E(G-F)$,
use the tests $V_x,U_y$ in either round. Choose a representative
of $r$ nonadjacent to $p$, avoiding $p$ and the at most $k$
high-degree vertices. The nonedge test would mark $p$.

For (iii), intersect the two roles of $p$ with a test containing
$p$. Each of $t,r$ is adjacent to less than a tenth of this
intersection by (i) or the degree bound for marked $t$.
First use $V_x$ containing $p$ and call the intersection $A$.
If $p$ has degree at least $|A|/4$ in $A$, some neighbor
of $p$ is nonadjacent to $t,r$. Otherwise use the test of
vertices of degree below $|A|/4$ in $A$. They form a clique
since any two have a common nonneighbor in $A$ and
$\alpha(G[A])\le2$. Again we find such a neighbor, forcing
$tr$ to avoid a claw at $p$. If $H(tr)\in\HH$, use $H(tr)$
as the test. A member nonadjacent to both is impossible.

For (iv), impose both roles on $p$ and the given target on $r$.
Restrict both sets to $V_x$ in the first case, and to $H(at)$
and $H(ap)$, respectively, in the second. Exclude neighbors
of $t$ on the side of $p$ as above. Choose $p',r'$ by (i),
avoiding the named vertices. In the second case $p',r'$ are
adjacent to $a$ since they are nonadjacent to $t,p$, respectively.
Thus $t,p',r'$ lie in $N(x)$ or in $N(a)$. As $p'$ is
nonadjacent to both $t,r'$, \eqref{eq:anchor} forces $r't$.
Even after $k+2$ choices of $r'$ we have excluded less than
half on either side.
\end{proof}

\subsection{The Order of Deletions}\label{sec:trace}

Call a candidate in $B$ with region in $\HH$ \emph{listed}.
Every deletion in $B$ is listed by \oref{lem:danger}(ii) and
compatibility. Such a deletion $up$ is \emph{propagating} if
$u,p\in U_q$ for a label $q$ and some common neighbor $w$ of
$u,p$ satisfies $wq\in E(G-F)$. Then $wu\in F$ or $wp\in F$
to avoid a claw at $w$. All other deletions in $B$ are
\emph{terminal}. Activity and propagation always refer to $F$.

\begin{lemma}[Propagation at sparse neighbors]\label{lem:sparse-stop}
Let $pr$ be a listed edge.
\begin{enumerate}
\item If $p\to r$ is initial and $pr$ propagates, then $p$
is marked or $N(r)\cap B$ is on the list.
\item Suppose $p,r$ are sparse neighbors. For every label $q$
with $p,r\in U_q$, no common neighbor in $B$ is adjacent to $q$
in $G$, and $wq\notin E(G-F)$ for each common neighbor $w\in X$.
Thus a deletion of $pr$ is terminal. Moreover, each common
neighbor $w\in B$ satisfies $N(w)\cap R\subseteq H(pr)$.
\end{enumerate}
\end{lemma}
\begin{proof}
Write the arrow as $p\to r$ with target $L$, interchanging
$p,r$ if necessary. Suppose both ends remain unmarked at
the end of the round in which it is drawn.
Fix $q\in X$ with $p,r\in U_q$. If a common neighbor $w\in X$
satisfies $wq\in E(G-F)$, then $p$ has at most $k$ other
nonneighbors in $V_w\cap U_q$ by the nonedge test. Since
$|N(p)\cap L|\le d$, we get $|L\cap V_w\cap U_q|\le d+k+1$.
Testing the head role with $V_w,U_q$ would therefore mark
$r$ even in the first round.

Suppose a common neighbor $w\in B$ is adjacent to $q$. Put
$H=H(pr)$. Both $p,r$ lie in $I_H\cap U_q$, and both tests
are available in either round. By \lref{lem:rep}(i) choose
distinct representatives $s,t$ there, avoiding $p,r$, with
$st,sr,tp\notin E(G)$. Then $w$ is nonadjacent to $s,t$ to
avoid claws with $r,q$ and $p,q$, respectively. Since $s\in I_H$,
the set $H\del N_R[s]$ is a clique by \sref{sec:list-construction}.
It contains the nonadjacent vertices $w,t$, a contradiction.

Thus in (i), if $p$ is unmarked, $r$ was marked by the end
of the first round, so we added $N(r)\cap B$. The second round
gives (ii). Indeed, any nonempty $S_{H(pr)}(w)$ would contain a
label in $X_0$ adjacent to $w$ but to neither $p$ nor $r$.
\end{proof}

\obs{A label leaf}\label{obs:leaves}
Call three original neighbors of a vertex \emph{leaves} if they
are independent in $G-F$. Suppose at least one is a label.

\cas{Outside center $u$}
If $ux\in F$ for a label leaf $x$ with all outside leaves in
$U_x$, then $u$ is marked. Indeed, the outside leaves belong to
$D_x(u)$. Intersecting $C_x(D_x(u))$ with $V_z$ for each other
label leaf $z$ gives a target containing $u$ and consisting of
at most $k$ common neighbors by \oref{lem:danger}(i).

Suppose an outside leaf loses a label leaf $x$. We can
choose such a leaf $p$ with an initial arrow $p\to u$.
If there is a second label leaf $z$, take $L=V_x\cap V_z$.
Then $u\in L$, and every neighbor of $p$ in $L$ is a common
neighbor of $p,x,z$. Thus $|N(p)\cap L|\le k$ by \oref{lem:danger}(i).

If the third leaf $t$ lies in $U_x$, then $pt\notin E(G)$
by \lref{lem:loss}(i). Hence $t\in D_x(u)\del D_x(p)$, so
$u\in T_{x,D_x(p)}$ and \lref{lem:loss}(ii) gives the arrow.
If $ux,up\in E(G-F)$, we also have $ut\in F\cap J(x)$.

If both outside leaves lose $x$, they lie on opposite
sides by \lref{lem:loss}(iii). Choose $p$ opposite $u$.
It has at most $k+1$ neighbors on $u$'s side, and the spoke
to the other outside leaf is fixed.

Suppose all label spokes survive and no outside leaf is
adjacent to a label leaf in $G$. By \eqref{eq:anchor} the leaves
span an edge in $G$. With two label leaves $x,z$ it must be
$xz$, so the outside spoke lies in $F\cap J(x)$. With one label
leaf $x$ the outside leaf edge is a propagating deletion via $u,x$.

\cas{Label center $x$}
Suppose all label spokes survive in $G-F$ and an unmarked
outside leaf $t$ is nonadjacent to all label leaves in $G$.
Two label leaves $y,z$ are impossible. Every vertex of
$V_x\cap U_y\cap U_z$ must lose $x$, so this target has size
at most $k$ and would mark $t$.

Let $y$ be the only label leaf and $w$ the third leaf.
If $w\in U_y$, then an edge $tw$ is a propagating deletion
via $x,y$. For a nonedge $tw$ the nonedge test forces $w$
to have high degree since $t$ is unmarked, so $w\in M$ and
$xw\in F$. If $wy\in F$, then $tw\notin E(G)$ by
\lref{lem:loss}(i). Again $xw\in F$, since otherwise every
vertex in $(V_x\cap U_y)\del D_y(w)$ must lose $x$ to avoid
a claw with $w,y$. This target would mark $t$.

\step{Choosing the order}
Delete $F\cap E(G[X])$ first. While a claw remains, choose one
with a leaf in $X_0$, using \eqref{eq:B0} for subsets of $F$.
Delete a spoke in $F$. At an outside center prefer label
spokes, then terminal deletions. With one label leaf $h$,
break ties in favor of a leaf that has already lost $h$.

At a label center with one label leaf $h$, prefer a leaf
that has already lost $h$, then a leaf in $M$.
In \oref{obs:leaves} this gives $xw$ priority over $xt$
unless $tw$ is a propagating deletion. By inclusion-minimality
this orders all of $F$.

\begin{lemma}[Tracing a propagating deletion]\label{lem:trace}
Let $up$ be a propagating deletion.
\begin{enumerate}
\item If $p,t,h\in N(u)$ are independent in $G-F$ with $h\in X$
and $p,t\in U_h$, then $t\to u$.
\item Suppose $up$ was chosen at center $u$ and no $J(x)$ marks
both ends. If $p$ lost a label leaf $h$, then $ph$ was
deleted earlier and $p\to u$. Otherwise the other leaves
are $h\in X_0,t\in B$ with
\begin{equation}\label{eq:earlier}
 uh\in E(G-F),\quad p,t\in U_h,\quad
 pt\text{ is an earlier propagating deletion},\quad t\to u.
\end{equation}
\end{enumerate}
\end{lemma}
\begin{proof}
For (i) let $w,q$ witness propagation. It suffices to find a
target $L\subseteq V_h$ containing $u$ with at most $k+1$
vertices nonadjacent to $p$. Then $|N(t)\cap L|\le2k+1$ by
\oref{lem:danger}, giving $t\to u$.

For $w\in B$, take $V_h\cap H(wp)\cap U_q$ if $wp\in F$, since
$p\in Q_{q,H(wp)}$. Otherwise $wu\in F$, so take
$V_h\cap Q_{q,H(wu)}$ since $p\in H(wu)\cap U_q$.
For $w\in X$ take $V_h\cap V_w\cap U_q$ unless $p$ has more
than $k$ other nonneighbors in $V_w\cap U_q$. Then the test for $wq$
marks $p$ as a high-degree vertex, so take $V_h\cap N(p)$.

In (ii) label spokes survive by priority. If $p$ lost a label
leaf $h$, then $ph$ preceded $up$ and \oref{obs:leaves} gives
$p\to u$. If both outside leaves lost $h$, the spoke on $u$'s
side is fixed.

Suppose $p$ lost no label leaf. Two label leaves would give
$up\in J(x)$ for one of them by \oref{obs:leaves}, marking
both endpoints. With one label leaf $h\in X_0$, let $t$ be
the other outside leaf. If $th\in F$, priority gives
$ut\notin F$, so $up\in J(h)$, again impossible.

Thus $p,t\in U_h$. Since $u\in R$, \eqref{eq:anchor} forces
$pt\in E(G)$, and $pt$ was deleted before $up$ to make the
leaves independent. As $uh$ survives, $pt$ propagates via
$u,h$. Part (i) now gives $t\to u$.
\end{proof}

Let $M_1$ be $M$ together with all heads of arrows from $M$.
Every active vertex outside $M$ lies in $B_+$. Otherwise
it has no label neighbor and its first propagating deletion
occurs at a leaf, requiring an earlier one there by
\eqref{eq:earlier}.

Suppose a propagating deletion $up$ was chosen at center
$u\notin M_1$.
If $p$ lost a label leaf, $p\to u$ would put $u$ in $M_1$ for
marked $p$ or contradict \lref{lem:sparse-stop}(ii) for unmarked
$p$. Thus \eqref{eq:earlier} applies. Since $t\to u$, $t$ is
unmarked, and the earlier propagating deletion $pt$ makes $t$
active. Hence $t,u$ are sparse neighbors. A deletion of $ut$ would
be terminal and take priority, so $ut$ survives.

\step{Nonedges}
For $p\in B$ let $\bar A(p)$ be the union of the sets
$L\del N[p]$ of size at most $d$ over all targets $L$.
If such a set contains an unmarked $r$, then $p$ has more than
$d$ neighbors in every target $L'$ containing $r$. Indeed,
$|L\cap L'|>100d$ by marking, with at most $d$ vertices outside $N[p]$.

We also pass activity across certain nonedges. For
$p,r\in B_+\del M$ with $r\in\bar A(p)$ and $p\in\bar A(r)$,
write $p\rightsquigarrow r$ if $p$ has a sparse neighbor and
there are a label $y$ with $r\in U_y$ and a sparse neighbor
$b\in V_y$ of $r$ such that every sparse neighbor $t$ of $p$
lies in $U_y\cap N(r)\cap N(b)$. By \lref{lem:rep}(ii),
$by$ survives, so any deletion of $tr$ propagates via $b,y$.
In \sref{sec:selection} we give the arc for $p\rightsquigarrow r$
weight $k+1$. We use this in \lref{lem:boundary-key} to show
that if $r$ is active and lies outside the set chosen by the
cut, then $p$ must also lie outside it.

If $p\rightsquigarrow r$ and $px\in F$ for a label $x$, then
$r\in V_x$. Otherwise $r$ has no neighbor in $C_x(D_x(p))$,
contrary to $p\in\bar A(r)$. Likewise $p\in I_H$ implies
$r\in H$ for $H\in\HH$, since $p$ has no neighbors in $B\del H$
and $r\in\bar A(p)$.

\subsection{Propagation of Activity}\label{sec:certificate}

Two sparse neighbors can certify each other's activity.
A \emph{certificate} for $p$ consists of a sparse neighbor $t$,
a vertex $a\in B$ and labels $h,q$ satisfying
\begin{equation}\label{eq:certificate}
 pa,ta\in F,\quad pt\in E(G-F),\quad p\in V_h\cap U_q,\quad
 t\in V_q\cap U_h,\quad a\in U_h\cap U_q.
\end{equation}
By \lref{lem:rep}(ii), $ph,tq$ survive. Thus $pa$ propagates
via $t,q$ and $ta$ via $p,h$, so $p,t$ are active.

\obs{Two deletions at a common vertex}\label{obs:common-end}
Let $p,t$ be sparse neighbors with $pa,ta\in F$, possibly $a\in X$.
\begin{enumerate}
\item\label{cons:miss} If $p\in V_h$ and $t,a\in U_h$, then
every sparse neighbor of $p$ lies in $U_h$. This also holds
for a marked $t$ with $t\to p$.
\item\label{cons:see} If $r$ is a sparse neighbor of $p$ or
$p\rightsquigarrow r$, every target containing $r$ meets
$N[y]$ for each $y\in N(t)\del N[p]$.
\end{enumerate}
\begin{proof}
For (i), if a sparse neighbor $r$ of $p$ lies in $V_h$, then
$r\ne t$ and $r\in V_h\cap H(ap)$. By \lref{lem:rep}(iv)
this target contains more than $k$ representatives adjacent
to $t$ and nonadjacent to $p$. All are adjacent to $a$,
contradicting \oref{lem:danger}(i) for $a,t,h$.

For (ii), $C=N(t)\del N[p]$ is a clique, since two
nonadjacent members would form a claw with $p$ at $t$ in
$G$. If $r=t$, then $r\in N(y)$. For $p\rightsquigarrow r$
we have $r\in C$. Otherwise \lref{lem:rep}(iv) gives a
representative $r'\ne p$ of $r$ in the given target with
$r'\in C\subseteq N[y]$. When $a$ is a label, we use
$p,t,r\in V_a$, which follows from \lref{lem:rep}(ii).
\end{proof}

\begin{lemma}[Activation]\label{lem:active}
Every active $p\in B\del M_1$ lies in $B_+$ and points to all
its sparse neighbors by a single target $L$ defined by at most
two list conditions, with $|N(p)\cap L|\le k+1$. Activity passes
to each sparse neighbor $r$ with $pr\in E(G-F)$ and to every
$r$ with $p\rightsquigarrow r$.
\begin{enumerate}
\item If $p$ has a certificate, each sparse neighbor $r$ with
$pr\in E(G-F)$ has one with the same $a$, the labels reversed
and $p$ as its neighbor.
\item Otherwise $px\in F$ for some label $x$ and we may take
$L\subseteq V_x$ among the initial targets. At most two list
conditions define $V_x\del L$. Either $V_x\del L$ is a clique
or, for each $v\in L$, there is a neighbor $y_v$ of $v$ with
$N[y_v]\cap(V_x\del L)=\varnothing$.
\end{enumerate}
\end{lemma}
\begin{proof}
Suppose first that $p$ has a certificate as in
\eqref{eq:certificate}. By \oref{obs:common-end}\ref{cons:miss},
every sparse neighbor $r$ of $p$ lies in $U_h$. Since
$q\in N(t)\del N[p]$ and $U_q$ is disjoint from $N[q]$,
\oref{obs:common-end}\ref{cons:see} rules out $r\in U_q$.
Thus $r\in L=V_q\cap U_h$, and $rq$ survives by
\lref{lem:rep}(ii). Every neighbor of $p$
in $L$ is adjacent to $a$ to avoid a claw with $h,a$. Thus
$|N(p)\cap L|\le k$ by \oref{lem:danger} for $p,a,q$. If
$pr\in E(G-F)$, then $ra\in F$ to avoid a claw at $r$ with
$p,a,q$. This certifies $r$ as claimed.

If $p\rightsquigarrow r$, then $r$ is adjacent to $t$ by
definition and to $q$ by the same argument with $U_q$.
Since $r\in\bar A(p)$, membership in $L$ would give $p$
more than $d$ neighbors there. Thus $r\notin L$ and $r$
is adjacent to $h$. Since $p\in I_{H(pa)}$, we have
$r\in H(pa)$, so $ra\in E(G)$. As $p,r$ are nonadjacent,
\eqref{eq:B0} rules out $ap,ar\in F$, so $ra\in E(G-F)$.
If $r$ were inactive, $rh,rt\in E(G-F)$ since any deletion of
$rt$ is propagating. Then $t,a,h$ give a claw at $r$.

\step{A label lost by two sparse neighbors}
Assume now that $p$ has no certificate. In the order of
\sref{sec:trace}, let $e_p$ be the first edge incident with
$p$ whose other endpoint is a label or whose deletion
propagates. Such an edge exists since $p$ is active. For each
sparse neighbor $t$ of $p$, consider the deletions $tx$
for labels $x$ with $px\in F$ and the
propagating deletions $tw$ for which some $h\in X$ satisfies
\begin{equation}\label{eq:trace-back}
 t,w\in U_h,\qquad pt,ph\in E(G-F),\qquad pw\notin E(G-F).
\end{equation}
Among $e_p$ and all such edges $tx,tw$, the first edge
deleted must be of the form $tx$. We also show that if
$pt$ survives, $tx$ is deleted at center $t$.

\cas{The claw for $e_p$}
Suppose $p$ was a leaf. Since $p$ is unmarked, a propagating
deletion would require an earlier label loss or propagating
deletion at $p$ by \lref{lem:trace}(ii). If the center was a
label, either $p$ had already lost a label leaf or the priority
rule and \oref{obs:leaves} give an earlier propagating deletion
at $p$. Both contradict the choice of $e_p$.

Thus $p$ was the center. If $e_p=px$, \oref{obs:leaves}
gives an earlier deletion $tx$ with $t\to p$. As $p\notin M_1$,
$t$ is unmarked, hence a sparse neighbor of $p$. If $e_p=pw$
propagates, \eqref{eq:earlier} gives an earlier propagating
deletion $tw$ satisfying \eqref{eq:trace-back}, since $t$ is
a sparse neighbor of $p$ and $pt$ survives as shown after
\lref{lem:trace}.

\cas{When $t$ is a leaf}
Suppose $tx$ or $tw$ comes first, with $t$ a leaf and
$pt\in E(G-F)$. The center $r$ is $x$ for $tx$ and $w$ for
$tw$. Let $z$ be any label leaf. For $r=w$ we have $z\ne h$
since $w\in U_h$. The edge $rz$ survives because deletions
within $X$ come first and label spokes have priority at
outside centers.

We also have $pz\in E(G-F)$. If $tz\in F$, \lref{lem:rep}(ii)
gives $pz\in E(G)$, and $pz\in F$ would make $tz$ an earlier
deletion of the form $tx$. If $tz\notin E(G)$, the same
lemma rules out $pz\in F$ and forces $pz\in E(G)$, using
$p,t\in V_x$ and $xz\in E(G-F)$ for $r=x$, or
$t\in Q_{z,H(tr)}$ and $p\in H(tr)$ for $r=w$.

Two label leaves would give a claw at $p$ with $t$ in $G-F$.
Thus the third leaf $s$ is outside and $ps\notin E(G-F)$,
or $t,z,s$ would form a claw at $p$.
If $tz\notin E(G)$, the priority rule and
\oref{obs:leaves} at a label center or \lref{lem:trace}(ii)
at an outside center give an earlier propagating deletion
$ts$ with $s\in U_z$. Since $pt,pz$ survive and $ps$ does
not, $ts$ satisfies \eqref{eq:trace-back} with $s,z$ in
place of $w,h$.

Hence $tz\in F$. If $sz\in F$, then $s$ lies opposite $t$
at $z$, as does $p$ by \lref{lem:rep}(ii). The edge $tp$
makes $ps$ fixed by \lref{lem:loss}(iii), a contradiction.
Thus $s\in U_z$ and $ts\notin E(G)$ by \lref{lem:loss}(i).

We have $pr\in E(G)$ and $N(r)\cap B$ on the list. For
$r=x$ this follows from $px\in F$ and $N(x)\cap B=V_x$.
For $r=w$ the initial arrow $t\to r$ from \oref{obs:leaves}
gives the entry by \lref{lem:sparse-stop}(i). If $pr\notin E(G)$,
we could choose a representative of $p$ in $H(tr)\del N(r)$
outside $N[t]$, although $H(tr)\subseteq N[t]\cup N(r)$.

Choose a representative $t'\ne p$ of $t$ in
$C_z(D_z(t))\cap N(r)$ nonadjacent to $p$. Since $s\in U_z$
and $s\notin D_z(t)=D_z(t')$, we have $t's\notin E(G)$.
Now \eqref{eq:anchor} at $r$ forces $ps\in E(G)$.
Since $pt,pz$ survive and $tz\in F$, we have
$ps\in J(z)$, marking $p$.

\cas{A propagating deletion at center $t$}
Suppose $tw$ comes first at center $t$. Since $t$ is
unmarked, \lref{lem:trace}(ii) applies. If $w$ lost a label
leaf, then $w\to t$. Even for marked $w$, \lref{lem:rep}(iii)
forces $pw\in E(G)$ with $H(pw)\notin\HH$, contradicting
\eqref{eq:trace-back} and compatibility.

Thus \eqref{eq:earlier} holds with label $q$ and other
outside leaf $s$. We have $w,s\in U_q$, $t\in V_q$,
$sw\in F$ and $s\to t$. If unmarked, $s$ is a sparse
neighbor of $t$ since $sw$ propagates. Even if $s$ is
marked, \oref{obs:common-end}\ref{cons:miss} applied to
$tw,sw\in F$ gives $p\in U_q$. Avoiding a claw at $t$ with
$w,p,q$ forces $pw\in E(G)$, so $pw\in F$ by
\eqref{eq:trace-back}. Now $pw,tw\in F$ give a certificate
for $p$ with vertex $w$ and labels $h,q$, a contradiction.

\step{The target determined by $x$}
Thus $tx$ is deleted first. Let $r$ be a sparse neighbor
of $p$ or a vertex with $p\rightsquigarrow r$.
In either case $r\in V_x$ since $p$ loses $x$.

Suppose some $u\in B\del\{p\}$ satisfies $ux\in F$ and
$pu\notin E(G-F)$. By \lref{lem:loss}(iii), the side $L$
opposite $p$ contains $u$ and at most $k+1$ neighbors of $p$.
We have $r\in L$ by \lref{lem:rep}(ii) for sparse neighbors
and by nonadjacency to $p$ for $p\rightsquigarrow r$.
Here $V_x\del L$ is the other side, a clique.
If $pr$ survives, all edges in $L$ are fixed. Thus $ru$
survives and $rx\in F$ to avoid a claw at $r$ with $p,u,x$.

Now suppose every other outside vertex that loses $x$
remains adjacent to $p$. In particular $pt$ survives, so
$tx$ was deleted at center $t$. Since $t$ is unmarked,
\oref{obs:leaves} gives an outside leaf $u$ that lost $x$
earlier. If both other leaves lost $x$, neither is $p$
since $tx$ precedes $e_p$. They lie on opposite sides.
The one opposite $p$ is adjacent to $p$ by assumption
and points to $p$ by \lref{lem:loss}(iii). It is unmarked
since $p\notin M_1$, so a sparse neighbor lost $x$ before
$t$ did, a contradiction. Thus the last leaf $y$ is a
label or lies in $U_x$.

If $py\in E(G)$, restrict representatives of $p,t$ to
$V_x\cap V_y$ for a label $y$, or to their classes at $x$
otherwise. All are adjacent to $x,y$, so at most $k$ are adjacent
to $u$ by \oref{lem:danger} for $x,y,u$. Two nonadjacent
choices outside $N[u]$ contradict \eqref{eq:anchor} at $x$.

Hence $py\notin E(G)$. We choose $L$ as follows, allowing
each $v\in L$ its own witness $y_v\in N(v)$.
\[
\begin{array}{@{}l@{\qquad}l@{\qquad}l@{}}
\toprule
\text{Third leaf} & \text{Target } L & \text{Witness } y_v\\
\midrule
y\in X   & V_x\cap V_y  & y\\
y\in U_x & T_{x,D_x(p)} & \text{any vertex of }D_x(v)\del D_x(p)\\
\bottomrule
\end{array}
\]
In the first row $p,x,y$ are independent in $G-F$, so
\oref{lem:danger}(i) gives $|N(p)\cap L|\le k$. In the second
row the same bound follows from \lref{lem:loss}(ii).
In both rows $V_x\del L$ is a target disjoint from $N[y]$
and from every $N[y_v]$. Indeed, in the second row each
$w\in V_x\del L$ satisfies $D_x(w)\subseteq D_x(p)$, whereas
$y,y_v\in U_x\del D_x(p)$. To locate $r$ we use the original
leaf $y\in N(t)\del N[p]$. Since $px,tx\in F$,
\oref{obs:common-end}\ref{cons:see} rules out $r\in V_x\del L$.
Thus $r\in L$.

Now suppose $pr$ survives and $r$ loses no label. Use the
witness $y_r$ for this particular $r$. Since $rx$ survives
and $p,x,y_r$ are independent in $G-F$, we must have
$ry_r\in F$ to avoid a claw at $r$. In the first row this
would mean that $r$ loses $y$. In the second row $y_r$
is outside $N[x]\cup N[p]$, so $ry_r\in J(x)$ would mark $r$.
Thus every sparse neighbor $r$ with $pr\in E(G-F)$ is active.

In both cases without a certificate, $p$ points to every
sparse neighbor via $L$. Here $p\rightsquigarrow r$ is
impossible, since $r\in L$ would give $p$ more than $d$
neighbors there.
\end{proof}

\subsection{Vertex Selection by a Minimum Cut}\label{sec:selection}

Let $S$ consist of $M$ and all vertices reachable from $M$
by at most two arrows. The cut must select $S$. Use arcs on
$B$ with heads in $B_+$, counting each ordered pair once.

For $p\to r$, give the arc weight one if $p\notin S$ and
$pr$ is listed, and weight $k+1$ otherwise. For a nonedge
with $r\in\bar A(p)$, add an arc of weight $k+1$ if $p\in S$
or $p\rightsquigarrow r$.
Write $c(I,J)$ for the total weight of the arcs from $I$ to $J$.
Both the maximum outdegree $\Delta$ and $|S|$ are polynomial in
$k+|\HH|$, since each target gives at most $2d$ arcs per tail.

\step{Arcs leaving the active vertices}
For $p,r\notin S$, each arc from an active $p$ to an inactive
$r$ has weight one and corresponds to a terminal deletion.
Indeed, $p,r\in B_+$ by \lref{lem:active} and the choice of
heads. The lemma rules out $p\rightsquigarrow r$ and implies
$pr\in F$ for $p\to r$, since otherwise $r$ would be active.
This deletion is terminal by inactivity of $r$ and listed by
compatibility and \oref{lem:danger}(ii).

\step{The cut and the support}
Among $S\subseteq W\subseteq B$, minimize
\[
                      \Phi(W)=|W|+3c(W,B\del W).
\]
Give each arc capacity three times its weight. Add arcs of
capacity one from $B$ to the sink and capacity $|B|+1$ from
the source to $S$, one per vertex. Taking all of $B$ on the
source side costs $|B|$. Hence a minimum cut includes $S$ on
that side and gives a minimizer $W$ with
\[
             |W|\le\Phi(W)\le\Phi(S)\le(1+3(k+1)\Delta)|S|.
\]

Start $U$ with $X\cup W$. For the boundary deletions in
\sref{sec:exchange}, add all heads in $B_+$ of arrows from $W$.
For possible claw centers in Step~\ref{step:third} there, add
$N(a)\cap N(b)\cap V_z$ if it has size at most $k$, for distinct
$a,b\in W$ and $z\in X_0$.
Thus
\[
 |U|\le |X|+(1+\Delta)|W|+k|X_0|\binom{|W|}{2}
      =(k+|\HH|)^{O(1)}.
\]

\subsection{A Global Exchange}\label{sec:exchange}\label{sec:change}\label{sec:change-cost}

Let $T$ consist of the active vertices outside $W$ and put
$D=B\del(W\cup T)$. Since $M_1\subseteq S\subseteq W$,
$T\subseteq B_+$ by \lref{lem:active}. The deletions between
$T$ and $X$ and the propagating deletions incident with $T$
cover $T$, so there are at least $|T|/2$ of them.

The arcs from $T$ to $D$ go from active to inactive vertices
outside $S$. By \sref{sec:selection} each has weight one and
corresponds to a terminal deletion. Since $T,D$ are disjoint,
these give $c(T,D)$ distinct deletions, separate from the
first group.
Hence $|T|/2+c(T,D)\le |F|$. Moving $T$ to the source side
saves $3c(W,T)$ and costs $|T|+3c(T,D)$. Since
$\Phi(W)\le\Phi(W\cup T)$, we obtain
\[
 c(W,T)\le |T|/3+c(T,D)\le |F|-|T|/6\le k.
\]
Thus no arc of weight $k+1$ goes from $W$ to $T$. In particular,
if an active $b\in W$ points to $v\in T$, then $b\notin S$
and $bv$ is listed. Both endpoints are unmarked and lie in
$B_+$ by \lref{lem:active}, so they are sparse neighbors.
If $bv\in F$, its deletion is terminal by \lref{lem:sparse-stop}(ii).

\needspace{10\baselineskip}
\step{Constructing the deletion set}
Form $F'$ in three steps, restoring all other deletions of $F$.
\begin{enumerate}
\item\label{step:keep}
Keep all deletions within $X$, within $M$ and between $X$ and
$W$, and all propagating deletions within $W$. Also keep $pu\in F$
if $p\in W$ is active, $p\to u$ and $u\in B_+\del T$.
\item\label{step:boundary}
For each active $b\in W$, delete $bv$ whenever $b\to v$ and
$v\in T$. Call these \emph{boundary deletions} and those
outside $F$ \emph{new}.
\item\label{step:third}
For each claw left after Step~\ref{step:boundary} with center
$c\in B$ and leaves $a,b,z$ where $z\in X_0$, $a,b\in U_z$ and
$ab$ is a propagating deletion kept in Step~\ref{step:keep},
keep a terminal deletion from $F\cap\{ca,cb\}$.
\end{enumerate}

In Step~\ref{step:third}, both ends of $ab$ are active
since $ab$ propagates. Step~\ref{step:keep} avoids $T$, so
$a,b\in W$. As $a,b,z$ are independent in $G-F$, some spoke
lies in $F$.
If $cz\in F$, \oref{obs:leaves} marks $c$ and Step~\ref{step:keep}
already removes $cz$. Hence some other spoke, say $ca$, belongs
to $F$. If it is propagating, $c$ is active. For $c\in W$,
Step~\ref{step:keep} removes $ca$. For $c\in T$, \lref{lem:trace}(i)
gives $b\to c$, so Step~\ref{step:boundary} removes $bc$. Neither
is possible, so $ca$ is terminal.

All endpoints of $F'$ lie in $U$. The first two steps use only
$X\cup W$ and heads in $B_+$ of arrows from $W$.
In Step~\ref{step:third},
$|N(a)\cap N(b)\cap V_z|\le k$ by \oref{lem:danger}(i), so
$U$ includes $c$ as well.

Each edge of $F\cap F'$ incident with $T$ is a terminal
deletion leading to $W$, so both groups counted above are
restored. Only Step~\ref{step:boundary} adds new deletions,
at most one per arc from $W$ to $T$. Thus
\begin{equation}\label{eq:exchange-cost}
  |F'|\le |F|-|T|/2-c(T,D)+c(W,T)
        \le |F|-|T|/6.
\end{equation}

\subsection{Excluding Claws}\label{sec:exclude}

By \eqref{eq:exchange-cost}, $|F'|\le |F|\le k$. The factor
three in $\Phi$ gives a strict saving whenever $T$ is nonempty.
It remains to show that $G-F'$ is claw-free. Since every new
deletion is listed, \sref{sec:graphs} reduces the proof to
verifying \eqref{eq:B0} for $G-F'$ and excluding claws with a
leaf in $X_0$.

\step{Boundary deletions}
Let $bv$ be a boundary deletion with $b\in W$, $v\in T$.
If $b,v,y$ are independent in $G-F'$ for a label $y$, then
$v\in U_y$ since we restore all deletions between $T$ and $X$.
Also $b\in U_y$, since $by\in F$ would force $vy\in E(G)$ by
\lref{lem:rep}(ii). By \lref{lem:sparse-stop}(ii), the triple
has no common neighbor in $B$ in the input graph and none in
$X$ in $G-F'$, which agrees with $G-F$ on $X$. Thus it cannot
form the leaves of a claw.

Now fix a \emph{new} boundary deletion $bv$. Let $L$ be the
target for $b$ in \lref{lem:active}. Suppose $a\in B$,
$ba\in F$ and $av\notin E(G)$. Since $b,v$ are sparse neighbors,
$v\in L$. The target $L\cap H(ba)$ satisfies
\[
 v\in (L\cap H(ba))\del N[a]\subseteq L\cap N(b),
 \qquad |L\cap N(b)|\le k+1.
\]
Thus $v\in\bar A(a)$ and $a\notin S$, since otherwise an arc
of weight $k+1$ would go from $W$ to $T$. If $a\in B_+$,
there is no arrow between $a$ and $b$ by \lref{lem:rep}(iii).

Under the hypotheses of the next lemma, $a\in T$, so we
cannot keep $ba$ as a propagating deletion. The other
conclusion, $c\to a$, ensures that Step~\ref{step:boundary}
deletes $ca$ whenever $c$ is active in $W$.

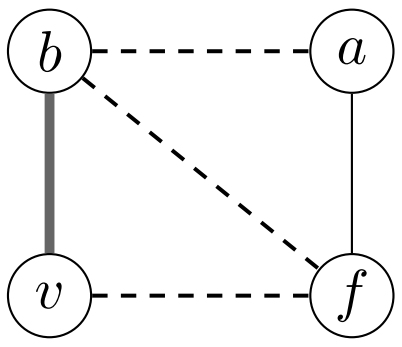
\begin{figure}[htbp]
\centering
\begin{tikzpicture}[x=1cm,y=.86cm,
  vertex/.style={draw,circle,inner sep=0pt,minimum size=5.5mm,fill=white},
  lost/.style={line width=.75pt,dash pattern=on 2.9pt off 2.5pt},
  boundary/.style={draw=black!60,line width=1.85pt}]
\node[vertex] (b) at (0,0) {$b$};
\node[vertex] (a) at (1.7,1) {$a$};
\node[vertex] (v) at (1.7,-1) {$v$};
\node[vertex] (c) at (3.15,0) {$c$};
\node[draw,rectangle,minimum size=5.5mm,inner sep=0pt] (z) at (4.9,0) {$z$};
\draw[boundary] (b)--(v);
\draw[lost] (b)--(a) (b)--(c) (c)--(v);
\draw (a)--(c) (a)--(z) (v)--(z);
\node[font=\small] at (2.45,-1.62) {(a) The configuration in \lref{lem:boundary-key}};
\begin{scope}[xshift=6.7cm]
\node[vertex] (bb) at (0,.94) {$b$};
\node[vertex] (aa) at (2,.94) {$a$};
\node[vertex] (vv) at (0,-.94) {$v$};
\node[vertex] (ff) at (2,-.94) {$f$};
\draw[boundary] (bb)--(vv);
\draw[lost] (bb)--(aa) (bb)--(ff) (vv)--(ff);
\draw (aa)--(ff);
\node at (4.43,0) {$\begin{array}{@{}c@{\quad}cccc@{}}
\toprule
  & b & a & v & f\\
\midrule
x & 0 & 1 & 1 & 0\\
y & 1 & 1 & 0 & 0\\
\bottomrule
\end{array}$};
\node[font=\small] at (2.75,-1.62) {(b) Adjacency to $x,y$ in $G$};
\end{scope}
\end{tikzpicture}
\caption{In (a), the new boundary deletion $bv$ (thick edge)
forces $a\in T$ and $c\to a$.
In (b), $V_x\cap V_y$ contains $a$ and at most $2k$ neighbors
of $f$. Dashed edges belong to $F$, and thin edges remain
in $G-F$.}\label{fig:boundary-direct}
\end{figure}

\begin{lemma}[Two deletions at the boundary]\label{lem:boundary-key}
Let $bv$ be a new boundary deletion with $b\in W$ and $v\in T$.
Suppose $a,c\in B$, $ba,bc\in F$, $av\notin E(G)$ and
$ac,vc\in E(G)$. If some $z\in X_0$ satisfies $b,c\in U_z$
and $a\in V_z$, then $c\to a$ and $a\in T$.
\end{lemma}
\begin{proof}
By \eqref{eq:B0} and \lref{lem:loss}(i), $ac,az\in E(G-F)$,
so $bc$ propagates via $a,z$. Since $b\in Q_{z,H(ba)}$ and
$v\in H(ba)$, \lref{lem:rep}(ii) gives $vz\in E(G-F)$.
Thus $vc\in F$ to avoid a claw at $v$ with $b,c,z$
(\fref{fig:boundary-direct}(a)).

\cas{Targets containing $a,c$}
Let $A$ be such a target defined by at most two list conditions.
Some vertex in $A\cap V_z\cap N(v)$ is nonadjacent to $c$.
Otherwise every member of $A\cap V_z\cap H(cv)$ is adjacent
to $c$, since $c\notin V_z$. The set $A\cap V_z\cap H(cv)$
is a target since it uses at most four list entries. It contains
$a$ and at most $k$ neighbors of $b$ by \oref{lem:danger}(i)
for $b,c,z$, giving the forbidden arrow $b\to a$.

Thus $A$ contains two nonadjacent neighbors of $v$, one of
them $c$. Hence $A$ is not a clique, and every neighbor of
$v$ outside $A$ has a neighbor in $A$ to avoid a claw at $v$.

\cas{A certificate at $b$}
Suppose $b$ has no certificate. Take $h$ with $bh\in F$ and
the initial target $L$ from \lref{lem:active}(ii). Both $a,c$ lie in $V_h$ by
\lref{lem:loss}(i). Neither lies in $L$. Indeed, $b\to a$
is impossible, and an initial arrow $b\to c$ puts $N(c)\cap B$
on the list by \lref{lem:sparse-stop}(i). Then $V_z\cap N(c)$
gives $b\to a$ by the same count for $b,c,z$.

Now $A=V_h\del L$ is a target defined by at most two list
conditions and contains $a,c$, so it is not a clique.
Since $v\in L$, \lref{lem:active}(ii) gives a neighbor $y_v$
of $v$ with $N[y_v]\cap A=\varnothing$, a contradiction.

Take a certificate for $b$ with labels $y,x_0$ and vertex $f_0$.
By \lref{lem:active}(i), $vf_0\in F$ and $v$ is adjacent to
$x_0$ but nonadjacent to $y$. At $b$, the triple $a,v,y$
forces $ay$. If $ay\in F$, then $v\in D_y(b)\del D_y(a)$
gives $a\to b$. Thus $ay\in E(G-F)$.

If $cy\notin E(G)$, take $(f,x)=(c,z)$. Otherwise take
$(f,x)=(f_0,x_0)$. In the latter case, suppose
$ax\notin E(G)$. Then $cx\in E(G)$, since otherwise $A=U_x$
contains $a,c$ but the neighbor $x$ of $v$ has no neighbor in
$A$. As $cb,cv\in F$,
\lref{lem:loss}(i) gives $cx,cy\in E(G-F)$ and \eqref{eq:B0}
gives $cf\in E(G-F)$. Thus $xy\in E(G-F)$ to avoid a claw at
$c$ with $f,x,y$. But $by\in E(G-F)$ by \lref{lem:rep}(ii),
so $a,b,x$ give a claw at $y$. Thus in both cases $bf,vf\in F$ and
the adjacencies to $x,y$ are as in \fref{fig:boundary-direct}(b).

\cas{The two arrows into $a$}
Put $P_{xy}=V_x\cap V_y$. Since $ba,bf\in F$, \eqref{eq:B0}
gives $af\in E(G-F)$. As $f$ is a common neighbor of $b,v$,
\lref{lem:sparse-stop}(ii) gives $N(f)\cap R\subseteq H(bv)$.
Thus each neighbor of $f$ in $P_{xy}$ is adjacent to $b$ or $v$.
There are at most $2k$ by \oref{lem:danger}(i) for $f,b,x$
and $f,v,y$. As $a\in P_{xy}$, this gives $f\to a$.
In the target $P_{xy}\cap V_z\cap H(fb)$ at most $k$ neighbors
of $c$ are adjacent to $b$ by the same observation for $b,c,z$.
The rest are adjacent to $f$, at most $2k$ more. Since $a$
lies in this target and $3k\le d$, we get $c\to a$.

Since $f\to a$ and $a\notin S$, we have $f\notin M_1$.
By \lref{lem:rep}(ii), $vx$ survives, so $fb$ propagates
via $v,x$. As $fa$ survives, activity passes from $f$ to
its sparse neighbor $a$ by \lref{lem:active}.

\cas{Placing $a$ in $T$}
We show $a\rightsquigarrow v$. In $P_{xy}\cap H(fv)$ at most
$2k$ vertices are nonadjacent to $v$ since they are adjacent to
$f$. Hence $a\in\bar A(v)$.

Every sparse neighbor $t$ of $a$ is nonadjacent to $x,y$.
For $t\ne f$ apply \lref{lem:rep}(iv) with $ba,bf\in F$.
More than $k+2$ representatives of $t$ in $H(ba)$ matching
its adjacencies to $x,y$ are adjacent to $f$ and nonadjacent
to $a$. Apart from $a,v$ they are adjacent to $b$, hence to
$v$ to avoid a claw at $b$ with $a,v$. Adjacency to $x$ or
$y$ contradicts \oref{lem:danger} for $f,b,x$ or $f,v,y$.

Now $b,t,x$ at $a$ force $bt$, and $t,v,y$ at $b$ force $vt$.
Thus $a\rightsquigarrow v$ with $y,b$. Its weight $k+1$ and
$v\in T$ imply $a\notin W$. As $a$ is active, $a\in T$.
\end{proof}

\begin{lemma}[Independent triples after the exchange]\label{lem:new-triples}
Property \eqref{eq:B0} holds for $G-F'$.
\end{lemma}
\begin{proof}
Fix a new boundary deletion $bv$ with $b\in W$ and $v\in T$.
We first prove that
\begin{equation}\label{eq:kept-edge}
 \text{if a propagating deletion $ba$ is kept, then $av\in E(G)$.}
\end{equation}
Take the first counterexample $ba$ in the order of
\sref{sec:trace}. Both ends lie in $W$, and $a,b\notin S$
by the cut bound and the argument preceding \lref{lem:boundary-key}.
Hence \eqref{eq:earlier} applies. If the center was $b$,
let $z,c$ be the other leaves. Then $ba,ca\in F$,
$a,c\in U_z$ and $c$ is a sparse neighbor of $b$. By
\oref{obs:common-end}\ref{cons:miss}, $v\in U_z$, so $a,v,z$
would form a claw at $b$ in $G$. Thus
the center was $a\in W$ with other leaves $z\in X_0,c\in B$,
an earlier propagating deletion $bc$, and sparse neighbors $c,a$
with $c\to a$.

If $cv\notin E(G)$, then $ac$ is not listed. Otherwise
\lref{lem:sparse-stop}(ii) at the common neighbor $b$ gives
$v\in H(ac)$, although $v$ is nonadjacent to $a,c$. If $c\in T$,
\lref{lem:active} gives $a\to c$, an arc of weight $k+1$ from
$W$ to $T$. Thus $c\notin T$. Since $bc$ is propagating,
$c\in W$ and $bc$ is an earlier kept counterexample. Hence
$cv\in E(G)$ and \lref{lem:boundary-key} gives $a\in T$,
again a contradiction.

\cas{A triple violating \eqref{eq:B0}}
Any such triple must contain a new boundary deletion $bv$.
Its third vertex $a$ lies in $B$, since for $a\in X$ we would
have $b,v\in U_a$, leaving only one original edge.
Two boundary deletions would force the remaining pair to be
an edge with region outside $\HH$ by \lref{lem:rep}(iii).
That edge would remain in $G-F'$.

If $av\in E(G)$, its deletion must come from Step~\ref{step:third}
at center $v$, since $v\in T$ and both outside leaves in that
step lie in $W$. If $av\notin E(G)$, we keep $ba$, which is
terminal by \eqref{eq:kept-edge}. Since neither end is in
$S$, Step~\ref{step:keep} could keep $ba$ only via an arrow
with an active tail and a head in $B_+$. The tail lies
outside $M_1$, so \lref{lem:active} puts it in $B_+$ as well.
But for $a\in B_+$ no arrow joins $a,b$, as shown before
\lref{lem:boundary-key}. Thus $ba$ also requires
Step~\ref{step:third}, at center $a$ or $b$. Write $z,c$ for
the label and the other outside leaf in that step.

\cas{Center $a$}
We keep the propagating deletion $bc$, so \eqref{eq:kept-edge}
gives $cv\in E(G)$. By \lref{lem:boundary-key}, $a\in T$ and
$c\to a$. Since $c$ is active in $W$, Step~\ref{step:boundary}
already removes $ca$.

\cas{Center $b$ or $v$}
We keep the propagating deletion $ac$ with $a,c\in U_z$.
In either case $v$ is adjacent to $z,c$. This holds by
definition at center $v$. At center $b$, $av$ is a nonedge,
so $a,v,z$ force $vz$. If $cv\notin E(G)$, the test set
$S_{H(ac)}(b)$ contains $v$ and only neighbors of $b$,
contrary to \lref{lem:rep}(i).

Take $H=H(ba)$ if $ba\in E(G)$ and $H=H(va)$ otherwise.
In either case $H\in\HH$ by the retained deletion. For the
target $L$ of $b$ in \lref{lem:active}, $L\cap H\cap V_z$
is a target containing $v$. Its members
nonadjacent to $a$ lie in $L\cap N[b]$. Indeed, in the second
case, a neighbor of $v$ nonadjacent to $a$ must lie in $N[b]$
to avoid a claw with $a,b$. By \oref{lem:danger} for $a,c,z$,
at most $k+|L\cap N[b]|\le 2k+2\le d$ members are adjacent
to $c$. Thus $c\to v$. Since $c$ is active in $W$,
Step~\ref{step:boundary} removes $cv$, ruling out center $v$.
At center $b$ this deletion is new since $ca\in F$ implies
$cv\notin F$ by \eqref{eq:B0}. Applying \eqref{eq:kept-edge}
to $cv,ca$ forces $av\in E(G)$, a contradiction.
\end{proof}

\begin{proof}[Proof of \lref{prop:support}]
Suppose $G-F'$ contains a claw. By \sref{sec:graphs} and
\lref{lem:new-triples}, choose one with a leaf in $X_0$.
No boundary deletion joins two of its leaves, as shown above.
Thus the leaves are independent in $G-F$ and some spoke was
restored. We apply \oref{obs:leaves}. An outside leaf $p$ with
$px\in F$ for a label leaf $x$ lies in $W$ by Step~\ref{step:keep}.

\cas{A label center $x$}
A restored spoke ends at an unmarked $t\in T$ nonadjacent to
all label leaves in $G$. Two label leaves would mark $t$.
With one label leaf $y$, no propagating deletion at $t$ is
kept. Thus the other leaf $w$ loses $x$ and either lies in
$M$ or loses $y$. Either way $w\in W$ and Step~\ref{step:keep}
removes $xw$.

\cas{An outside center $u$}
Suppose first that no edge in $F$ joins an outside leaf to
a label leaf. Then $ux\in E(G-F)$ for each label leaf $x$,
or $u$ is marked and we keep the deletion. Three label leaves
give a claw in $G-F$. With two, the outside spoke lies in
$J(x)$ for a label leaf $x$, so we keep its deletion. With
one, Step~\ref{step:keep} kept the propagating deletion between
the outside leaves, so Step~\ref{step:third} applies.

Otherwise choose leaves $p\in B,x\in X$ with $px\in F$ and
$p\to u$. Since $p$ is active in $W$, Step~\ref{step:boundary}
forces $u\notin T$. Thus $u$ is in $W$ or inactive. In either
case $up$ and the label spokes remain in $G-F$ by
Step~\ref{step:keep}, since $u\in B_+$. Any other spoke is fixed
or in $J(x)$, again impossible.

Thus $G-F'$ is claw-free. Since every new deletion is listed,
$F'$ is compatible. By \eqref{eq:exchange-cost}, it would be
strictly smaller than $F$ if $T$ were nonempty. Hence
$T=\varnothing$. There are no new deletions, so $F'\subseteq F$
and minimality gives $F'=F$.

The set $U$ therefore supports $F$, whose size is at most that
of any compatible solution. The construction uses only $G,k,\HH$ and
runs in polynomial time.
\phantomsection\label{done:support}
\end{proof}

\needspace{9\baselineskip}
\section{Conclusion}\label{sec:conclusion}
We have given a deterministic polynomial kernel for \problem{}
on arbitrary graphs, resolving a longstanding open problem in kernelization.
 Together with Yuan's lower bound
for claw-free edge completion \cite{yuan}, this completes the
classification for $H$-free edge deletion and completion on
four-vertex forbidden graphs under the assumption
$\mathrm{NP}\nsubseteq\mathrm{coNP}/\mathrm{poly}$.

The degree of the polynomial in our kernel size is quite large. This is mainly due to the successive polynomial bounds involved in locating the relevant cliques and strips, enumerating the regions, and selecting representative vertices. In particular, several steps in our construction incur substantial polynomial overhead. As our primary goal was to obtain the first polynomial kernel for \textsc{Claw-Free Edge Deletion}, we made no particular effort to optimize its size. An interesting direction for future research is to develop a polynomial kernel of significantly smaller degree.

Another natural question is whether \textsc{Claw-Free Edge Editing} admits a polynomial kernel. Up to complementation, this is the only remaining open case for the polynomial kernelization of \(H\)-Free Edge Editing when \(H\) has four vertices. Extending our approach to this problem appears challenging. A crucial property underlying our analysis is that the leaves of a claw remain pairwise nonadjacent under edge deletions. Consequently, every solution must delete at least one of its three spokes, which allows us to trace the propagation of deletions back to the original claws. In the editing setting, however, a claw can also be destroyed by adding an edge between two of its leaves, and the newly added edge may itself become a spoke of another claw. It would be interesting to investigate whether the techniques developed in this paper can be extended to control the interaction between edge additions and deletions.

\section*{AI Disclosure}

\problem{} was one of the first problems we explored when we
began experimenting with AI-assisted research. We initially
discussed several possible approaches with GPT-5.6 and asked
it to pursue these ideas further. As subsequent models became
available, we made repeated attempts to have them investigate
the problem independently, including GPT Astra~6.0 and~6.1.
For quite some time, none of these attempts led to a solution.

The breakthrough came recently, when GPT Astra~6.3, working
independently on the problem, developed the polynomial
kernelization algorithm and the initial proof on which this
paper is based. We found it particularly interesting that the
approach directly addressed what we had long regarded as the
main obstacle to obtaining a polynomial kernel, namely the
propagation of edge deletions. Deleting an edge may create new
claws and force further deletions. By comparing a minimum
solution with one obtained by stopping this propagation locally,
the approach provides a way to control its extent.

We subsequently worked through the proof together, discussing
the underlying ideas and technical details, and organized the
argument into its present form. Throughout this process, we
continued to use GPT Astra~6.3 to assist us in understanding
and organizing the proof, drafting and revising the manuscript,
preparing the figures, and compiling the related work and
references.

The authors take full responsibility for the contents of this
paper, including the correctness of all results and proofs.
\needspace{6\baselineskip}
\end{document}